\documentclass[a4paper,11pt]{article}
\pdfoutput=1
\usepackage[inner=27mm,outer=27mm,top=27mm,bottom=24mm,headheight=15pt]{geometry}
\usepackage{amsmath,mathtools,amssymb,amsthm,booktabs,cite}
\usepackage{tikz}
\usetikzlibrary{arrows.meta,positioning,calc}
\usepackage{microtype,placeins}
\usepackage[colorlinks,allcolors=black,linktoc=all,pdftitle={Fortuity and Finite-Rank Relations on Coincident M5-Branes},pdfauthor={Ji-Seong Chae}]{hyperref}
\usepackage[all]{hypcap}
\definecolor{paperlink}{RGB}{25,57,99}
\DeclareRobustCommand{\paperref}[2]{\hyperref[#2]{#1~\ref*{#2}}}
\DeclareRobustCommand{\panelref}[2]{\hyperref[#1]{Figure~\ref*{#1}(#2)}}
\DeclareRobustCommand{\eqref}[1]{\hyperref[#1]{\textup{(\ref*{#1})}}}
\DeclareRobustCommand{\equationref}[1]{\hyperref[#1]{Equation~\textup{(\ref*{#1})}}}
\newcommand{\paperanchor}[1]{\raisebox{1.2\baselineskip}[0pt][0pt]{\hypertarget{#1}{}}}
\renewcommand{\baselinestretch}{1.00}
\allowdisplaybreaks[2]
\numberwithin{equation}{section}

\newcommand{\C}{\mathbb C}
\newcommand{\D}{\mathcal D}

\newcommand{\Hh}{\mathcal H}
\newcommand{\T}{\mathcal T}
\newcommand{\cC}{\mathcal C}
\newcommand{\cP}{\mathsf P}
\newcommand{\M}{\mathcal M}
\newcommand{\Fcl}{\mathcal F}
\newcommand{\Rev}{\mathcal R}
\newcommand{\pr}{\operatorname{pr}}
\newcommand{\im}{\operatorname{im}}
\newcommand{\supp}{\operatorname{Supp}}
\newcommand{\tr}{\operatorname{Tr}}
\newcommand{\ad}{\operatorname{adj}}
\newcommand{\rank}{\operatorname{rank}}
\newcommand{\KK}{\mathrm{KK}}
\newcommand{\arx}[1]{\href{https://arxiv.org/abs/#1}{\texttt{arXiv:#1}}}
\newcommand{\PE}{\operatorname{PE}}

\newcommand{\Mtwo}{I^{(2)}}

\newcommand{\qb}[2]{\genfrac{[}{]}{0pt}{}{#1}{#2}_{\!x}}
\newcommand{\figcap}[1]{\caption{#1}}
\begin{document}
\hypersetup{pageanchor=false}
\begin{titlepage}
\vspace*{1.2cm}
\begin{center}
{\LARGE\bfseries Fortuity and Finite-Rank Relations\\[5pt] on Coincident M5-Branes\par}
\vspace{1.1cm}
\href{https://orcid.org/0000-0002-1890-496X}{Ji-Seong Chae}\\[0.45cm]
{\itshape Department of Physics, Hanyang University,\\ Seoul 04763, South Korea}\\[0.4cm]
\href{mailto:jiseongchae17@gmail.com}{\texttt{jiseongchae17@gmail.com}}
\end{center}
\vspace{0.65cm}

\begin{abstract}
We study finite-rank relations in the \(Q\)-cohomology of the
six-dimensional \((2,0)\) theory on coincident M5-branes.
Under standard scalar-ring and sphere Ward assumptions,
non-graviton cohomology is supported where branes coincide.
On three branes, a charge-20 Ward relation lowers the graviton
fermion bound at \((r,\ell)=(48,0)\) from 80 to 77, below the 78
required by the proposed M5 index (\(I=-2\)) and 76 graviton
bosons. Together with \((57,3)\) and \((60,4)\) in \(A_3\), exact
graviton counts leave one net non-graviton fermionic primary per
channel. Given coherent graviton lifts in a holographic covering
and a fixed-charge injection into the perturbative bulk, these
lifts saturate the fermionic Kaluza--Klein multiplicity, making
the excess fermions fortuitous. Independently, the M5 poles of
the level-one ABJM index reproduce all three indices and verify
the Bullimore--Mouland formula at all \(N\) through degree 21.
We conjecture that a \(3+1\) split maps the two \(A_3\) states to \(\sigma^3\Omega\) and \(\sigma^4\Omega\), where
\(\Omega\) is the same \(A_2\) primary and \(\sigma\) is the relative scalar.
\end{abstract}

\vfill
\end{titlepage}
\pagenumbering{arabic}\hypersetup{pageanchor=true}
\setlength{\abovedisplayskip}{8pt plus 2pt minus 3pt}
\setlength{\belowdisplayskip}{8pt plus 2pt minus 3pt}
\begingroup\small\setlength{\parskip}{0pt}\setlength{\parindent}{0pt}
\renewcommand{\baselinestretch}{.94}\selectfont
\tableofcontents\endgroup
\hypersetup{linkcolor=paperlink}
\clearpage

\section{Introduction}
\label{sec:intro}

At low energies, \(N\) separated M5-branes carry \(N\) free tensor multiplets.
When the branes coincide, their relative degrees of freedom form the
six-dimensional \((2,0)\) theory of type \(A_{N-1}\). Products of
Kaluza--Klein (KK) gravitons on \(AdS_7\times S^4\) account for part of
its BPS spectrum. Which states lie outside this sector, and do they
remain BPS as we add branes?

A finite-rank relation can both remove a graviton product and cause
the \(Q\)-variation of another operator to vanish. To track such
states across ranks, Chang and Lin~\cite{CL} introduce a common
complex of operators, the \emph{holographic covering}, whose projection to
rank \(N\) imposes the finite-\(N\) relations. Cohomology classes
admitting \(Q\)-closed lifts to the covering span the \emph{monotone}
subspace \(\M_N\), while its orthogonal complement consists of
\emph{fortuitous} states.

After removing the free center-of-mass tensor, let \(\Hh_N\) denote
the local \(Q\)-cohomology, \(G_N\) its graviton subalgebra and
\(X_N=\Hh_N/G_N\) the non-graviton quotient. On the tensor branch,
two protected scalars assign a pair of complex coordinates to each
brane. We assume that their symmetric polynomials generate the scalar
ring at the conformal point with the same relations. Using sphere
Ward identities, we show that \(X_N\) vanishes upon inverting the
discriminant of a generic linear combination of the two scalars.
Thus non-graviton classes are supported where two branes coincide
in both coordinates. A relation that holds on separated branes can
therefore fail at the conformal point.

We look for these states by comparing the M5 index with the graviton
index at the same rank. \paperref{Table}{tab:bounds} lists rotation singlets
\([0,0]\) of \(SU(3)_{\rm rot}\) at fixed \(r=2\Delta-R_1-R_2\)
and \(SU(2)_F\) highest weight \(\ell\). Here \(\Delta\) is the scaling
dimension and \(R_1,R_2\) are the two \(SO(5)_R\) Cartan charges
(\paperref{Section}{sec:setup}). We count each flavor multiplet once.

The index \(I=B-F_{\rm tot}\) counts bosons minus fermions.
Subscripts \(G\) and \(X\) refer to \(G_N\) and \(X_N\).
Given a lower bound \(B_G^{\rm low}\) on graviton bosons and an upper
bound \(F_G^{\rm up}\) on graviton fermions, we have
\[
 F_X=F_{\rm tot}-F_G\ \ge\ F_X^{\rm low}
       =B_G^{\rm low}-I-F_G^{\rm up}.
\]

\begin{table}[!htbp]
\centering
\small
\begin{tabular}{@{}clccrrrc@{}}
\toprule
Theory & Space & \(r\) & \(\ell\) & \(I\) & \(B_G^{\rm low}\) & \(F_G^{\rm up}\) & \(F_X^{\rm low}\)\\
\midrule
\(A_1\) & full &54&4& \(5\,987\)&\(5\,988\)&0&1\\
\(A_2\) & primary &48&0&\(-2\)&76&77&1\\
\(A_3\) & primary &57&3&\(-226\)&\(8\,648\)&\(8\,873\)&1\\
\(A_3\) & primary &60&4&\(-386\)&\(20\,371\)&\(20\,756\)&1\\
\bottomrule
\end{tabular}
\caption{The \(A_1\) quintet of Kim, Lee and Song is counted in the full
cohomology, including descendants. The last three rows count primaries
of the residual superconformal algebra commuting with \(Q\).}
\label{tab:bounds}
\end{table}

On three branes at \((r,\ell)=(48,0)\), the proposed M5 index \(I=-2\)
and \(B_G\ge76\) require at least 78 fermions. Scalar relations and
their descendants allow up to 80 graviton fermions. We derive a
further relation \(W_{20}=0\) at charge \(r=20\) by acting on scalar
relations with modes of the cubic multiplet. Products of \(W_{20}\)
lower the bound to 77, so \(F_X\ge1\). We assume that no extra contact term
modifies the cubic Ward identity (\paperref{Section}{sec:cubic}). For four
branes we also assume the module Jacobi identity of \paperref{Appendix}{sec:jac}.

In all three primary channels the upper bound from relations and
the lower bound from tensor evaluation agree at every \(K=R_1+R_2\).
On three branes this fixes \(B_G=76\) and \(F_G=77\), giving
\[
 I_X=I-(B_G-F_G)=-2-(76-77)=-1 .
\]
Both four-brane channels also give \(I_X=-1\). Each channel thus
contains one more fermionic than bosonic primary outside \(G_N\).
The index allows additional boson--fermion pairs.

Can a fermion outside \(G_N\) be monotone? In a strict
covering the relations decrease with rank and no nonzero operator
vanishes at every rank. We assume that each KK graviton product
has a \(Q\)-closed lift that projects to the corresponding product
both at \(N\) and at a common large rank (\hyperlink{hyp.1}{H1}).
At \((48,0)\) the products are independent at large rank and give \(28\,529\) fermionic lifts,
including descendants. We also assume that at fixed charges the
fermionic cohomology of the covering embeds in the perturbative
KK spectrum (\hyperlink{hyp.2}{H2}). The lifts exhaust its \(28\,529\) fermionic states,
leaving no room for a monotone fermion outside \(G_3\).
The same argument in all four channels gives
\begin{equation}
 \M_{N,\gamma}^F=G_{N,\gamma}^F,\qquad \gamma=(r,\ell,[0,0]).
 \label{eq:main}
\end{equation}
Here \(F\) denotes the fermionic subspace at fixed charges \(\gamma\).
Thus every monotone fermion in these channels is a graviton.
The excess fermions are therefore fortuitous.

The primary indices in the last three rows of \paperref{Table}{tab:bounds}
come from the conjectured Bullimore--Mouland instanton
formula~\cite{Bullimore:2026itn,BM}. We compute them independently
from the dual M2-brane perspective. In the grand canonical index of level-one ABJM theory,
a stack of \(N\) coincident M5-branes appears as a pole, while the
inverse expansion organizes finite-\(N\) corrections by the number of
wrapped M2-branes~\cite{Chen,O}. Working directly with the \(U(n)\)
ADHM localization integral, we prove that M2 ranks \(0\le n\le d\)
determine the M5 pole coefficients at every \(N\) through total
degree \(d\) in the rotation fugacities. All \(2\,024\) coefficients
through degree~21 match the Bullimore--Mouland formula at all \(N\)
simultaneously.

All three primary channels in \paperref{Table}{tab:bounds} lie on the line
\(r-3\ell=48\), and the ADHM data through degree~21 suffice to
reproduce their primary indices \(-2,-226,-386\) without using the
instanton formula (\paperref{Section}{sec:rays}, \paperref{Table}{tab:m2totals}).
The wrapped-M2 expansion tracks how the primary index changes
as we lower \(N\) along this line. It stays at its large-\(N\) value
for \(N>11+\ell\). At \(N=11+\ell\) a single wrapped M2-brane
contributes \(-1\), matching the loss of one scalar graviton.

In a \(3+1\) split the relative scalar \(\sigma\) carries
\((r,\ell)=(3,1)\). We conjecture that the \((57,3)\) and
\((60,4)\) channels contain primaries that reduce to \(\sigma^3\Omega\)
and \(\sigma^4\Omega\) for the same non-graviton primary \(\Omega\)
at \((48,0)\) on three branes (\hyperlink{conj.one}{Conjecture~1}). Multiplication by \(\sigma\)
changes the charges, so neither dressing gives a fixed-charge lift
of \(\Omega\).

Chang and Lin~\cite{CL} proposed that fortuitous states account for
supersymmetric black hole entropy~\cite{Strominger:1996sh,Maldacena:1999bp,Bena:2007kg}. In the D1--D5 CFT, Chang
and Zhang~\cite{Chang:2026oeo} track the eigenvalues of the lifting Hamiltonian as
the rank varies.\footnote{They report overlapping work by Hughes and Shigemori~\cite{Hughes:2026xxx}.}
Studies of the symmetric orbifold~\cite{Aharony:2024fid,Eberhardt:2018ouy,Eberhardt:2019ywk,Lunin:2000yv,Lunin:2001pw,Pakman:2009zz} and its deformations~\cite{Gava:2002xb,Avery:2010er,Guo:2019ady,Guo:2020gxm,Gaberdiel:2024nge,Bintanja:2026uwk}
relate bulk spectra and indices~\cite{Deger:1998nm,deBoer:1998kjm,Hughes:2026par,deBoer:1998us,Hughes:2026qqn,Lee:2025veh,Lee:2026xzq} to individual BPS sectors~\cite{Chang:2025rqy,Hughes:2025car,Chang:2025wgo,Giusto:2026rpl,Chae:2026vgn,Belin:2026vfd}.
Related work explores integrability, spectral statistics~\cite{Gaberdiel:2023lco,Gaberdiel:2025smz,Frolov:2023pjw,Gaberdiel:2026uaw,Zhang:2026jnf,Benjamin:2026woz}
and BPS observables~\cite{Chen:2026brc,Chen:2024oqv,Chen:2026vml}. In four-dimensional \(\mathcal N=4\)
Yang--Mills theory one can construct non-graviton operators~\cite{Budzik:2023vtr,Chang:2022mjp,Choi:2022caq,Chang:2023zqk,Kim:2026mch},
study their products and dressings~\cite{HairSU2,HairSU3,Fusion,deMelloKoch:2026cvn,Kim:2026vhg} and analyze quantum lifting~\cite{Chang:2025mqp,Choi:2025bhi,Budzik:2025zvu,KLM1,Li:2026eub,KLM2}.\footnote{For an exploratory weak-coupling calculation see~\cite{claude}.}
Fortuity also occurs in SYK, matrix models and BMN sectors~\cite{Chang:2024lxt,Chen:2025sum,Gadde:2025yoa,Gaikwad:2025ugk,deMelloKoch:2026sbd}
and in holographic theories~\cite{Kim:2025vup,Choi:2025pqr,Choi:2026faq} including ABJM~\cite{Belin:2025hsg,Behan:2025hbx,Behan:2026her}.

For M5-branes the scalar ring~\cite{BLRvR}, tensor branch~\cite{CDY} and proposed
index~\cite{Bullimore:2026itn,BM} give access to BPS states despite the lack of a weakly
coupled description of \(Q\). Kim, Lee and Song~\cite{KLS} found the
two-brane quintet and gave the scalar relations underlying \(W_{20}\).
We use six-dimensional shortening and OPE selection rules~\cite{Index,CDI,EFS}.\footnote{For a current multiplet with six-dimensional \((1,0)\) supersymmetry see~\cite{Kuzenko:2015xiz}.}
Related four-dimensional methods use protected relations~\cite{Agarwal:2018zqi,Kang:2025zub,Kang:2026nge,Kang:2026ona,Kang:2026ney,Annamalai:2026sdh} and
holomorphic operations~\cite{Budzik:2022mpd,Budzik:2023xbr,Bomans:2023mkd}. For six-dimensional indices see
also work on localization, defects and self-dual strings~\cite{KK,Kim:2012qf,Bullimore:2014upa,KimRazamat:toappear} and
modular methods~\cite{Gadde:2020bov,Lockhart:2012vp,Narukawa:2003ltf}. The giant graviton expansion~\cite{Arai:2020uwd,Imamura:2022aua,Hayashi:2024aaf}
leads to the M5 pole prescription~\cite{Chen} and the inverse expansion in
wrapped M2-branes~\cite{O}. We use level-one ABJM theory~\cite{ABJM} and its
proposed ADHM description~\cite{O,BK}.

We first locate the support of non-graviton classes
(\paperref{Section}{sec:disc}), bound their multiplicities
(\paperref{Section}{sec:counts}) and establish fortuity under
\hyperlink{hyp.1}{H1} and \hyperlink{hyp.2}{H2} (\paperref{Section}{sec:cover}).
We then derive the indices from ABJM theory (\paperref{Section}{sec:interpolate})
and conclude in \paperref{Section}{sec:end}. The details of the tensor,
covering and index calculations appear in \paperref{Appendix}{sec:computation},
\paperref{Appendix}{sec:limit} and \paperref{Appendix}{sec:expansion}, respectively.
\paperref{Appendix}{sec:alternative} studies how to replace \hyperlink{hyp.2}{H2}
and \paperref{Appendix}{sec:geometry} gives criteria for the conjectured dressings.

\section{Coincident M5-branes and the scalar discriminant}
\label{sec:disc}
A graviton relation on separated branes need not hold when the branes
coincide. To see where the two descriptions can differ, we follow
a non-graviton class as we separate the branes in the two complex
directions selected by \(Q\). We will show that multiplying the class
by a power of a scalar discriminant takes it into the graviton sector.

\subsection{Six-dimensional \texorpdfstring{\((2,0)\) \(Q\)}{(2,0) Q}-cohomology and the tensor branch}
\label{sec:setup}

In radial quantization a local operator creates a state on \(S^5\)
of energy \(\Delta\), its scaling dimension. The even part of the
superconformal algebra \(\mathfrak{osp}(8^*|4)\) is
\(\mathfrak{so}(6,2)\oplus\mathfrak{so}(5)_R\) \cite{CDI,BLRvR}.
We use the spin groups
\(\mathrm{Spin}(6)\simeq SU(4)\) for spatial rotations and
\(\mathrm{Spin}(5)_R\simeq USp(4)_R\) for transverse rotations.
Let \(J_i\) be the angular momenta in the three orthogonal planes
of \(\mathbb R^6\), and \(R_1,R_2\) the two orthogonal R-weights.
In the notation of \paperref{Table}{tab:notation},
\[
 J=J_1+J_2+J_3,\qquad K=R_1+R_2,\qquad \mu=R_1-R_2 .
\]
For the nilpotent Poincar\'e supercharge \(Q\) we choose
\[
 (\Delta,J_1,J_2,J_3,R_1,R_2)_Q=\tfrac12(1,-1,-1,-1,1,1).
\]
This corresponds to \(h_i=(J_1,J_2,-J_3)_i\) and \(k=K/2\)
in \cite[Eqs.~(3.13), (3.21)]{Index}. In the normalization of
\cite[Eq.~(4)]{KLS} the BPS bound reads
\begin{equation}
 \delta_Q=\{Q,Q^\dagger\}=\Delta-2K-J\ge0,\qquad
 r=2\Delta-K=3K+2J+2\delta_Q .
 \label{eq:charges}
\end{equation}
If a local operator \(v\) in the complex \(\cC_N\) obeys \(Qv=0\)
and \(\delta_Q v=\lambda v\) with \(\lambda>0\), then
\(v=Q(Q^\dagger v/\lambda)\). Each class therefore has a unique
harmonic representative,
\[
 \Hh_N=\ker Q/\im Q \ \simeq\ \ker\delta_Q
       =\ker Q\cap\ker Q^\dagger .
\]
The charge \(r\) commutes with \(Q\) and grades the index by
\(q^{r/2}\) as in \cite[Eq.~(4)]{KLS}. Our flavor weight \(\mu\)
is the negative of the exponent of the flavor fugacity there. The charge \(K\)
resolves harmonic representatives but changes under \(Q\), so it
cannot supply an independent index fugacity.

The choice of \(Q\) singles out three complex directions on
\(\mathbb R^6\). The commuting algebra on cohomology has
complexification \(\mathfrak{osp}(6|2)\) \cite[Sec.~3.5]{Index}.
Its compact nonabelian symmetries are \(SU(3)_{\rm rot}\), which
rotates these directions, and \(SU(2)_F\), whose Cartan is \(\mu\).
We write \([p,q]\) for the rotation Dynkin labels and \(\mathbf
V_\ell\) for the flavor representation with weights
\(\ell,\ell-2,\ldots,-\ell\). In particular, \(\ell=4\) denotes a
quintet. The three holomorphic translations transform in \([1,0]\)
and the six odd raising operators form a flavor doublet of rotation
triplets, \(\mathbf V_1\otimes[0,1]\).

On harmonic states the height \(h\) measures the charge above
the scalar value and fixes the statistics,
\[
 h=r-3K=2J,\qquad (-1)^{\mathsf F}=(-1)^{2J}=(-1)^{r-K}.
\]
Averaging \eqref{eq:charges} over rotation Weyl images cancels
the angular momenta, giving \(\Delta\ge2K\) and hence \(h\ge0\). At fixed angular momenta the R-symmetry images of the bound give
\[
 \Delta-J\ge2\max(|K|,|\mu|).
\]
On a harmonic state \(\Delta-J=2K\), so \(K\ge|\mu|\).

\begin{table}[!htbp]
\centering\small
\renewcommand{\arraystretch}{1.13}
\begin{tabular}{@{}ll@{}}
\toprule
Symbol & Meaning in the state count\\
\midrule
\(N\) & Number of M5-branes, with interacting algebra \(A_{N-1}\)\\
\(r,K,h\) & Index charge \(2\Delta-K\), total R-weight and height \(r-3K\)\\
\(\ell,\mu,[p,q]\) & Flavor highest weight, flavor weight and rotation representation\\
\(\phi_I,\varphi_I\) & Protected scalar doublet on the \(I\)-th brane\\
\(\Rev_N,\ G_N\) & Scalar ring and graviton subalgebra of \(\Hh_N\)\\
\(X_N,\ \cP\) & Quotient \(\Hh_N/G_N\) and primary projection \eqref{eq:primary}\\
\bottomrule
\end{tabular}
\caption{Conventions for local operators. Each copy of \(\mathbf V_\ell\)
counts once, irrespective of its dimension.}\label{tab:notation}
\end{table}

On the tensor branch each brane \(I=1,\ldots,N\) carries an
abelian tensor multiplet with five real scalars \cite[Sec.~2]{CDY}.
Two complex components have \(K=1\). They form a flavor doublet
\((\phi_I,\varphi_I)\) with \(\mu=+1,-1\), respectively.
Both have \(\Delta=2\) and \(r=3\). The fifth real direction is neutral.

We assume a regular,
graded-commutative operator product expansion (OPE) in cohomology
and a unitary residual action. For the ultraviolet (UV) scalar ring
at \(h=0\) we adopt the quarter-BPS ring of \cite[Eq.~(2.3)]{BLRvR},
specialized to type \(A_{N-1}\),
\begin{equation}
 \Rev_N=\left(\C[\phi_I,\varphi_I\,|\,1\le I\le N]/
 \left(\textstyle\sum_I\phi_I,\sum_I\varphi_I\right)\right)^{S_N},
 \qquad p_{ab}=\sum_I\phi_I^a\varphi_I^b .
 \label{eq:ring}
\end{equation}
The two linear constraints remove the free center of mass.
The Weyl group \(S_N\) permutes the branes. We use \(p_{ab}^{(N)}\)
when several stacks occur.

A single KK graviton at level \(k\ge2\) belongs to a half-BPS
multiplet whose scalar primary has \(\Delta=2k\) \cite{BLRvR,Index}.
In cohomology its flavor multiplet is generated from \(p_{k0}\)
by lowering, giving the \(k+1\) polarizations \(p_{k-b,b}\).
The bulk tower is infinite, but at finite \(N\) the power sums of
degrees \(2,\ldots,N\) already generate \(\Rev_N\).
Indeed, inclusion--exclusion on products of power sums gives
\[
 \sum_{\substack{I_1,\ldots,I_m\\\text{pairwise distinct}}}
 \prod_{j=1}^{m}\phi_{I_j}^{a_j}\varphi_{I_j}^{b_j}.
\]
Up to multiplicity these are all the symmetric orbit sums.
Applying Newton's identities to the \(N\) numbers \(\phi_I+t\varphi_I\)
and comparing powers of \(t\) expresses every \(p_{ab}\) with
\(a+b>N\) in terms of lower degrees.

We call the subalgebra generated by these multiplets and their
surviving descendants \(G_N\). Products are denoted by juxtaposition.
Since \(\Rev_N\subset G_N\), the quotient \(X_N=\Hh_N/G_N\) is
an \(\Rev_N\)-module. Thus a scalar can annihilate a class of
\(X_N\) simply by taking its representative into \(G_N\).
This is the sense in which we will localize the excess states.

\subsection{Ward identities on a small sphere}
\label{sec:wardops}

To turn a scalar relation into one with spin we integrate a
descendant over a small sphere around a second operator.
We need two moments of the stress-tensor multiplet. The constant
moment generates flavor rotations. The first moment measures the
charge \(r\) of the enclosed operator.

Let \(P_i\) generate translation in the \(i\)-th holomorphic
direction \(\xi_i\) of \(\C^3\), and let \(q_i,\bar q_i\) be the
two flavor components of the surviving Poincar\'e supercharges.
Their \((r,K,\mu)\) increments are \((1,0,-1)\) and \((1,0,1)\).
The only nonzero anticommutator is
\[
 \{q_i,\bar q_j\}=-\epsilon_{ijk}P_k,\qquad \epsilon_{123}=1,
\]
with summation over \(k\). Antiholomorphic translations, in contrast,
are \(Q\)-exact. Choose supercharges \(G_i^{\rm anti}\) such that
\(\{Q,G_i^{\rm anti}\}=\partial_{\bar i}\). Acting twice with
\(\sum_i d\bar\xi_i\,G_i^{\rm anti}\) on a closed operator \(s\)
gives its \((0,2)\)-form descendant \(s^{(2)}\), up to normalization.
Together with the holomorphic volume form \(d^3\xi\) this gives a
five-form. For a holomorphic polynomial \(f\) and an insertion \(v\)
at the center, set
\begin{equation}
 \mathcal J_f(s)v=\int_{S^5} d^3\xi\wedge f(\xi)\,s^{(2)}(\xi)v(0).
 \label{eq:ward}
\end{equation}
The charges \((\Delta,K,\mu)\) of \(G_i^{\rm anti}\) are
\((\tfrac12,-1,0)\), as follows from its anticommutator with \(Q\).
Each \(d\bar\xi_i\) contributes \(-1\) to the scaling weight, so
each descent shifts the three charges by \((-\tfrac12,-1,0)\).
For \(f\) homogeneous of degree \(\nu\), the factor \(d^3\xi\,f\)
contributes another \(-3-\nu\). The net change from \(v\) to
\(\mathcal J_f(s)v\) is therefore
\[
 (\delta\Delta,\delta K,\delta\mu)
   =(\Delta_s-4-\nu,\ K_s-2,\ \mu_s).
\]

On scalars write \(\{a,b\}=\mathcal J_1(a)b\). We assume that descent
at separated points acts on cohomology and respects translations
and supersymmetry. Deforming the sphere around a product at the
center into two small spheres gives a derivation in the second slot.
For a product on the sphere we Taylor expand the uncontracted
factor, \(a(\xi)=\sum_\alpha \xi^\alpha(P^\alpha a)(0)/\alpha!\).
For even sources the two choices give
\begin{equation}
 \mathcal J_f(ab)v=\sum_{\alpha\ge0}
 \frac{ (P^\alpha a)\mathcal J_{\xi^\alpha f}(b)v+
        (P^\alpha b)\mathcal J_{\xi^\alpha f}(a)v}{\alpha!}.
 \label{eq:taylor}
\end{equation}
Here \(\alpha\) is a three-component multi-index, and odd sources carry
the corresponding Koszul signs.

The six-dimensional \((2,0)\) theory is an isolated superconformal
field theory. Superconformal symmetry tightly constrains the OPEs
of the protected half-BPS multiplets from which we build the
composite insertions below. At finite \(N\), however, we cannot
exclude higher-point contact terms. For instance, the two first
descendants in \(a^{(1)}\wedge b^{(1)}\) could contract jointly
with \(v(0)\). We therefore assume that \eqref{eq:taylor}
extends to these composite insertions without extra contact terms, and
that scalar zero modes obey the Jacobi identity on the scalar ring. For
four branes we also need a module Jacobi identity on a spinning operator
(\paperref{Appendix}{sec:jac}). These are additional assumptions beyond the
flavor-current argument of \cite[App.~A]{KLS}.

We normalize the flavor generators by
\[
 J_+\varphi=\phi,\quad J_-\phi=\varphi,\quad
 J_+\phi=J_-\varphi=0,\qquad [J_+,J_-]=J_0 .
\]
On a state of flavor weight \(\mu\), \(J_0\) acts by \(\mu\).
For cyclic \(i,j,k\) the stress multiplet contains the flavor singlet
\[
 Z_i=\tfrac12\big(\bar q_j\bar q_k p_{02}-P_i p_{11}\big).
\]
We use the following Ward identities,
\begin{equation}
 \begin{gathered}
 \mathcal J_1(p_{20})=2J_+,\qquad
 \mathcal J_1(p_{02})=-2J_-,\qquad
 \mathcal J_1(p_{11})v=-\mu v,\\
 \sum_{i=1}^3\mathcal J_{\xi_i}(Z_i)v=-\tfrac r2 v .
 \end{gathered}
 \label{eq:stress}
\end{equation}
The first line fixes the scalar zero modes. The last line is our
assumption on the first moment of the stress multiplet.
\paperref{Appendix}{sec:chart} checks the normalization.

\subsection{Localization to coincident branes}
\label{sec:localization}
The locus where two branes share a \(\phi\)-coordinate is the zero set of the discriminant
\[
 \D_\phi=\prod_{I<J}(\phi_I-\phi_J)^2 .
\]
For any weight vector \(v\in\Hh_N\) we claim that
\begin{equation}
 \boxed{\quad \D_{\phi}^{\,\lceil \kappa(v)\rceil}v\in G_N,\qquad
 \kappa(v)=\frac{r-2K-\mu}{2}.\quad}
 \label{eq:torsion}
\end{equation}
To prove \eqref{eq:torsion}, we first build a scalar relation
multiplying \(p_{02}\) by \(\D_\phi\), apply \(\bar q_j\bar q_k/2\)
to expose the stress-multiplet operator \(Z_i\), and then act with the
first moments \(\mathcal J_{\xi_i}\), summed over \(i\), to express
\(\D_\phi v\) in terms of states of lower \(\kappa\).

Regard \(\phi^a=(\phi_I^a)_{I=1}^N\) as a column vector. The centered
columns \(u_a=\phi^a-(p_{a0}/N)\mathbf1\) (\(1\le a<N\)) have Gram
matrix \(g\) and pairings \(b_a\) with \(\varphi\),
\[
 g_{ab}=p_{a+b,0}-\frac{p_{a0}p_{b0}}{N},\qquad
 b_a=p_{a1},\qquad 1\le a,b<N .
\]
Write \(d_g=\det g\) and \(\widehat g=\ad(g)\) for its determinant
and adjugate. Consider the \(N\times N\) matrix
\(M=(\mathbf1,u_1,\dots,u_{N-1})\). Since each \(u_a\) is orthogonal
to \(\mathbf1\) and \(\mathbf1^{\mathsf t}\mathbf1=N\), the Gram
matrix \(M^{\mathsf t}M\) is block diagonal with determinant
\(N d_g\). Adding \((p_{a0}/N)\mathbf1\) back to each column \(u_a\)
turns \(M\) into the Vandermonde matrix
\((\mathbf1,\phi,\dots,\phi^{N-1})\) without changing its
determinant, so \(N d_g=\D_\phi\). Replacing \(\mathbf1\) by
\(\varphi\) gives \(N\) columns all orthogonal to \(\mathbf1\), which
are linearly dependent in \(\C^N\). Their Gram determinant therefore
vanishes, yielding
\begin{equation}
 N d_g=\D_{\phi},\qquad
 \det\begin{pmatrix} p_{02} & \boldsymbol b^{\mathsf t} \\
 \boldsymbol b & g \end{pmatrix}
 = p_{02} d_g-\boldsymbol b^{\mathsf t}\widehat g\,\boldsymbol b=0 .
 \label{eq:gram}
\end{equation}
For cyclic \(i,j,k\) the shortening conditions give
\[
 \mathcal X_{a,j}=\bar q_j b_a,\qquad
 \bar q_j\bar q_k b_a=\frac{P_i p_{a+1,0}}{a+1}.
\]
Since \(\bar q\) annihilates each pure power sum \(p_{m0}\), it
annihilates both \(d_g\) and \(\widehat g\). Applying
\(\bar q_j\bar q_k/2\) to the second relation in \eqref{eq:gram} and
using \(\tfrac12\bar q_j\bar q_k p_{02}=Z_i+\tfrac12 P_i p_{11}\)
then yields
\begin{equation}
 d_g(Z_i+\tfrac12P_i p_{11})=\sum_{a,b}(\widehat g)_{ab}
 \left(\mathcal X_{a,j}\mathcal X_{b,k}+b_a\,\frac{P_i p_{b+1,0}}{b+1}\right).
\end{equation}
Apply \(\sum_i\mathcal J_{\xi_i}(\,\cdot\,)v\) to both sides.
In each term of \eqref{eq:taylor} the factors outside the moment
belong to \(G_N\). We track the weight of the state on which they
act. Since \(2\kappa=h+(K-\mu)\ge0\), the shifts derived below
\eqref{eq:ward} give
\[
 \delta h=h_s-2\nu,\qquad \delta(K-\mu)=K_s-\mu_s-2,\qquad
 \delta\kappa=\kappa(s)-1-\nu .
\]
For the first moment, \(\nu=1\), these shifts are
\[
 \begin{array}{c|cccccc}
 s & p_{a0}& b_a &\mathcal X_{a,j}&P_i p_{b+1,0}&Z_i&P_i p_{11}\\ \hline
 \delta\kappa & -2&-1&-1&-1&0&0
 \end{array}\, .
\]
Each further power of \(\xi\) lowers \(\kappa\) by one more.
Expanding \(d_g\) or \(\widehat g\) in pure power sums reduces
moments of either to the first column. Thus only the last two
columns can leave \(\kappa\) unchanged.
The \(Z_i\) moments sum to \(-r/2\) by \eqref{eq:stress}.
For the translation term, integration by parts gives
\[
 \mathcal J_{\xi_i}(P_i p_{11})=-\mathcal J_1(p_{11}) .
\]
The three translation terms thus contribute \(3\mu/2\) in total. We obtain
\begin{equation}
 -\tfrac12(r-3\mu)d_g v=\sum_\beta g_\beta v_\beta,\qquad
 g_\beta\in G_N,\qquad \kappa(v_\beta)\le \kappa(v)-1 .
 \label{eq:rec}
\end{equation}
The Taylor sums terminate because \(\delta h=h_s-2\nu\) and the
resulting height cannot be negative. If \(\kappa=0\), then \(h=0\)
and \(K=\mu\), so \(v\) is a highest-weight scalar in
\(\Rev_N\subset G_N\). Otherwise
\(r-3\mu=h+3(K-\mu)\ge2\kappa>0\).
We can therefore solve for \(d_g v\) and induct on \(\lceil\kappa\rceil\).
Multiplying \eqref{eq:rec}
by \(\D_\phi^{\lceil\kappa\rceil-1}\) brings every term on the
right into \(G_N\). \equationref{eq:gram} then proves \eqref{eq:torsion}.

If the pairs \((\phi_I,\varphi_I)\) are distinct, a generic linear
combination of the two scalars separates all branes. Inverting
the corresponding discriminant and applying \eqref{eq:torsion}
to each rotated weight component sets \(X_N\) to zero on this open set.

For example, let \([v]\) be the class in \(X_3\) of a fermionic
primary at \((r,\ell)=(48,0)\) with trivial rotation quantum numbers.
By the shortening bound \eqref{eq:short} in \paperref{Appendix}{sec:low},
\(K\ge3\), so \(\kappa=24-K\le21\). Thus
\[
 2\D_\phi=p_{20}^3-6p_{30}^2,\qquad \D_\phi^{21}[v]=0
 \quad\text{in }X_3 .
\]
At the configuration \(\phi=(1,1,-2)\) the discriminant vanishes while
both power sums are nonzero. The bound need not imply annihilation
by either power sum separately. It allows a third brane at finite
separation from a coincident pair. The fifth real position is also
unconstrained, a freedom we use in the neutral split of
\paperref{Appendix}{sec:split}.

To count gravitons we also need their images on the generic
tensor branch. We assume that the Ward and shortening identities
continue to hold after inverting the discriminant and labelling
the individual branes. The residual action must agree wherever
two choices of polarization both separate the branes.
Let \(\T_N\) be the graded-commutative algebra generated by the
centered scalars, the tensor fermions \(\psi_{Ii}\) and their
holomorphic derivatives. On each brane we impose the divergence equation
\(\sum_i P_i\psi_{Ii}=0\) and all its holomorphic derivatives. Then
\begin{equation}
 \Hh_N[\D_{\phi}^{-1}]=G_N[\D_{\phi}^{-1}]
 \simeq \big(\T_N[\D_{\phi}^{-1}]\big)^{S_N}.
 \label{eq:local}
\end{equation}
On a single tensor we suppress \(I\). With \(\epsilon_{123}=1\) and summation over \(k\),
we use
\begin{align}
 q_i \phi=\bar q_i \varphi=\psi_i,\qquad &q_i \varphi=\bar q_i \phi=0,\nonumber\\
 q_i\psi_j=-\epsilon_{ijk}P_k \varphi,\qquad
 &\bar q_i\psi_j=\epsilon_{ijk}P_k \phi.
 \label{eq:letters}
\end{align}
\paperref{Appendix}{sec:chart} derives this action on the generic tensor
branch and shows that there are no further relations there.
The two polarizations can introduce denominators only in powers
of \(\D_\phi\) and \(\D_\varphi\), respectively. These discriminants
are coprime in the polynomial ring of the labelled branes. Since the
two evaluations agree wherever both are defined, all denominators
cancel (\paperref{Appendix}{sec:chart}). We obtain a polynomial map
\(\Phi:\Hh_N\to\T_N^{S_N}\). Passing to quotients gives
\begin{equation}
 0\longrightarrow\ker\Phi/\ker(\Phi|_{G_N})
 \longrightarrow X_N\longrightarrow
 \Phi(\Hh_N)/\Phi(G_N)\longrightarrow0 .
 \label{eq:two}
\end{equation}
Localization of \(\Phi\) gives the isomorphism \eqref{eq:local}.
Thus both \(\ker\Phi\) and \(X_N\) vanish wherever a polarization
separates the branes. The two terms flanking \(X_N\) in
\eqref{eq:two} describe different ways a non-graviton class can
survive at coincidence. Its representative may vanish on all free
tensors, or it may evaluate to a polynomial outside \(\Phi(G_N)\).
In particular, a vanishing tensor image alone cannot establish a
relation at the conformal point.

\section{Finite-rank relations and non-graviton fermions}
\label{sec:counts}
On three M5-branes the primary index in the rotation singlet at
\((r,\ell)=(48,0)\) is \(-2\). The 76 graviton bosons therefore
require at least 78 fermions. The scalar relations alone allow up
to 80 graviton fermions. We will show that products of a single
charge-20 primary relation lower this bound to 77.

\subsection{A secondary relation at charge 20}
\label{sec:cubic}
\begingroup
\setlength{\abovedisplayskip}{6pt plus 2pt minus 3pt}
\setlength{\belowdisplayskip}{6pt plus 2pt minus 3pt}
Since \(\ker\Phi\) can be nonzero at coincidence, we must derive
the relation in \(\Hh_3\) before using tensor evaluation to fix
its coefficients. We work in the four-dimensional highest-weight
space of flavor singlets in \([1,0]\) at \((r,K)=(20,6)\), which
contains two primaries and two descendants. Starting from two
multiplets of scalar relations found by Kim, Lee and Song
\cite[Eqs.~(D2)--(D3)]{KLS}---a flavor doublet \(\mathfrak n_\pm\)
of degree five and a triplet of degree six with highest weight
\(\mathfrak n_2\)---we obtain two independent relations at charge 20:
an ordinary descendant \(L_{\rm ord}\) from \(\mathfrak n_2\) and a
secondary Ward relation \(L_{\rm sec}\) from \(\mathfrak n_\pm\).
Combining them yields the primary relation \(W_{20}=0\).

Let \(\mathfrak g_4\) be the determinant of the matrix of quadratic
moments. The scalar ring \eqref{eq:ring} gives
\[
 \mathfrak g_4=p_{20}p_{02}-p_{11}^2,\qquad
 \mathfrak n_+=\mathfrak n_-=\mathfrak n_2=0,
\]
where
\begin{equation}
 \begin{aligned}
 \mathfrak n_+&=p_{02}p_{30}-2p_{11}p_{21}+p_{20}p_{12},\\
 \mathfrak n_-&=p_{02}p_{21}-2p_{11}p_{12}+p_{20}p_{03},\\
 \mathfrak n_2&=p_{20}\mathfrak g_4+6(p_{30}p_{12}-p_{21}^2).
 \end{aligned}
 \label{eq:rhos}
\end{equation}
To compare the two relations, choose the highest-weight translation
\(\partial=P_1\) and normalize the one-fermion descendants by
\[
 \Psi_i^{ab}=\frac{q_i p_{a+1,b}}{a+1},\qquad
 \Phi(\Psi_i^{ab})=\sum_I \phi_I^a\varphi_I^b\psi_{Ii},
 \qquad a+b\in\{1,2\}.
\]
The quadratic and cubic multiplets contain the operators
\begin{equation}
 \begin{aligned}
 Z&=\tfrac12(q_2q_3 p_{20}+\partial p_{11}),\\
 Z_+&=\tfrac14(q_2q_3 p_{30}+\partial p_{21}),\qquad Z_-=J_-Z_+ .
 \end{aligned}
\end{equation}
The flavor rotation \((\phi,\varphi)\mapsto(\varphi,-\phi)\)
takes \(q_i\) to \(\bar q_i\) and reverses the sign of \(p_{11}\).
Since \(Z\) is a flavor singlet, this gives precisely \(Z_1\) of
\eqref{eq:stress}. The two operators \(Z_\pm\) form a doublet.

We seek a flavor singlet of rotation type \([1,0]\) at \(r=20\),
\(K=6\). Its height \(h=2\) allows two odd raisings or one translation.
The six units of \(K\) can come from three quadratic multiplets
or two cubic ones. Each choice gives two highest weights before
imposing relations or removing descendants. In this order they are
\begin{align}
 \mathcal W_1&=\mathfrak g_4 Z,\nonumber\\
 \mathcal W_2&=p_{02}\Psi_2^{10}\Psi_3^{10}
 -p_{11}(\Psi_2^{10}\Psi_3^{01}+\Psi_2^{01}\Psi_3^{10})
 +p_{20}\Psi_2^{01}\Psi_3^{01},\nonumber\\
 \mathcal W_3&=p_{30}\partial p_{03}-3p_{21}\partial p_{12}
       +3p_{12}\partial p_{21}-p_{03}\partial p_{30},\nonumber\\
 \mathcal W_4&=\Psi_2^{20}\Psi_3^{02}-2\Psi_2^{11}\Psi_3^{11}
             +\Psi_2^{02}\Psi_3^{20}.
\end{align}
We claim that \(W_{20}=0\) in \(\Hh_3\), where
\begin{equation}
 W_{20}=(4\mathcal W_1-5\mathcal W_2)-(2\mathcal W_3+3\mathcal W_4).
 \label{eq:w}
\end{equation}
First act on the triplet with \(q_2q_3\) and project to the flavor
singlet by Haar averaging, denoted by \(\pr_0\). The two terms in
\(\mathfrak n_2\) give
\begin{align*}
 \pr_0 q_2q_3(p_{20}\mathfrak g_4)
    &=\tfrac{10}{3}(\mathcal W_1+\mathcal W_2),\\
 \pr_0 q_2q_3(p_{30}p_{12}-p_{21}^2)
    &=-\tfrac{5}{18}\mathcal W_3+\tfrac{10}{3}\mathcal W_4 .
\end{align*}
In the ordered basis above, the resulting relation is
\begin{equation}
 L_{\rm ord}=\tfrac35\pr_0 q_2q_3\mathfrak n_2=(2,2,-1,12).
\end{equation}
At \(\mu=0\) and the rotation weight of \(\partial\), counting all
descendants and interior weights of larger representations gives
\(10+9=19\) words (\paperref{Table}{tab:low}). Restricting to the
four highest weights \(\mathcal W_1,\ldots,\mathcal W_4\) and
projecting onto primaries leaves two independent combinations.
Because \(L_{\rm ord}\) is a total descendant, it removes neither.

For the second relation we use the moments
\(\mathfrak D_\pm=\mathcal J_1(Z_\pm)\) in
\(\mathbf V_1\otimes[1,0]\). By the charge rule below \eqref{eq:ward}, they shift
\((r,K,\mu)\) by \((5,1,\pm1)\), taking the doublet from \(r=15\)
to \(r=20\). By the derivation property we can act on each factor
separately. Below we list the quadratic input and the two output
spaces that can contribute to the singlet, including descendants.
\paperref{Appendix}{sec:low} excludes cancelling pairs in all three rows.
\begin{center}\small
\begin{tabular}{@{}cccl@{}}
\toprule
\(r\)&\(K\)&\((\ell,[p,q])\)& basis\\
\midrule
6&2&\((2,[0,0])\)&\(p_{20}\)\\
11&3&\((3,[1,0])\)&\(\partial p_{30}\)\\
14&4&\((2,[1,0])\)&\(p_{20}Z,\ p_{20}\partial p_{11}-p_{11}\partial p_{20},\
\Psi_2^{10}\Psi_3^{10}\)\\
\bottomrule
\end{tabular}
\end{center}
Of the two components of \(\mathbf V_1\otimes\mathbf V_2\),
only \(\mathbf V_3\) can pair with the remaining cubic to form
a singlet. The \(r=11\) row thus gives
\(\mathfrak D_+p_{20}\propto\partial p_{30}\).
With two half-BPS insertions the separated three-point superfunction
is fixed by its lowest component \cite[Sec.~3]{EFS}. We further
assume that the stress Ward identity gives a nonzero descendant
coupling and that no contact term modifies this channel. We can
then rescale both modes by the same factor. To fix the normalization
we use a single free tensor before removing the center of mass,
\[
 Z_+=\tfrac32\phi\psi_2\psi_3+
 \tfrac12\phi(\varphi\partial\phi-\phi\partial\varphi).
\]
In the Taylor rule \eqref{eq:taylor}, contracting \(\varphi\) against
\(p_{20}=\phi^2\) uses \(\{\varphi,\phi\}=-1\), while contracting
\(\partial\varphi\) introduces a minus sign upon integrating
\(\partial\) by parts onto the spectator factors. Together these two
contractions give
\begin{equation}
 -2\phi\left(\frac{\partial Z_+}{\partial \varphi}
 -\partial\frac{\partial Z_+}{\partial(\partial \varphi)}\right)
 =-3\phi^2\partial \phi.
\end{equation}
On the centered stack the \(1/N\) term in the bracket
(\paperref{Appendix}{sec:chart}) drops out against \(\sum_I\phi_I=0\).
Flavor covariance now gives
\[
 \left.
 \begin{pmatrix}\mathfrak D_+\\\mathfrak D_-\end{pmatrix}
 (p_{20},p_{11},p_{02})\right|_{\mathbf V_3}
 =-\partial
 \begin{pmatrix}
  p_{30}&p_{21}&p_{12}\\p_{21}&p_{12}&p_{03}
 \end{pmatrix}.
\]
The quadratic factors in \eqref{eq:rhos} thus contribute
\(+\mathcal W_3\) to the singlet below.

For a cubic, \(\mathbf V_1\otimes\mathbf V_3=\mathbf V_4\oplus\mathbf V_2\).
Only \(\mathbf V_2\) can pair with the remaining quadratic.
The middle term at \(r=14\) couples the triplet
\(p=(p_{20},p_{11},p_{02})\) antisymmetrically to \(\partial p\).
Its singlet contraction with \(p\) vanishes by antisymmetry in the
two identical triplets. The other terms give \(\mathcal W_1\) and
\(\mathcal W_2\), leaving no \(\mathcal W_4\) term. Hence
\[
 L_{\rm sec}=\mathfrak D_+\mathfrak n_- -\mathfrak D_-\mathfrak n_+
 =\alpha\mathcal W_1+\beta\mathcal W_2+\mathcal W_3 .
\]
Since \(\mathfrak n_\pm=0\) in \(\Hh_3\), the Ward identity already
implies \(L_{\rm sec}=0\) there. We now use \(\Phi\) to determine
\(\alpha,\beta\). On the three centered tensors define
\[
 \Psi_{\rm bil}=\sum_I\psi_{I2}\psi_{I3},\qquad
 \mathcal L_\partial=\sum_I
  (\varphi_I\partial\phi_I-\phi_I\partial\varphi_I).
\]
Regard \(\phi\) and \(\varphi\) as columns of three scalar values.
In \(\mathcal W_2\) the matrix contracting the fermions is
\[
 p_{02}\phi\phi^{\rm t}-p_{11}
 (\phi\varphi^{\rm t}+\varphi\phi^{\rm t})+p_{20}\varphi\varphi^{\rm t}
 =\mathfrak g_4\big(\mathbf 1_3-\tfrac13\boldsymbol e\boldsymbol e^{\rm t}\big),
 \qquad \boldsymbol e=(1,1,1)^{\rm t}.
\]
Indeed, the left side acts by \(\mathfrak g_4\) on both scalar
columns and kills \(\boldsymbol e\). For generic scalars these
vectors span the color space, so the polynomial identity holds
everywhere. Eliminating the third color in the cubic power sums gives
\[
 \bigl(\Phi\mathcal W_1,\Phi\mathcal W_2,\Phi\mathcal W_3\bigr)
 =\mathfrak g_4\bigl(\Psi_{\rm bil}+\tfrac12\mathcal L_\partial,
                    \Psi_{\rm bil},\mathcal L_\partial\bigr).
\]
The two-fermion and zero-fermion terms in \(\Phi(L_{\rm sec})\)
must vanish separately. Thus
\[
 \alpha+\beta=0,\qquad \tfrac12\alpha+1=0 .
\]
Combining the two Ward relations now gives
\begin{equation}
 L_{\rm sec}=(-2,2,1,0),\qquad
 \boxed{\quad 4W_{20}=-9L_{\rm sec}-L_{\rm ord}=0\quad\text{in }\Hh_3 .\quad}
 \label{eq:wzero}
\end{equation}

For four branes we act with the scalar mode \(D=\mathcal J_1(p_{30}/3)\)
on relations and their descendants. Each of the last four rows
of \paperref{Table}{tab:low} loses one primary. To obtain the tenth
relation at \(r=23\) we use the module Jacobi identity
\eqref{eq:jacobi} to fix the doublet component of \(D\) acting on a
quartic operator (\paperref{Appendix}{sec:low}). The three-brane argument
does not require this assumption.

\begin{table}[!htbp]
\centering\small
\begin{tabular}{@{}ccrrrr@{}}
\toprule
\(N\)&\((r,K,\ell,[p,q])\)&Dimension & Relation rank & Tensor rank & Primaries\\
\midrule
3&\((20,6,0,[1,0])\)&19&\(5\to6\)&13&\(2\to2\to1\)\\
4&\((23,7,1,[1,0])\)&52&\(9\to10\)&42&\(4\to4\to3\)\\
4&\((26,8,2,[1,0])\)&93&\(25\to26\)&67&\(10\to8\to7\)\\
4&\((27,8,1,[0,0])\)&384&\(113\to114\)&270&\(4\to3\to2\)\\
4&\((28,8,0,[2,0])\)&312&\(77\to78\)&234&\(9\to8\to7\)\\
\bottomrule
\end{tabular}
\caption{Dimensions and ranks at fixed Cartan weights \(\mu=\ell\)
and \([p,q]\), including descendants and weights of larger representations.
The relation rank is shown before and after the current action.
The last column counts primary copies of \(\mathbf V_\ell\otimes[p,q]\)
in the free space and in each successive quotient.}\label{tab:low}
\end{table}

\endgroup
\subsection{Counting excess fermions}
\label{sec:excess}
Even independent factors can give a total descendant,
\((P_i a)b+a(P_i b)=P_i(ab)\). We first divide out such
descendants, then impose relations. By unitarity, primaries
form the orthogonal complement of descendants and represent the quotient
\begin{equation}
 \cP \Hh =\Hh \big/\big(\textstyle\sum_i P_i \Hh +\sum_i q_i \Hh +
                              \sum_i \bar q_i \Hh \big).
 \label{eq:primary}
\end{equation}
We assume that \(G_N\) is a residual subrepresentation and that
\(\Phi\) intertwines the residual raising operators. Unitarity gives an
invariant complement to \(G_N\), so \(\cP G_N\) embeds in
\(\cP\Hh_N\). At fixed \(r\), rotation and flavor labels, the
primary index \(I=B-F_{\rm tot}\) therefore gives
\begin{equation}
 F_X=F_{\rm tot}-F_G\ \ge\ B_G^{\rm low}-I-F_G^{\rm up}.
 \label{eq:bound}
\end{equation}
We compute \(I\) from the proposed Bullimore--Mouland index
\cite{BM} and independently from the ADHM integral in
\paperref{Section}{sec:interpolate}. \paperref{Appendix}{sec:primary-projection}
justifies the projection of the index onto primaries.

Although the index sums over \(K\), each of \(P_i,q_i,\bar q_i\)
preserves it. At fixed \(K\), let \(w_K\) count primary words in
the free algebra of multiplets of degrees \(2,\ldots,N\). Products
of relations and their descendants remove at least \(a_K\)
independent combinations. Words independent on free tensors modulo
descendants are independent in \(\cP G_N\). Thus a lower bound
\(g_K^{\rm ten}\) on the tensor rank gives
\begin{equation}
 g_K^{\rm ten}\ \le\ \dim(\cP G_N)_{r,\ell,[0,0],K}\ \le\ w_K-a_K .
 \label{eq:sandwich}
\end{equation}
When these bounds meet, the sign \((-1)^{r-K}\) assigns the multiplicity to \(B_G\) or \(F_G\).

For three branes at \((48,0)\), products of \(W_{20}\) raise the
relation rank from 34 to 37 at \(K=11\) (\paperref{Table}{tab:three}).
At \(K=12\) they add 18 independent directions to the 126 scalar
relations, bringing the rank to 144. The tensor images of the
192 words span exactly \(192-144=48\) dimensions.
\begin{table}[!htbp]
\centering\small
\setlength{\tabcolsep}{5.4pt}
\begin{tabular}{@{}lrrrrrrrrr@{}}
\toprule
\(K\)&8&9&10&11&12&13&14&15&16\\
\midrule
\(w_K\)&3&6&24&100&192&147&54&20&5\\
Scalar relations&0&0&0&34&126&139&54&20&4\\
\(W_{20}\) products&0&0&0&3&53&63&20&3&0\\
Joint rank \(a_K\)&0&0&0&37&144&139&54&20&4\\
Increase in rank&0&0&0&\(\mathbf{3}\)&\(\mathbf{18}\)&0&0&0&0\\
\midrule
\(w_K-a_K\)&3&6&24&63&48&8&0&0&1\\
Tensor rank \(g_K^{\rm ten}\)&3&6&24&63&48&8&0&0&1\\
\bottomrule
\end{tabular}
\caption{Primary counts for \(A_2\) at \((48,0)\). The rank increase is relative
to the scalar relations. The last two rows give 76 bosons at even \(K\)
and 77 fermions at odd \(K\).}
\label{tab:three}
\end{table}

The bounds agree in every column. Only \(K=11\) changes the
fermionic count, lowering it from 80 to 77. The full singlet index
783 becomes \(I=-2\) after projection, so the 76 graviton bosons
require at least 78 fermions (\paperref{Figure}{fig:count}).
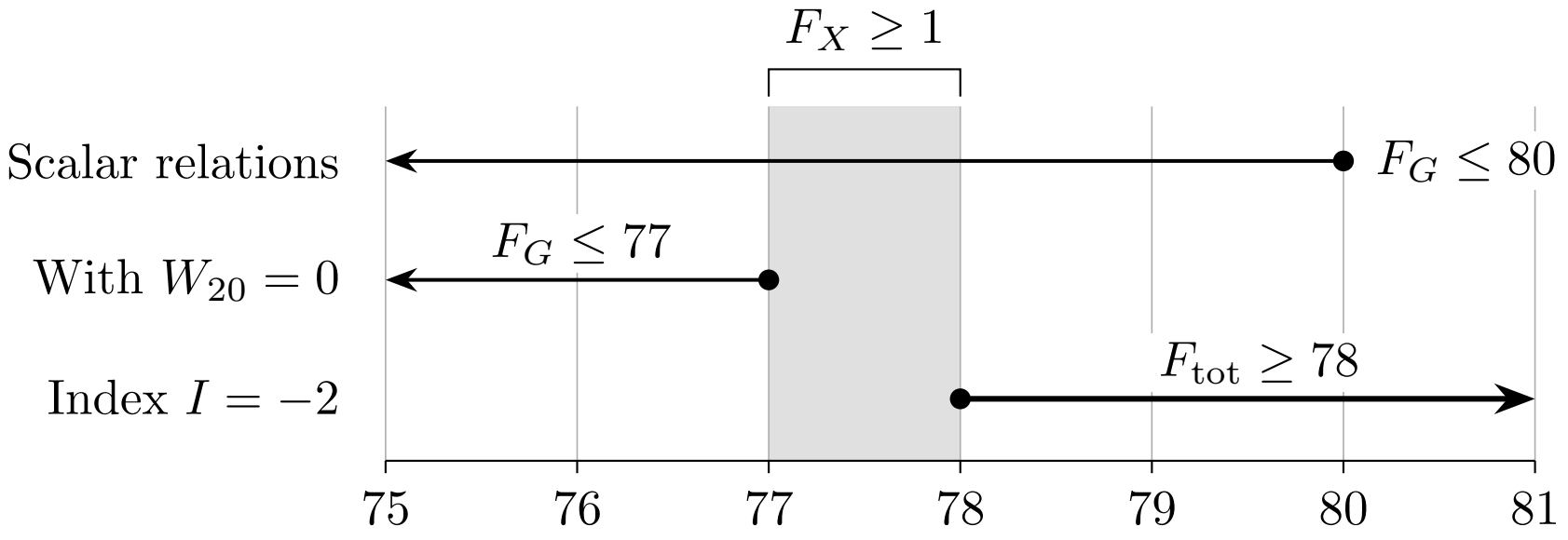
\begin{figure}[!htbp]
\centering
\begin{tikzpicture}[x=1.36cm,y=.88cm,>=Stealth,font=\small,
      lab/.style={fill=white,inner sep=1.7pt}]
\fill[black!12] (2,-.38) rectangle (3,2.48);
\foreach \i in {0,...,6}{
  \draw[black!32,line width=.3pt] (\i,-.38)--(\i,2.48);
  \draw (\i,-.38)--++(0,-.1) node[below]{\(\the\numexpr\i+75\relax\)};}
\draw (0,-.38)--(6,-.38);
\draw (2,2.56)--(2,2.78)--(3,2.78)--(3,2.56);
\node[above] at (2.5,2.78) {\(F_X\ge 1\)};
\node[left] at (-.14,2.04) {Scalar relations};
\node[left] at (-.14,1.08) {With \(W_{20}=0\)};
\node[left] at (-.14,.12) {Index \(I=-2\)};
\draw[->,line width=.75pt] (5,2.04)--(0,2.04);
\draw[->,line width=.75pt] (2,1.08)--(0,1.08);
\draw[->,line width=1.15pt] (3,.12)--(6,.12);
\foreach \p in {(5,2.04),(2,1.08),(3,.12)} \fill \p circle (2.1pt);
\node[lab,right] at (5.12,2.04) {\(F_G\le80\)};
\node[lab,above] at (1.02,1.13) {\(F_G\le77\)};
\node[lab,above] at (4.56,.17) {\(F_{\rm tot}\ge78\)};
\end{tikzpicture}
\caption{Fermionic primaries at \(N=3\), \((r,\ell)=(48,0)\).
Products of \(W_{20}\) lower the graviton bound from 80 to 77.
The index and the 76 graviton bosons require at least 78 fermions.}
\label{fig:count}
\end{figure}

Thus \(I_X=-2-(76-77)=-1\). We denote a non-graviton fermionic
primary by \(\Omega_{48}\). The index sums over \(K\) and leaves
its value for \(\Omega_{48}\) undetermined.

For four branes, evaluating scalar words on the centered tensors
gives five multiplets of relations modulo lower-degree relations
(\paperref{Appendix}{sec:primary-projection}). Their labels are
\[
 (K,\ell)=(6,2),\ (7,3),\ (8,4),\ (7,1),\ (8,0).
\]
We combine these with the four current relations in
\paperref{Table}{tab:low}. The full indices at \((57,3)\) and \((60,4)\) are \(-2\,834\) and
\(15\,597\). Projection gives \(-226\) and \(-386\), respectively.
\paperref{Table}{tab:four} gives the corresponding bounds in \eqref{eq:sandwich}.

\begin{table}[!htbp]
\centering\small\setlength{\tabcolsep}{4.4pt}
\begin{tabular}{@{}ccrrrr@{\hspace{2em}}crrrr@{}}
\toprule
&\multicolumn{5}{c}{\(A_3\), \((57,3)\)}&\multicolumn{5}{c}{\(A_3\), \((60,4)\)}\\
\cmidrule(lr){2-6}\cmidrule(lr){7-11}
\(K\)& &\(w_K\)& \(a_K\)&\(w_K-a_K\)& \(g_K^{\rm ten}\)& &\(w_K\)& \(a_K\)&\(w_K-a_K\)& \(g_K^{\rm ten}\)\\
\midrule
8 & F & \(1\) & \(0\) & \(\mathbf{1}\) & \(1\) & B & \(1\) & \(0\) & \(1\) & \(\mathbf{1}\)\\
9 & B & \(4\) & \(0\) & \(4\) & \(\mathbf{4}\) & F & \(4\) & \(0\) & \(\mathbf{4}\) & \(4\)\\
10 & F & \(91\) & \(0\) & \(\mathbf{91}\) & \(91\) & B & \(44\) & \(0\) & \(44\) & \(\mathbf{44}\)\\
11 & B & \(513\) & \(0\) & \(513\) & \(\mathbf{513}\) & F & \(405\) & \(0\) & \(\mathbf{405}\) & \(405\)\\
12 & F & \(1\,811\) & \(49\) & \(\mathbf{1\,762}\) & \(1\,762\) & B & \(2\,182\) & \(41\) & \(2\,141\) & \(\mathbf{2\,141}\)\\
13 & B & \(4\,520\) & \(413\) & \(4\,107\) & \(\mathbf{4\,107}\) & F & \(6\,230\) & \(289\) & \(\mathbf{5\,941}\) & \(5\,941\)\\
14 & F & \(8\,657\) & \(2\,673\) & \(\mathbf{5\,984}\) & \(5\,984\) & B & \(13\,778\) & \(2\,381\) & \(11\,397\) & \(\mathbf{11\,397}\)\\
15 & B & \(10\,330\) & \(6\,451\) & \(3\,879\) & \(\mathbf{3\,879}\) & F & \(22\,305\) & \(9\,425\) & \(\mathbf{12\,880}\) & \(12\,880\)\\
16 & F & \(7\,374\) & \(6\,369\) & \(\mathbf{1\,005}\) & \(1\,005\) & B & \(23\,127\) & \(16\,535\) & \(6\,592\) & \(\mathbf{6\,592}\)\\
17 & B & \(3\,228\) & \(3\,093\) & \(135\) & \(\mathbf{135}\) & F & \(14\,358\) & \(12\,874\) & \(\mathbf{1\,484}\) & \(1\,484\)\\
18 & F & \(827\) & \(797\) & \(\mathbf{30}\) & \(30\) & B & \(5\,505\) & \(5\,325\) & \(180\) & \(\mathbf{180}\)\\
19 & B & \(85\) & \(75\) & \(10\) & \(\mathbf{10}\) & F & \(1\,289\) & \(1\,247\) & \(\mathbf{42}\) & \(42\)\\
20 &  & & & &  & B & \(139\) & \(123\) & \(16\) & \(\mathbf{16}\)\\
\bottomrule
\end{tabular}
\caption{Primary counts in the two \(A_3\) channels. Bold entries
give the bosonic lower bounds and the fermionic upper bounds in
\eqref{eq:bound}. The scalar endpoints have \(K=19\) and \(20\), respectively.}
\label{tab:four}
\end{table}
For instance, at \((r,K)=(60,15)\), the \(9\,425\) relations among
\(22\,305\) words leave at most \(12\,880\) primaries. Their tensor
images span exactly this dimension. The bounds agree in all 25
blocks of \paperref{Table}{tab:four}. Summing by parity gives
\begin{equation}
 \begin{array}{c|c|c}
 (r,\ell)&(B_G,F_G)& I_X=I-(B_G-F_G)\\ \hline
 (57,3)&(8\,648,8\,873)&-226-(-225)=-1\\
 (60,4)&(20\,371,20\,756)&-386-(-385)=-1
 \end{array}
 \label{eq:excessfour}
\end{equation}
The bold entries alone give \(F_X\ge1\), even if further pairs
cancel in \(I_X\). This bound already uses the \(r=23\) relation
and hence, in our derivation, \eqref{eq:jacobi}. Without it the
other eight multiplets remove at most \(2\,310\) of the required
\(2\,673\) directions at \((r,K)=(57,14)\) and \(237\) of \(289\)
at \((60,13)\) (\paperref{Appendix}{sec:primary-projection}).
\FloatBarrier

\section{Monotone and fortuitous states from KK saturation}
\label{sec:cover}
A fermion outside \(G_N\) could still be monotone. To establish
fortuity we must exclude a closed lift. The scalar ring illustrates
how a lift can fail. The determinant \(\mathfrak g_4=p_{20}p_{02}-p_{11}^2\)
vanishes on two centered branes but equals three on the three-brane
configuration \((1,0),(0,1),(-1,-1)\). If a \(Q\)-variation
vanishes by such a relation, adding one brane can spoil closure.
The obstruction is intrinsic only if no choice of representative
restores it.

\subsection{Holographic covering and the obstruction to a lift}
\label{sec:obstruction}

Following Chang and Lin \cite[Defs.~1--4]{CL}, we compare the
operator complexes at different ranks by projecting a common
complex onto each of them. A holographic covering supplies
surjective chain maps
\[
 \pi_N:(\widetilde{\cC},\widetilde Q)\longrightarrow(\cC_N,Q_N),
 \qquad \pi_N\widetilde Q=Q_N\pi_N .
\]
The ideal \(\mathfrak i_N=\ker\pi_N\) encodes the relations
at rank \(N\). A strict covering satisfies
\[
 \mathfrak i_{N+1}\subsetneq\mathfrak i_N,\qquad
 \bigcap_N\mathfrak i_N=0 .
\]
Thus every nonzero operator survives at sufficiently large rank,
though it need not be closed. For \(M>N\), the inclusion
\(\mathfrak i_M\subset\mathfrak i_N\) induces a surjective chain map
\(\pi_{M,N}:\cC_M\to\cC_N\) with \(\pi_{M,N}\pi_M=\pi_N\).
On cohomology we write \(t_{M,N}=\mathrm H(\pi_{M,N})\).
We assume that \(\mathrm H(\pi_N)\) and \(t_{M,N}\) preserve
\(r\), the \(SU(2)_F\times SU(3)_{\rm rot}\) labels and fermion parity.

A closed lift of a nonzero class at \(N\) stays nontrivial at
\(M\), since \(\pi_{M,N}\) would take any primitive at \(M\) to
one at \(N\). Classes admitting a closed lift to the covering are
monotone. Their orthogonal complement in the radial inner product
on harmonic representatives is the fortuitous subspace,
\begin{equation}
 \M_N=\im\!\left[\mathrm H(\pi_N):
 \mathrm H_{\widetilde Q}(\widetilde{\cC})\longrightarrow\Hh_N\right],
 \qquad \Fcl_N=\M_N^\perp\subset\Hh_N .
 \label{eq:CL}
\end{equation}
Surjectivity on operators need not survive on cohomology. For a
closed operator \(c\in\cC_N\), choose any \(\hat c\) with
\(\pi_N\hat c=c\). Then \(\widetilde Q\hat c\) projects to zero
and hence lies in \(\mathfrak i_N\). Let \(a\) be the cohomological
degree of \(c\), independent of \(r\) and possibly read modulo two.
The exact sequence
\[
 0\longrightarrow\mathfrak i_N\longrightarrow
 \widetilde{\cC}\xrightarrow{\pi_N}\cC_N\longrightarrow0
\]
gives the connecting map
\begin{equation}
 \partial_N[c]=[\widetilde Q\hat c]\in \mathrm H^{a+1}(\mathfrak i_N),\qquad
 \ker\partial_N=\M_N .
 \label{eq:connect}
\end{equation}
Changing \(\hat c\) by an element of \(\mathfrak i_N\) changes
\(\widetilde Q\hat c\) by a coboundary in that ideal. Conversely,
if \(\widetilde Q\hat c=\widetilde Q b\) with \(b\in\mathfrak i_N\),
then \(\hat c-b\) is a closed lift. In a finite-dimensional charge
sector the rank of \(\partial_N\) thus counts the fortuitous states.

A lift to a single higher rank is a weaker requirement.
Since \(\mathrm H(\pi_N)=t_{M,N}\mathrm H(\pi_M)\) for each \(M>N\),
\begin{equation}
 \M_N\ \subseteq\ \bigcap_{M>N}\im t_{M,N}.
 \label{eq:persistence}
\end{equation}
Failure at one higher rank therefore rules out a closed lift.
For the full inverse limit of the complexes, persistence at every
finite rank suffices under the finiteness conditions of
\paperref{Appendix}{sec:limit}. In a smaller covering a class can persist
at every finite rank without a common lift.

Only the \(r=48\) component of a preimage under \(t_{4,3}\)
can map to \(\Omega_{48}\). Under a \(3+1\) split the four-brane
primaries at \(r=57,60\) could instead give \(\Omega_{48}\)
dressed by relative scalars (\paperref{Appendix}{sec:split}). Such a
dressing would leave the obstruction at charge 48 untouched.

\subsection{Fortuity from Kaluza--Klein saturation}
\label{sec:inj}\label{sec:spectrum}
If graviton lifts exhaust the fermions in the covering, no other
fermion can be monotone. A signed index cannot establish saturation,
since short multiplets of opposite parity can cancel. We therefore
count the fermions in the perturbative KK spectrum, including
descendants. Fix \(\gamma=(r,\ell,[0,0])\). A subscript \(\gamma\)
denotes a multiplicity space, so a flavor quintet counts once.

In the half-BPS tower of \cite[Table~1]{KK} we omit the degree-one
center-of-mass multiplet. At level \(k\ge2\) the scalar has
\(K=k\) and \(r=3k\). Before translations, the letters at
height \(s=0,\ldots,\min(3,k)\) have flavor \(\mathbf V_{k-s}\),
rotation \(\wedge^s\overline{\mathbf 3}\) and parity \(s\bmod2\).
Each holomorphic translation adds one to \(\Delta\) at fixed \(K\),
hence two to \(r\) by \eqref{eq:charges}.
Let \(t,y,u\) count \(r,K,\mu\), respectively, and let
\(\boldsymbol a=(a_1,a_2,a_3)\) be rotation variables with
\(a_1a_2a_3=1\). We write \(\chi_j(u)\) for the character of
\(\mathbf V_j\) and \(\chi_{\wedge^s\overline{\mathbf3}}\) for that
of the \(s\)-th exterior power of the rotation anti-fundamental.
The signed one-particle character is
\begin{equation}
 f_{\KK}=\sum_{k\ge2}
 \frac{y^k t^{3k}\displaystyle\sum_{s=0}^{\min(3,k)}
 (-t)^s\chi_{k-s}(u)\chi_{\wedge^s\overline{\mathbf3}}(\boldsymbol a)}
 {\prod_{i=1}^3(1-t^2 a_i)} .
 \label{eq:kk}
\end{equation}
The graded Fock character is the plethystic exponential
\[
 \PE[f_{\KK}]=\exp\!\left(\sum_{j\ge1}
 \frac{f_{\KK}(t^j,y^j,u^j,\boldsymbol a^j)}{j}\right).
\]
At fixed \(r,K\) the common sign \((-1)^{r-K}\) lets us recover
unsigned multiplicities. We check them by counting without signs.
A one-particle weight with fugacity monomial \(\mathfrak m\)
contributes \(1/(1-\mathfrak m)\) for a boson and \(1+\mathfrak m\)
for a fermion. We apply the compact Weyl numerators at fixed \(K\).

Since \(h=r-3K\ge0\), every factor of a word has level
\(k\le K\le M_0=\lfloor r/3\rfloor\). Thus for \(M\ge M_0\)
only levels \(2,\ldots,M\) occur, and the words have independent
tensor images by \paperref{Appendix}{sec:low}.
\begin{table}[!htbp]
\centering\small
\begin{tabular}{@{}cccrrr@{}}
\toprule
\(r\)&\(\ell\)& \(M_0\)& full \(F_{\KK}\)&primary \(B_{\KK}\)& primary \(F_{\KK}\)\\
\midrule
48&0&16&\(28\,529\)&674&684\\
54&4&18&\(500\,532\)&\(10\,585\)&\(10\,596\)\\
57&3&19&\(1\,462\,266\)&\(28\,106\)&\(28\,158\)\\
60&4&20&\(3\,915\,800\)&\(71\,870\)&\(71\,884\)\\
\bottomrule
\end{tabular}
\caption{Perturbative KK multiplicities with the free tensor removed.
The rank \(M_0\) is sufficient for independence. The covering argument
uses the full fermionic column. Only the last two columns remove
descendants.}\label{tab:stable}
\end{table}

To identify the fermions in the non-graviton quotient of
\cite[Eq.~(1)]{KLS} as fortuitous, we must show that
\(\M_{N,\gamma}^F=G_{N,\gamma}^F\). Write \(\widetilde{\Hh}\)
for the cohomology of the covering and \(\mathcal V_{\KK,\gamma}^F\)
for the full fermionic KK space in this channel. We make two assumptions.

\begin{description}
\item[\paperanchor{hyp.1}H1. Coherent graviton lifts.]
Each fermionic KK word \(\mathcal O\) has a lift
\(s(\mathcal O)\in\widetilde{\Hh}_\gamma^F\) represented by a
closed operator. The same lift projects to the graviton word
\(\mathcal O_N\) at the rank of interest and to \(\mathcal O_M\)
at one common rank \(M\ge M_0\). We extend \(s\) linearly
from a word basis.
\item[\paperanchor{hyp.2}H2. Perturbative injection.]
At fixed \(\gamma\), the covering cohomology
\(\widetilde{\Hh}_\gamma^F\) embeds in the fermionic BPS sector of the
perturbative bulk. We identify this sector with \(\mathcal V_{\KK,\gamma}^F\).
\end{description}

Chang and Lin's large-rank argument \cite[Sec.~3.1]{CL} uses
finite-dimensional covering spaces at fixed charges. Here the
injection and the identification of the perturbative bulk spectrum
are physical assumptions. We use only the dimension bound in \hyperlink{hyp.2}{H2},
without assuming the surjectivity in their \hyperlink{cite.CL}{Conjecture~1}.

Let \(d_F=\dim \mathcal V_{\KK,\gamma}^F\). Independence at \(M\) gives
\[
 \mathcal V_{\KK,\gamma}^F \xrightarrow{\ s\ } \widetilde{\Hh}_\gamma^F
 \xrightarrow{\ \mathrm H(\pi_M)\ } \Hh_{M,\gamma}^F,\qquad
 \rank\big(\mathrm H(\pi_M)s\big)=d_F .
\]
Thus \(s\) is injective. At rank \(N\) the words of levels
\(k\le N\) generate \(G_N\). \hyperlink{hyp.1}{H1} specializes the higher levels
by the scalar relations and their descendants, so
\[
 \mathrm H(\pi_N)\bigl(s(\mathcal V_{\KK,\gamma}^F)\bigr)
   =G_{N,\gamma}^F\subseteq\M_{N,\gamma}^F .
\]
Consequently \(\pr_{G_{N,\gamma}^{\perp}}\circ\mathrm H(\pi_N)\)
kills the entire \(d_F\)-dimensional image of \(s\).
Rank-nullity and \hyperlink{hyp.2}{H2} now give
\begin{equation}
 d_F+\dim\pr_{G_{N,\gamma}^{\perp}}\M_{N,\gamma}^F
 \ \le\ \dim\widetilde{\Hh}_\gamma^F\ \le\ d_F .
 \label{eq:budget}
\end{equation}
The two bounds force the projected image to vanish. Together with
\hyperlink{hyp.1}{H1} this gives \(\M_{N,\gamma}^F=G_{N,\gamma}^F\)
(\paperref{Figure}{fig:lift}). The injection in \hyperlink{hyp.2}{H2} is therefore onto in
this block, with no prescribed matching of bases.

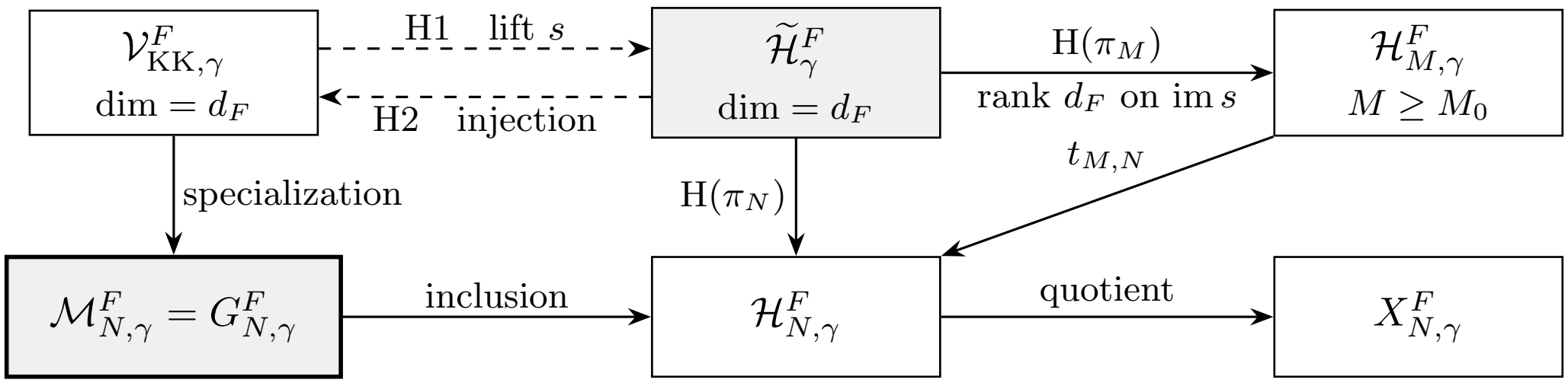
\begin{figure}[!htbp]
\centering
\begin{tikzpicture}[x=1cm,y=1cm,>=Stealth,font=\small,
 box/.style={minimum width=2.50cm,minimum height=1.04cm,
   line width=.5pt,draw,fill=white,align=center},
 map/.style={->,line width=.6pt},
 hyp/.style={map,dashed},
 lab/.style={font=\footnotesize,align=center,inner sep=2pt}]
\node[box] (bulk) at (0,0)
  {\(\mathcal V_{\KK,\gamma}^F\)\\[2pt]\footnotesize \(\dim=d_F\)};
\hypersetup{linkcolor=black}
\node[box,fill=black!6] (cover) at (5.4,0)
  {\(\widetilde{\Hh}_\gamma^F\)\\[2pt]\footnotesize \(\dim=d_F\)};
\node[box] (high) at (10.8,0)
  {\(\Hh_{M,\gamma}^F\)\\[2pt]\footnotesize \(M\ge M_0\)};
\node[box,line width=1.05pt,fill=black!6,minimum width=2.90cm] (im) at (0,-2.12)
  {\(\M_{N,\gamma}^F=G_{N,\gamma}^F\)};
\node[box] (low) at (5.4,-2.12) {\(\Hh_{N,\gamma}^F\)};
\node[box] (quo) at (10.8,-2.12) {\(X_{N,\gamma}^F\)};
\draw[hyp] ([yshift=2.1mm]bulk.east) -- node[above,lab] {\hyperlink{hyp.1}{H1}\quad lift \(s\)} ([yshift=2.1mm]cover.west);
\draw[hyp] ([yshift=-2.1mm]cover.west) -- node[below,lab] {\hyperlink{hyp.2}{H2}\quad injection} ([yshift=-2.1mm]bulk.east);
\draw[map] (cover) -- node[above,lab] {\(\mathrm H(\pi_M)\)}
  node[below,lab] {rank \(d_F\) on \(\im s\)} (high);
\draw[map] (bulk) -- node[right,lab] {specialization} (im);
\draw[map] (cover) -- node[left,lab] {\(\mathrm H(\pi_N)\)} (low);
\draw[map] (high.south west) -- node[above,lab,yshift=1.2mm] {\(t_{M,N}\)} (low.north east);
\draw[map] (im) -- node[above,lab]{inclusion} (low);
\draw[map] (low) -- node[above,lab] {quotient} (quo);
\end{tikzpicture}
\caption{KK saturation. Independence at \(M\) makes \(s\) injective.
\protect\hyperlink{hyp.2}{H2} gives the reverse bound, hence \(\dim\widetilde{\Hh}^F_\gamma=d_F\),
with \(d_F=28\,529\) at \(\gamma=(48,0,[0,0])\) including descendants.
The dashed maps need not be inverses. The composite from
\(\widetilde{\Hh}_\gamma^F\) to \(X_{N,\gamma}^F\) vanishes.}
\label{fig:lift}
\end{figure}

\begin{center}\small
Fermionic multiplicities at \((r,\ell)=(48,0)\)\par\smallskip
\begin{tabular}{@{}lrrrrrrrr@{}}
\toprule
\(K\)&3&5&7&9&11&13&15&Total\\
\midrule
Full KK fermions&0&0&74&3\,183&13\,944&10\,430&898&28\,529\\
KK fermionic primaries&0&0&0&6&116&348&214&684\\
Graviton primaries at \(N=3\)&0&0&0&6&63&8&0&77\\
\bottomrule
\end{tabular}
\end{center}
One more independent monotone fermion at \((48,0)\) would require
at least \(28\,530\) fermions in the covering. Using the 684 primaries
in place of \(28\,529\) in \eqref{eq:budget} would require compatibility
with primary projection, which we have not assumed.

At rank three, take a harmonic fermionic primary in the channel
\(\gamma=(48,0,[0,0])\) orthogonal to \(G_3\cap\Hh_3^{\rm prim}\).
Unitarity makes it orthogonal to all descendants, hence to all
of \(G_3\). Since \(\M_{3,\gamma}^F=G_{3,\gamma}^F\), this primary
is fortuitous. By \eqref{eq:bound},
\[
 \boxed{\displaystyle
 \dim\big((\Fcl_{3,\gamma})^F\cap \Hh_3^{\rm prim}\big)
 \ \ge\ 76-(-2)-77=1 .}
\]
In particular, \(\partial_3\) is nonzero on the fermionic primary subspace.
For \(A_3\) the same argument gives a fortuitous primary in each of \((57,3)\)
and \((60,4)\). At \(A_1\) it applies to the full quintet count.

This argument rules out a common closed lift. It does not
determine whether the first obstruction occurs at rank four, at
some later rank, or only in the covering complex. \paperref{Appendix}{sec:alternative} gives a
sufficient condition at one finite rank that would replace \hyperlink{hyp.2}{H2}.

\FloatBarrier

\section{Coincident M5-branes from ABJM and wrapped M2-branes}
\label{sec:interpolate}
At \((48,0)\) the primary index on three M5-branes is \(-2\),
one unit below the three-brane graviton index and eight above the
large-\(N\) index. To understand both differences we follow this
channel as we lower \(N\). We will identify the first correction
with a single wrapped M2-brane and recover all three primary
indices of \paperref{Section}{sec:counts} from M2 data without using
the Bullimore--Mouland instanton formula.

\subsection{The ABJM index and finite-rank interpolation}
\label{sec:lattice}\label{sec:poly}
Bullimore and Mouland \cite{Bullimore:2026itn,BM} write the proposed
M5 index on \(S^5\times S^1\) as a prefactor times an instanton sum
over \(N\) nested Young diagrams. We start instead with the index
\(\Mtwo_n(\boldsymbol p,x)\) of \(n\) M2-branes. The fugacity \(x\)
weights a rotation in a plane transverse to the M2-branes. The
three fugacities \(\boldsymbol p\) count rotations on the M5-branes. A stack of \(N\) wrapped
M5-branes carries weight \(x^{nN}\). Introducing the fugacity \(w\)
for \(n\) turns this weight into a geometric series with a pole at
\(w=x^{-N}\).
Chen et al.~\cite[Eq.~(1.4)]{Chen} proposed recovering the M5 index
from the normalized residue.\footnote{See \cite{Arai:2020uwd} for finite-rank M-brane
corrections, \cite{Imamura:2022aua} for analytic continuation and \cite{Hayashi:2024aaf} for expansions
in the Coulomb and Higgs limits.}
Conversely, in the M5 index each sector of \(n\) wrapped M2-branes
carries weight \(z^{Nn}\), where \(z=x^{-1}\)
\cite[Eqs.~(4.1)--(4.2)]{O}. \paperref{Figure}{fig:m2m5-duality} shows
how finite differences of the normalized M2 index fix both expansions
at any given degree in \(\boldsymbol p\).

For level-one ABJM theory with gauge group
\(U(n)_1\times U(n)_{-1}\) \cite{ABJM} we use the \(U(n)\) ADHM
description with one adjoint and one fundamental hypermultiplet.
Monopole operators provide evidence for a common infrared limit
\cite{BK}. We assume the index identity of \cite[Eq.~(2.7)]{O} and
keep the free sectors until projection. With
\(\boldsymbol p=(p_1,p_2,p_3)\) we set
\[
 \mathfrak p=p_1p_2p_3,\qquad q_{\rm M}=\mathfrak p x,\qquad
 (u_1,u_2)=(\mathfrak p/z,z),\qquad \Lambda=z^N ,
\]
where \(q_{\rm M}\) enters the magnetic flux sum and \(\Lambda\)
records the M5 rank. Since \(u_2^{R_1}u_1^{R_2}=\mathfrak p^{R_2}z^{R_1-R_2}\),
the inverse fugacity \(z=x^{-1}\) couples to the M5 R-symmetry
charge \(\mu=R_1-R_2\) at fixed \(\boldsymbol p\).

\begin{figure}[!htbp]
\centering
\begin{tikzpicture}[x=1cm,y=1cm,>=Stealth,font=\small,
 box/.style={draw,fill=white,minimum height=2.05cm,minimum width=3.69cm,
             inner sep=3pt,align=center,line width=.5pt},
 mid/.style={box,minimum width=4.58cm,line width=1.05pt,fill=black!6},
 match/.style={box,minimum height=1.36cm,minimum width=5.19cm},
 arr/.style={->,line width=.65pt},
 tag/.style={font=\footnotesize,align=center,inner sep=1.6pt}]
\node[box] (two) at (0,0) {
  M2 index\\[4pt]
  \(\displaystyle R_n=\Pi_n(x) I_n^{(2)}\)\\[4pt]
  {\footnotesize \(n=0,\ldots,d\)}};
\node[mid] (poly) at (5.42,0) {
  \(C_x(w)=(w;x)_\infty\,\Xi_x(w)\)\\[6pt]
  \(\displaystyle C_x^{[d]}(w)=\sum_{j=0}^d
    \frac{w^jD_j^{[d]}}{\Pi_j(x)}\)};
\node[box] (five) at (10.84,0) {
  M5 pole\\[3pt]
  \(\displaystyle\Pi_N(z)\widehat I_N^{(5)}
  =\frac{C_x(z^N)}{C_x(1)}\)\\[3pt]
  {\footnotesize \(z=x^{-1}\)}};
\hypersetup{linkcolor=black}
\draw[arr] (two.east)--node[above,tag]{\eqref{eq:inverse}} (poly.west);
\draw[arr] (poly.east)--node[above,tag]{\(w{=}z^N\)} (five.west);
\draw[arr] (five.south)--(10.84,-1.7)--(0,-1.7)--(two.south);
\node[fill=white,inner xsep=6pt,inner ysep=1pt] at (5.42,-1.7)
  {\(\displaystyle\frac{\widehat I_N^{(5)}}{\widehat I_\infty^{(5)}}
   =\sum_{n\ge0}z^{Nn}I_n^{(2)}(\boldsymbol p,z^{-1})\)};
\draw[thin,black!50] (-1.84,-2.51)--(12.68,-2.51);
\node[fill=white,inner xsep=7pt] at (5.42,-2.51) {Primary projection on \(r-3\ell=48\)};
\node[match] (gap) at (.75,-3.62) {
  \(e\ge-7n-10\) for \(n\ge3\)\\[4pt]
  One wrapped M2 at \(N_*\)};
\node[match] (kernel) at (10.09,-3.62) {
  \(r+\ell=4(N_*+1)\)\\[4pt]
  One scalar lost at \(K=16+\ell\)};
\draw[<->,line width=.7pt] (gap.east)--
  node[above,inner sep=3pt] {\(N_*=11+\ell\)}
  node[below,inner sep=3pt] {\(\Delta\mathcal I_{N_*,\ell}=-1\)} (kernel.west);
\end{tikzpicture}
\caption{The M2/M5 transform. Finite differences of the first \(d+1\)
normalized M2 indices \(R_n\) determine \(C_x(w)\) through degree \(d\)
and hence all M5 pole coefficients at this order. The lower row uses
the power \(e\) of \(z\) before inserting \(z^{Nn}\). At \(N_*\) one
wrapped M2-brane accounts for the loss of a scalar graviton.
Equality of traces alone does not identify individual operators.}
\label{fig:m2m5-duality}
\end{figure}
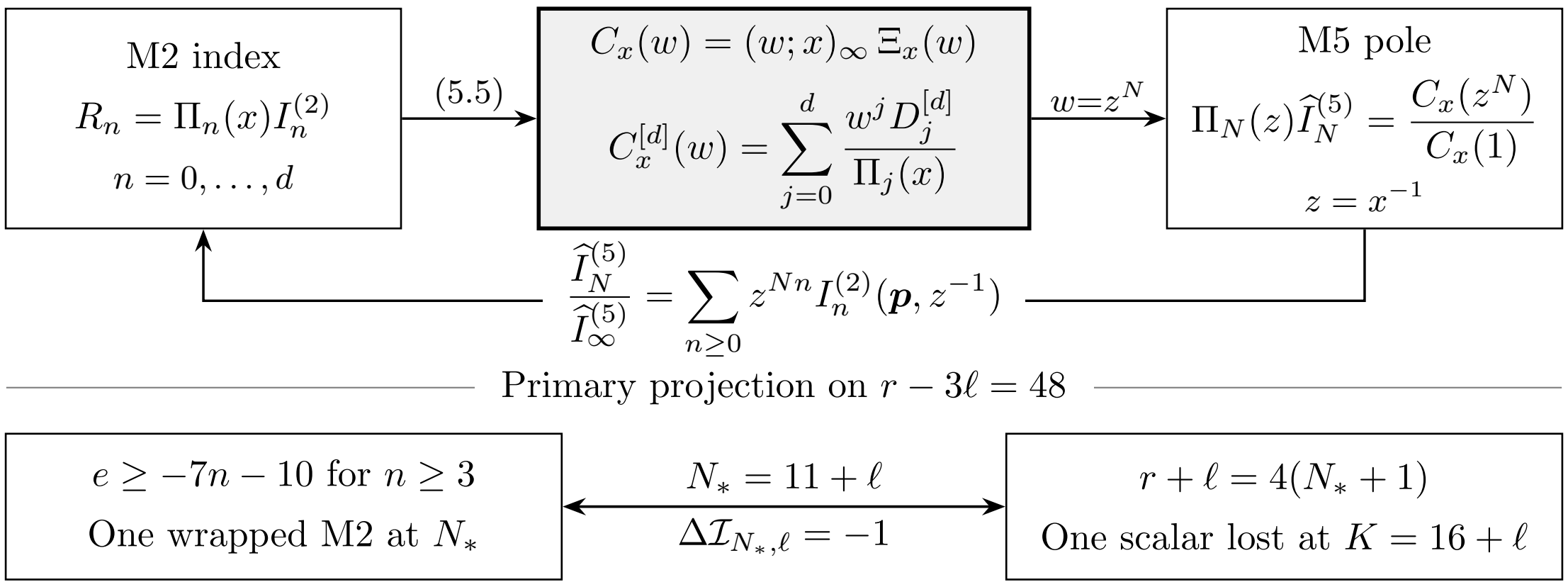

The \(n\) magnetic fluxes in the ADHM integral are integers.
If \(n_s\) of them take the value \(s\), the unbroken gauge group
has a factor \(U(n_s)\) at this site of the flux lattice.
With \(n=\sum_s n_s\), \(s_+=\max(s,0)\) and \(\Mtwo_0=1\), the
sum over ranks of the ADHM integral \cite[Eq.~(2.5)]{O} gives
\begin{equation}
 \Xi_x(w)=\sum_{n\ge0} w^n\Mtwo_n
 =\sum_{\{n_s\}}\prod_{s\in\mathbb Z}
 \left[(w x^{s_+}p_3^{(-s)_+})^{n_s}\int_{U(n_s)}dg_s\right]\PE[\mathcal L] .
 \label{eq:grandflux}
\end{equation}
Here \(g_s\) is the holonomy at \(s\) and \(dg_s\) is normalized Haar
measure. Writing \(T_s=\tr g_s\), \(\bar T_s=\tr g_s^{-1}\), we have
\begin{equation}
\begin{aligned}
 \mathcal L={}&\mathcal A\sum_s T_s\bar T_s+
 (\mathcal A-1)\sum_{s\ne t}q_{\rm M}^{|s-t|/2}T_s\bar T_t
 +\mathcal B\sum_s q_{\rm M}^{|s|/2}(T_s+\bar T_s),\\
 \mathcal A={}&\frac{p_1+p_2+p_3x-p_1p_2-p_1p_3x-p_2p_3x}{1-q_{\rm M}},
 \qquad \mathcal B=\frac{\sqrt{p_1p_2}(1-p_3x)}{1-q_{\rm M}} .
\end{aligned}
\label{eq:flux}
\end{equation}
The three terms of the single-letter character \(\mathcal L\)
couple a site to itself, to another site or to the fundamental
hypermultiplet at zero flux. We call these self edges, links and
frame legs. In \(\log\PE[\mathcal L]\) a term of winding \(k\)
raises all fugacities and holonomy eigenvalues to their \(k\)-th
powers and divides the result by \(k\).

Two gradings of the same integral will be useful. The total degree
\(d\) in \(\boldsymbol p\) bounds the M2 ranks needed for interpolation.
The lowest power of \(z\) bounds the wrapped sectors that can contribute
at a given charge. At each \(d\) we sum geometric series in \(x\)
before substituting
\[
 p_i=zv_i,\qquad x=z^{-1},\qquad q_{\rm M}=z^2v_1v_2v_3 .
\]
We call the lowest power at fixed \(v_i\) the \(z\)-valuation.

Order the occupied sites and the frame. Across a gap of length
\(g\) on the nonnegative side, the \(\nu_{\rm R}\) eigenvalues
to its right supply \(x^{g\nu_{\rm R}}\).
Each crossing link or leg of winding \(k\) contributes \(q_{\rm M}^{kg/2}\).
The \(U(1)\) integrals on the right require equal total winding
\(\omega\) in both directions. Thus a crossed gap contributes
\(q_{\rm M}^{g\omega}x^{g\nu_{\rm R}}\). With no crossing, translating
all sites on the right gives a geometric series. After summing it,
only crossed positive gaps can lower the valuation (\paperref{Table}{tab:flux}).

\begin{table}[!htbp]
\centering
\small
\setlength{\tabcolsep}{5pt}
\renewcommand{\arraystretch}{1.18}
\begin{tabular}{@{}lcc l@{}}
\toprule
Contribution & Degree in \(\boldsymbol p\) & \(\operatorname{ord}_z\) & Use\\
\midrule
Self edge, winding \(k\) & \(\ge k\) & \(\ge0\) & Both bounds\\
Crossed gap, \(\omega\ge1\) & \(3g\omega\) & \(g(2\omega-\nu_{\rm R})\) & Support\\
Frame leg, negative flux & \(\ge k,\quad |s|n_s\) & \(\ge k,\quad |s|n_s\) & Both bounds\\
Uncrossed gap, \(g\ge g_0\) & \(0\) & \(\nu_{\rm R}(1-g_0)\) & Denominators\\
\bottomrule
\end{tabular}
\caption{Degree and valuation on the flux lattice. The gaps lie at nonnegative flux.
Row three separates the frame factor \(\mathcal B\) from the bare
weight at \(s<0\). For \(\nu_{\rm R}>0\) the last row follows from
\(x^{g_0\nu_{\rm R}}/(1-x^{\nu_{\rm R}})
=-z^{\nu_{\rm R}(1-g_0)}/(1-z^{\nu_{\rm R}})\).
Here \(g_0=0\) at the frame and \(1\) between distinct sites.
The local link factor \(\mathcal A-1\) has nonnegative degree
and valuation.}\label{tab:flux}
\end{table}

At degree zero only nonnegative fluxes survive in \eqref{eq:grandflux}.
Each site \(s\ge0\) contributes a geometric series with ratio
\(wx^s\). To divide out this contribution we set
\[
 (v;x)_j=\prod_{i=0}^{j-1}(1-vx^i),\qquad
 \Pi_j(x)=(x;x)_j,\qquad R_n=\Pi_n(x)\Mtwo_n .
\]
Indeed the product of these series is \(1/(w;x)_\infty\), whose
\(w^n\) coefficient is \(1/\Pi_n(x)\). Here and in
\paperref{Appendix}{sec:expansion}, \(R_n\) with a rank subscript denotes
the normalized M2 index. Its first terms are
\[
 R_n=1+(p_1+p_2+p_3)\frac{1-x^n}{1-x}+O(\boldsymbol p^2).
\]
Here the dependence on \(n\) is linear in \(x^n\). We will show
that every coefficient of total degree \(d\) is a polynomial
of degree exactly \(d\) in \(x^n\) over \(\mathbb Q(x)\).

Set \(C_x(w)=(w;x)_\infty\Xi_x(w)\). At each \(s\ge0\)
the factor \(1-wx^s\) subtracts the Haar integral at occupation
\(m-1\) from that at \(m\). For example, the average of
\(T_s\bar T_s\) equals one for every \(m\ge1\), so only \(m=1\)
survives the subtraction. More generally, the subtraction retains just the Young
diagrams with \(m\) rows in the Schur expansion of the Haar integral. Each row costs at least
one degree, as does each negative-flux eigenvalue. Thus the total
surviving occupation \(j\) satisfies \(j\le d\). Uncrossed gaps
supply distinct denominators \(1-x^h\), \(1\le h\le j\)
(\paperref{Table}{tab:flux}).

We clear these denominators with \(\Pi_j(x)\) and denote the
resulting differences by \(D_j\). Expanding
\(\Xi_x(w)=C_x(w)/(w;x)_\infty\) gives
\begin{equation}
 C_x(w)=\sum_{j\ge0}\frac{w^jD_j}{\Pi_j(x)},\qquad
 R_n=\sum_{j=0}^n\qb{n}{j}D_j,\qquad
 \qb{n}{j}=\frac{\Pi_n(x)}{\Pi_j(x)\Pi_{n-j}(x)} .
 \label{eq:newton}
\end{equation}
Writing \([d]\) for the homogeneous part of degree \(d\), we find
(\paperref{Appendix}{sec:flux})
\begin{equation}
 \begin{gathered}
 D_j^{[d]}\in\mathbb Z[x,p_1,p_2,p_3],\qquad
 D_j^{[d]}=0\quad(j>d),\\
 [p_1^a p_2^b p_3^c]D_d=
 \frac{\Pi_d(x)}{\Pi_a(x)\Pi_b(x)\Pi_c(x)}
 \qquad(a+b+c=d).
 \end{gathered}
 \label{eq:top}
\end{equation}
Writing \(X=x^n\), the basis element of order \(j\) in \eqref{eq:newton}
has degree \(j\). Only \(j=d\) contributes at the highest power, so
\eqref{eq:top} gives
\[
 \qb{n}{j}=\frac{\prod_{i=0}^{j-1}(1-Xx^{-i})}{\Pi_j(x)},
 \qquad
 [X^d p_1^a p_2^b p_3^c]R_n
 =\frac{(-1)^d x^{-\binom d2}}{\Pi_a(x)\Pi_b(x)\Pi_c(x)} .
\]
Thus the degree is exactly \(d\) for each triple with \(a+b+c=d\).
Conversely the M2 indices determine the differences by
\begin{equation}
 D_j=\sum_{h=0}^j(-1)^{j-h}x^{\binom{j-h}{2}}\qb{j}{h}R_h .
 \label{eq:inverse}
\end{equation}
Thus ranks \(0,\ldots,d\) suffice through degree \(d\), and
\eqref{eq:top} determines \(D_d^{[d]}\) without using \(R_d\).

To obtain the M5 poles we return to \(C_x(w)\). The zero of
\((w;x)_\infty\) at \(w=z^N\) comes from \(1-wx^N\).
Removing this factor gives the first identity below. The second
is the large-\(n\) limit of \eqref{eq:newton} at \(|x|<1\),
\[
 \lim_{w\to z^N}\frac{(w;x)_\infty}{1-wx^N}
   =\Pi_N(z)(x;x)_\infty,\qquad
 \Mtwo_\infty=\frac{C_x(1)}{(x;x)_\infty}.
\]
We normalize the pole coefficient by this large-rank index,
\begin{equation}
 \widehat I_N^{(5)}=\lim_{w\to z^N}(1-wx^N)
 \frac{\Xi_x(w)}{\Mtwo_\infty},\qquad
 \boxed{\ \widehat{R}_N^{(5)}=\Pi_N(z)\widehat I_N^{(5)}
      =\frac{C_x(z^N)}{C_x(1)}\ } .
 \label{eq:residue}
\end{equation}
In \(C_x(z^N)\) we set \(w=z^N\) and use \(x=z^{-1}\) in every
coefficient \(D_j(x)/\Pi_j(x)\), as in \(C_x(1)\). At order \(d\)
the ratio involves degrees up to \(d\) in both series. Identifying
the pole coefficient with the M5 index including the free tensor
is the giant graviton proposal \cite{Chen}. Continuing the series
coefficient by coefficient gives
\begin{equation}
 \frac{\widehat I_N^{(5)}}{\widehat I_\infty^{(5)}}
   =\sum_{n\ge0}z^{Nn}\Mtwo_n(\boldsymbol p,z^{-1}),
 \qquad \widehat I_\infty^{(5)}=\frac{1}{(z;z)_\infty C_x(1)} .
 \label{eq:giant}
\end{equation}
Euler's identity justifies the continuation. Summing over M5 ranks
defines a different function \(C_z(\widetilde w)\). The inverse
formula is \(R_n=C_z(x^n)/C_z(1)\) (\paperref{Appendix}{sec:flux}).

To compare the two descriptions at every \(N\), we keep
\(\Lambda=z^N\) formal. On the ADHM side we compute \(D_j\) by
summing the fluxes separately on either side of the frame.
Two partitions record the windings across each cut, one for
each direction (\paperref{Appendix}{sec:flux}). By \paperref{Table}{tab:flux}, winding \(m\)
each way costs at least \(3m\) degrees. Thus \(m\le7\) suffices
through degree 21 even though the fluxes are unbounded.

The resulting pole coefficients agree with the instanton sum
for all \(2\,024\) triples through degree 21 (\paperref{Table}{tab:compare}).
The derivation of \(D_j\) uses only the ADHM integral. The
interpretation of this equality as a statement about M5-branes
uses the giant graviton proposals \cite{Chen,O} and the instanton
conjecture \cite{BM}.
\begin{table}[!htbp]\centering\small
\begin{tabular}{@{}lrrrrr@{}}
\toprule
\(d\) & Triples & Terms in \(R_3\) & Terms in \(D_j\) &
  Cleared terms & Differences\\
\midrule
\(0\)--\(8\)&165&\(1\,061\)&\(7\,734\)&\(13\,135\)&0\\
\(9\)--\(21\)&\(1\,859\)&\(21\,938\)&\(1\,464\,132\)&\(2\,437\,432\)&0\\
\midrule
Total&\(2\,024\)&\(22\,999\)&\(1\,471\,866\)&\(2\,450\,567\)&0\\
\bottomrule
\end{tabular}
\caption{ADHM and instanton sums at formal \(\Lambda\). We count
nonzero monomials in \(R_3\), in all \(D_j\) and on each side of
\eqref{eq:cross} after clearing denominators (\paperref{Appendix}{sec:dualchecks}).
The ratio \(R_3/\Pi_3(x)\) supplies the M2 index for the \(n=3\)
term in \paperref{Section}{sec:rays}.}
\label{tab:compare}
\end{table}

\FloatBarrier
\subsection{Wrapped M2-branes and the first M5 scalar relation}
\label{sec:rays}\label{sec:bound}\label{sec:tensor}
We now project onto the three primary channels of \paperref{Table}{tab:bounds}.
With \(z\) and \(\mathfrak p/z\) conjugate to
\(R_1\) and \(R_2\), the BPS weight in the variables of
\paperref{Section}{sec:inj} is
\[
 t^r u^\mu\prod_i a_i^{J_i},\qquad
 p_i=t^2 a_i,\qquad \prod_i a_i=1,\qquad z=t^3u .
\]
At highest flavor weight \(\ell\), a monomial
\(z^\ell\boldsymbol p^\alpha\) has \(r-3\ell=2|\alpha|\).
Our three channels therefore select total degree 24.

To count primaries we must remove descendants and project onto
highest flavor weight. We multiply the inverse descendant character
\eqref{eq:inv} by the flavor Weyl numerator \(1-u^{-2}\).
The Casimir gap \eqref{eq:gap} excludes corrections from null
descendants on this line (\paperref{Appendix}{sec:primary-projection}).
Rewriting \(1-z/p_i=-(z/p_i)(1-p_i/z)\) lets us expand first in
\(\boldsymbol p\), as justified in \paperref{Appendix}{sec:chamber}. We obtain
\begin{equation}
 \mathcal D_{\rm pr}=-\frac{\mathfrak p}{z^3}
 \left(1-\frac{\mathfrak p}{z^2}\right)
 \prod_{i=1}^3\frac{1-p_i}{(1-p_i/z)(1-\mathfrak p/(p_i z))}.
 \label{eq:desc}
\end{equation}
The factor \(\mathfrak p\) supplies three of the 24 powers, leaving
at most 21 for the index. To remove the free tensor we divide
\(\widehat I_N^{(5)}\) in \eqref{eq:residue} by its value at \(N=1\). The common
\(C_x(1)\) cancels. The rank-one pole gives \(C_x(z)\) in the
denominator, so the centered index and its large-\(N\) limit are
\begin{equation}
 I_N^{\rm cen}=\frac{1-z}{\Pi_N(z)}\frac{C_x(z^N)}{C_x(z)},
 \qquad I_\infty^{\rm cen}=\frac{1-z}{(z;z)_\infty C_x(z)} .
 \label{eq:purepole}
\end{equation}
A rotation singlet at degree 24 has equal exponents \(8,8,8\)
after multiplication by the \(SU(3)\) Weyl numerator. We thus use
\[
 \mathcal S[F]=[p_1^8p_2^8p_3^8]\,
 \prod_{i<j}(1-p_j/p_i)\,F .
\]
The weight \(z^{Nn}\) in \eqref{eq:giant} leaves the power
\(e=\ell-Nn\) to come from the rest of the \(n\)-brane term.
Thus the primary index \(\mathcal I_{N,\ell}\) sums coefficients
along a line of slope \(-N\) in the \((n,e)\) plane,
\begin{equation}
 \begin{aligned}
\mathcal Z_n&=\mathcal S\left[\mathcal D_{\rm pr}\, I_\infty^{\rm cen}
       \Mtwo_n(\boldsymbol p,1/z)\right],\qquad c_{n,e}=[z^e]\mathcal Z_n,\\
 \mathcal I_{N,\ell}&=\sum_{n\ge0}c_{n,\ell-Nn}.
 \end{aligned}
 \label{eq:line}
\end{equation}
The \(n=0\) term \(c_{0,\ell}\) gives the stable index. We compute
it from \eqref{eq:purepole}. Its bulk interpretation identifies
\(I_\infty^{\rm cen}\) with \(\PE[f_{\KK}]|_{y=1}\).

\begin{figure}[!htbp]
\centering
\begin{tikzpicture}[x=.933cm,y=.157cm,>=Stealth,font=\footnotesize,
  ax/.style={->,line width=.42pt},guide/.style={black!24,line width=.28pt},
  call/.style={line width=.38pt},note/.style={inner sep=1.45pt,fill=white},
  solidline/.style={line width=.74pt},
  broken/.style={line width=.68pt,dash pattern=on 3.3pt off 1.9pt},
  points/.style={line width=.83pt,dash pattern=on .65pt off 1.52pt},
  title/.style={font=\small}]
\begin{scope}
\node[title] at (3,11.40) {(a) Small ranks};
\draw[solidline] (-.45,7.6)--(.06,7.6) node[right]{\(e=-3n\)};
\draw[broken] (1.71,7.6)--(2.22,7.6) node[right]{\(e=3-4n\)};
\draw[points] (4.28,7.6)--(4.79,7.6) node[right]{\(e=4-4n\)};
\foreach \xx in {0,...,6}{
 \draw[guide](\xx,-21.7)--(\xx,4);
 \node[below]at(\xx,-21.7){\(\xx\)};}
\foreach \yy in {4,0,-4,-8,-12,-16,-20}{
 \draw[guide](-.18,\yy)--(6,\yy);
 \node[left]at(-.18,\yy){\(\yy\)};}
\draw[ax](-.18,-21.7)--(6.4,-21.7) node[right]{\(n\)};
\draw[ax](-.18,-21.7)--(-.18,5.2);
\node at (-.76,4.78){\(e\)};
\draw[solidline](0,0)--(6,-18);
\draw[broken](0,3)--(6,-21);
\draw[points](0,4)--(6,-20);
\foreach \xx in {0,...,6}{
 \draw[fill=white,line width=.5pt](\xx,{3-4*\xx})circle(1.29pt);
 \draw[fill=white,line width=.5pt](\xx,{4-4*\xx})circle(1.29pt);
 \fill(\xx,{-3*\xx})circle(1.66pt);}
\foreach \xx in {3,4}{
 \draw[line width=.55pt](\xx,{-3*\xx})circle(3.30pt);}
\draw[call] (3.10,-8.53)--(3.68,-3.5) node[right,note]{\(-704\)};
\draw[call] (3.89,-12.47)--(3.17,-17.4) node[left,note]{\(17\,786\)};
\end{scope}
\begin{scope}[xshift=7.65cm,yshift=.741cm,y=.0592cm]
\node[title] at (3,17.72) {(b) Last correction at \(\ell=0\)};
\draw[solidline] (.24,7.65)--(.88,7.65) node[right]{\(e=-11n\)};
\draw[broken] (3.09,7.65)--(3.73,7.65) node[right]{\(e=-7n-10\)};
\fill[black!8] (3,-31)--(6,-52)--(6,-70)--(3,-70)--cycle;
\foreach \xx in {0,...,6}{
 \draw[guide](\xx,-70)--(\xx,0);
 \node[below]at(\xx,-70){\(\xx\)};}
\foreach \yy in {0,-11,-22,-33,-44,-55,-66}{
 \draw[guide](0,\yy)--(6,\yy);
 \node[left]at(0,\yy){\(\yy\)};}
\draw[ax](0,-70)--(6.4,-70) node[right]{\(n\)};
\draw[ax](0,-70)--(0,2.9);
\node at (-.58,2.35){\(e\)};
\draw[broken](3,-31)--(6,-52);
\draw[solidline](0,0)--(6,-66);
\foreach \xx in {3,...,6} \draw[fill=white,line width=.55pt] (\xx,{-11*\xx})circle(1.62pt);
\node[fill=black!8,inner sep=1pt] at (4.04,-60.8) {excluded};
\draw[call] (1.07,-10.0)--(1.63,-5.7) node[right,note]{\((1,-11)\)};
\draw[call] (2,-21)--(3.08,-16.5) node[right,note]{\((2,-21)\)};
\draw[fill=white,line width=.47pt] (2,-21)circle(1.18pt);
\draw[call] (1.98,-22.5)--(1.40,-37.5);
\node[note,align=center,inner sep=2pt] at (1.45,-47.4)
 {\(n=2\)\\[1.8pt]\(-22 < \min e\)};
\fill (1,-11)circle(2.04pt);
\draw[line width=.55pt](1,-11)circle(3.37pt);
\end{scope}
\end{tikzpicture}
\caption{Lines \(e=\ell-Nn\) in the wrapped M2 sum.
(a) Each circled coefficient contributes to two of the three channels.
(b) At \(N=11,\ \ell=0\) only \(n=1\) contributes to the correction.
The line passes below the minimum at \(n=2\) and through the excluded
region for \(n\ge3\).}
\label{fig:rays}
\end{figure}
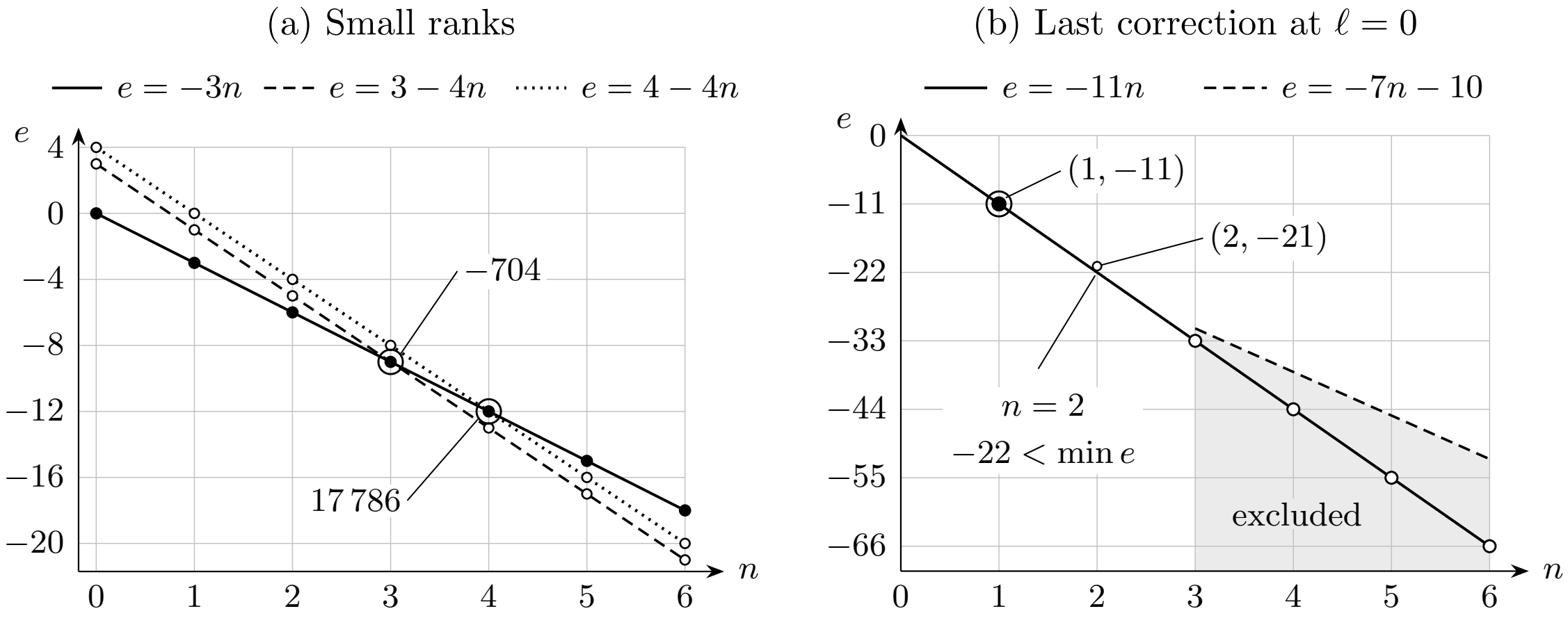

At small rank the same wrapped sector can make a large contribution
to two different indices. For example the lines for
\((N,\ell)=(3,0)\) and \((4,3)\) meet at \((3,-9)\), while the
first and third lines in \panelref{fig:rays}{a} share \((4,-12)\).
The corresponding coefficients are
\[
 c_{3,-9}=-704,\qquad c_{4,-12}=17\,786 .
\]
On three branes the sectors \(0\le n\le3\) give \(-1\,641\).
Higher sectors contribute \(+1\,639\), leaving precisely the
\(-2\) used in \paperref{Section}{sec:counts}.
\paperref{Table}{tab:m2totals} gives the corresponding sums on four branes.
Direct projection of \eqref{eq:purepole} yields the same answers.
\paperref{Appendix}{sec:first} bounds the contributing sectors and
\paperref{Appendix}{sec:small} compares them individually with the instanton sum.

For comparison we also count states before removing descendants.
In place of \(\mathcal D_{\rm pr}\) we keep only the flavor numerator,
\[
 \mathcal D_{\rm full}=1-\mathfrak p/z^2 .
\]
The constant term now allows degree 24. The \(SU(3)\) Weyl
numerator shifts the three exponents by at least \((-2,-1,0)\)
componentwise (\paperref{Appendix}{sec:chamber}). Thus \(\alpha\le(10,9,8)\)
suffices. At degrees \(22,23,24\) the deficits from this corner
sum to \(5,4,3\), respectively, giving \(21+15+10=46\) extra triples.

\begin{table}[!htbp]\centering\small
\begin{tabular}{@{}crrrcr@{}}
\toprule
\((N,r,\ell)\)&\(n\le2\)&\(n=3\)&\(n\ge4\)&Primary index&Full index\\
\midrule
\((3,48,0)\)&\(-937\)&\(-704\)&\(1\,639\)&\(-2\)&\(783\)\\
\((4,57,3)\)&\(57\)&\(-704\)&\(421\)&\(-226\)&\(-2\,834\)\\
\((4,60,4)\)&\(2\,133\)&\(-9\,369\)&\(6\,850\)&\(-386\)&\(15\,597\)\\
\bottomrule
\end{tabular}
\caption{The three indices from M2 data. The three wrapped-sector
columns sum to the primary index. The last column includes
descendants. Both indices exclude the center of mass.}
\label{tab:m2totals}
\end{table}

At small \(N\) many wrapped sectors cancel. To isolate the first
finite-rank correction we now start at large \(N\) and lower it.
For each \(n>0\) the selected power \(e=\ell-Nn\) then increases
until it reaches the support of \(\mathcal Z_n\). We will show
that \(n=1\) reaches its support first, at \(N_*=11+\ell\).

We first exclude \(n\ge3\). By \paperref{Table}{tab:flux} only crossed
positive gaps lower the valuation. Each such gap has
\(\nu_{\rm R}\le n\), \(\omega\ge1\) and costs \(3g\omega\)
degrees. Hence
\[
 g(2\omega-\nu_{\rm R})\ge -(n-2)_+g\omega,\qquad
 \sum_{\rm crossed}g\omega\le\left\lfloor\frac d3\right\rfloor ,
\]
where the subscript \(+\) denotes the positive part. Summing the
first bound over crossed gaps thus gives
\[
 \operatorname{ord}_z\big[(\Mtwo_n)^{[d]}\big]
 \ \ge\ -(n-2)_+\left\lfloor\frac d3\right\rfloor .
\]
Both the projector and the stable centered index have nonnegative
valuation (\paperref{Appendix}{sec:first}). The M2 factor has degree at
most 21. Under \(p_i=zv_i\) the selected monomial
\(z^e\mathfrak p^8=z^{e+24}(v_1v_2v_3)^8\) has order \(e+24\).
Thus for \(n\ge3\)
\[
 e\ge-24-7(n-2)=-7n-10,\qquad
 e+(11+\ell)n-\ell\ge4n-10+(n-1)\ell>0 .
\]
At \(N=11+\ell\) and \(\ell\ge0\) this excludes all \(n\ge3\)
(\panelref{fig:rays}{b}).

At \(n=1\) the magnetic sum and the abelian holonomy integral
give the free index. At \(n=2\) we expand in Fourier
modes of the relative holonomy. The six orderings of the two fluxes
and zero give geometric sums (\paperref{Appendix}{sec:first}).
For the boundary we need only the leading terms
\[
 \mathcal Z_1=-z^{-11}-4z^{-10}+O(z^{-9}),\qquad
 \mathcal Z_2=z^{-21}+z^{-20}+O(z^{-19}).
\]

At \(N_*=11+\ell\), the line in \eqref{eq:line} selects the exponents
\[
 \ell-N_*=-11,\qquad \ell-2N_*=-22-\ell<-21 .
\]
The first picks out the leading term of \(\mathcal Z_1\).
The second lies below the support of \(\mathcal Z_2\). Increasing
the rank by one moves the line below both sectors. In terms of
the shift from the stable index
\[
 \Delta\mathcal I_{N,\ell}=\mathcal I_{N,\ell}-c_{0,\ell},
\]
we obtain
\begin{equation}
 \boxed{\quad N_*=11+\ell,\qquad
 \Delta\mathcal I_{N_*,\ell}=c_{1,-11}=-1,\qquad
 \Delta\mathcal I_{N,\ell}=0\quad(N>N_*).\quad}
 \label{eq:last}
\end{equation}

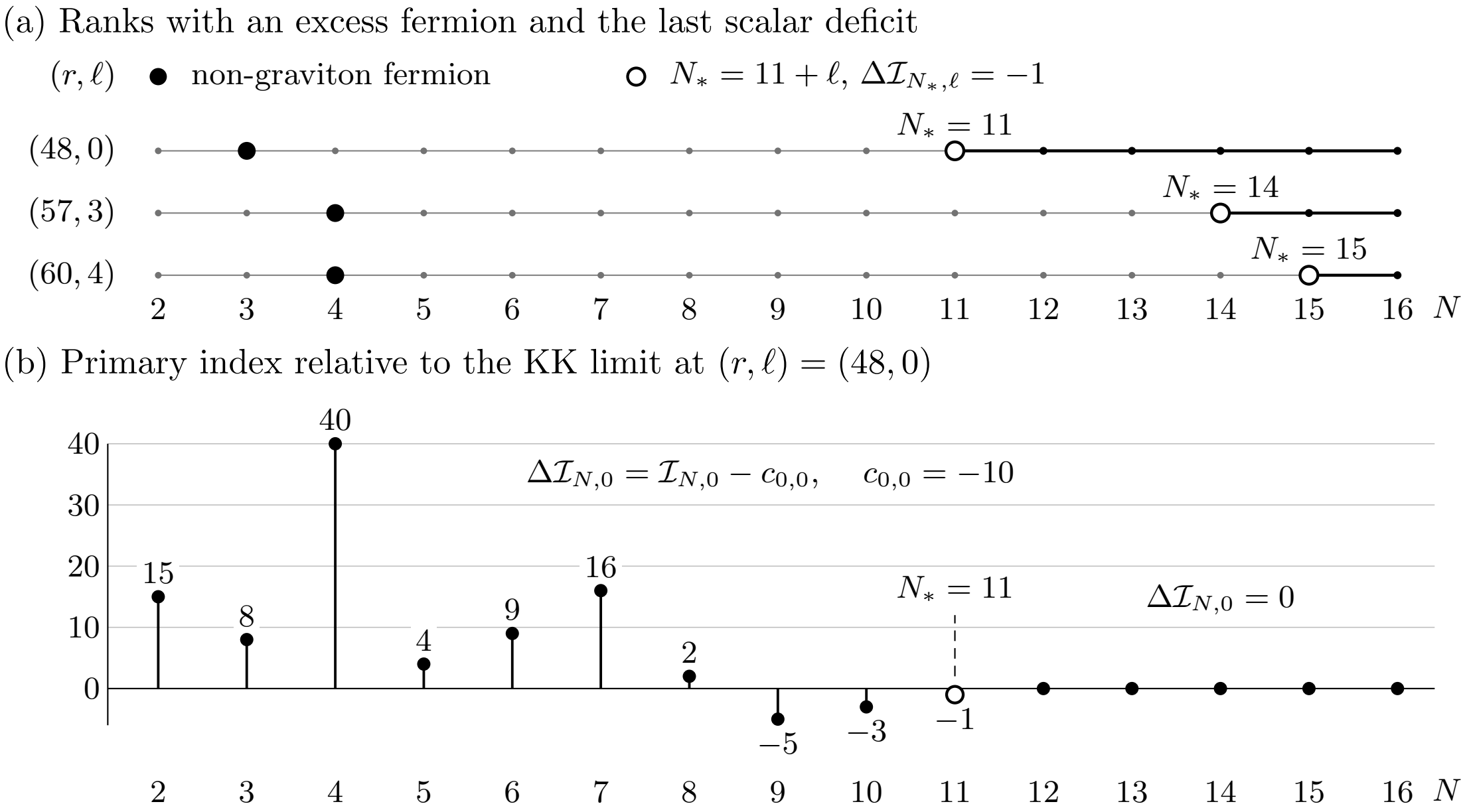
\begin{figure}[!htbp]
\centering
\begin{tikzpicture}[x=.882cm,y=1cm,>=Stealth,font=\footnotesize,
 title/.style={font=\small,anchor=west}, yl/.style={left,inner sep=2pt}]
\node[title] at (.08,2.73) {(a) Ranks with an excess fermion and the last scalar deficit};
\fill (2,2.20)circle(2.44pt);
\node[anchor=west]at(2.22,2.20){non-graviton fermion};
\draw[fill=white,line width=.8pt] (7.40,2.20)circle(2.44pt);
\node[anchor=west]at(7.62,2.20){\(N_*=11+\ell\), \(\Delta\mathcal I_{N_*,\ell}=-1\)};
\node[anchor=east] at (1.68,2.20) {\((r,\ell)\)};
\foreach \yy/\flav/\lastRank/\lo/\target in {1.46/0/11/3/48,.84/3/14/4/57,.22/4/15/4/60}{
 \draw[black!46,line width=.42pt] (2,\yy)--(16,\yy);
 \node[anchor=east] at (1.68,\yy) {\((\target,\flav)\)};
 \foreach \xx in {2,...,16}\fill[black!55] (\xx,\yy) circle(.94pt);
 \fill (\lo,\yy) circle(2.53pt);
 \draw[line width=.85pt] (\lastRank,\yy)--(16,\yy);
 \foreach \xx in {\lastRank,...,16}\fill (\xx,\yy) circle(1.12pt);
 \node[anchor=south,inner sep=3.4pt] at (\lastRank,\yy) {\(N_*=\lastRank\)};
 \draw[fill=white,line width=.82pt] (\lastRank,\yy) circle(2.53pt);}
\foreach \xx in {2,...,16}\node[below]at(\xx,.12){\(\xx\)};
\node[right]at(16.24,-.096){\(N\)};
\node[title] at (.08,-.67) {(b) Primary index relative to the KK limit at \((r,\ell)=(48,0)\)};
\begin{scope}[yshift=-3.90cm,y=.061cm]
\foreach \yy in {0,10,20,30,40}{
 \draw[black!25,line width=.3pt] (1.43,\yy)--(16.42,\yy);
 \node[yl]at(1.43,\yy){\(\yy\)};}
\node[anchor=west,fill=white,inner sep=1.25pt]at(6.1,34.8){\(\Delta\mathcal I_{N,0}=\mathcal I_{N,0}-c_{0,0}\), \quad \(c_{0,0}=-10\)};
\draw (1.43,0)--(16.42,0);
\draw (1.43,-6)--(1.43,40);
\foreach \xx/\val in {2/15,3/8,4/40,5/4,6/9,7/16,8/2,9/-5,10/-3,11/-1,12/0,13/0,14/0,15/0,16/0}{
 \draw[line width=.72pt](\xx,0)--(\xx,\val);
 \ifnum\xx=11
   \draw[fill=white,line width=.8pt](\xx,\val)circle(2.35pt);
 \else
   \fill (\xx,\val)circle(1.88pt);
 \fi
 \ifnum\val>0 \node[above,fill=white,inner sep=1.35pt,yshift=2.3pt]at(\xx,\val){\(\val\)};\fi
 \ifnum\val<0 \node[below,inner sep=3.7pt]at(\xx,\val){\(\val\)};\fi
 \node[below] at (\xx,-13.0){\(\xx\)};}
\draw[densely dashed] (11,2)--(11,12) node[above]{\(N_*=11\)};
\node at (14,14.5){\(\Delta\mathcal I_{N,0}=0\)};
\node[right]at(16.24,-16.6){\(N\)};
\end{scope}
\end{tikzpicture}
\caption{(a) The primary index reaches its stable value at \(N_*+1\).
The filled circles mark the three channels in \paperref{Table}{tab:bounds}
with an excess fermionic primary. (b) The ADHM and instanton sums
give the same shift at each rank. At \(N=3\) the shift is positive
even though \(I_X=-1\).}
\label{fig:last}
\end{figure}

One rank lower, the first two sectors contribute \(-4\) and
\(c_{2,-20-\ell}\), respectively. The latter is one for
\(\ell=0,1\) and zero otherwise. For \(n\ge4\) the gap bound
still excludes the required powers since \(3n-10+(n-1)\ell>0\).
For \(n=3\) we use the exact expansion from \paperref{Appendix}{sec:first},
\[
 \mathcal Z_3=-z^{-26}-2z^{-25}-4z^{-24}+O(z^{-23}) .
\]
At \(N=10+\ell\) the required exponent is \(-30-2\ell\), below
this range. The first contribution as we lower \(N\) occurs at
\[
 N_3=\left\lfloor\frac{26+\ell}{3}\right\rfloor,\qquad
 c_{3,\ell-3N_3}=-2^s,\qquad s=26+\ell-3N_3\in\{0,1,2\}.
\]
The stronger bound \eqref{eq:tail} in \paperref{Appendix}{sec:first} excludes
\(n\ge4\) at \(N_3\). The three separate contributions there are
\[
 \begin{array}{c|r|rrr|r}
 (r,\ell)&N_3& n=1& n=2& n=3 &\Delta\mathcal I_{N_3,\ell}\\ \hline
 (48,0)&8&-10&16&-4&2\\
 (57,3)&9&81&21&-4&98\\
 (60,4)&10&81&16&-1&96
 \end{array}
\]
In the first row the two-brane term outweighs the other two.
The shift rises from \(-5\) at \(N=9\) to \(+2\) at \(N=8\)
(\panelref{fig:last}{b}).

We can see the origin of the deficit at \(N_*\) directly in the
six-dimensional scalar ring. A symmetric sum over \(p\) distinct
brane labels vanishes when \(p>N\). A single scalar has \(r=3\)
and \(\mu=\pm1\). If \(\beta\) labels carry one scalar each,
symmetrizing them gives \(\mathbf V_\beta\).
Each remaining label contributes at least four units of \(r-\mu\).
To couple to \(\mathbf V_\ell\), the remaining factors must supply
a weight \(|\beta-\ell|\). A missing rotation singlet thus obeys
(\paperref{Appendix}{sec:kernel})
\[
 r+\ell\ge 3\beta+4(p-\beta)+|\beta-\ell|+\ell\ge4p\ge4(N+1).
\]
At equality the kernel contains a single scalar primary precisely when
\[
 N+1=\ell+3\lambda,\qquad K=\ell+4\lambda,\qquad
 \lambda\in\mathbb Z_{\ge0}.
\]
On our line the solution is
\[
 \lambda=4,\qquad N=11+\ell,\qquad K=16+\ell .
\]
Thus the loss of one scalar graviton accounts for the entire shift
in \eqref{eq:last}. The corresponding ranks are 11, 14 and 15
in \panelref{fig:last}{a}.

We can now explain the sign of the shift on three branes
in \panelref{fig:last}{b}. A finite-rank relation changes the
graviton index \(I_G\) itself. To isolate the non-graviton
contribution we must separate the two effects,
\[
 \Delta\mathcal I_{N,\ell}=(I_G-c_{0,\ell})+I_X .
\]
At \((48,0)\) the stable index is \(-10\). At \(N_*=11\) both
the graviton and the total index decrease by one. On three branes
their shifts from the stable value are
\[
 I_G-c_{0,0}=-1-(-10)=9,\qquad
 \Delta\mathcal I_{3,0}=-2-(-10)=8 .
\]
Their difference still requires an extra fermion. The same subtraction
on four branes gives an identical excess even though the shifts are
large and negative (\paperref{Table}{tab:balances}).

\begin{table}[!htbp]\centering\small
\begin{tabular}{@{}crrrrr@{}}
\toprule
\((N,r,\ell)\)&\(c_{0,\ell}\)&\(I_G\)&\(I_G-c_{0,\ell}\)&\(I_X\)&\(\Delta\mathcal I_{N,\ell}\)\\
\midrule
\((3,48,0)\)&\(-10\)&\(-1\)&\(9\)&\(-1\)&\(8\)\\
\((4,57,3)\)&\(-52\)&\(-225\)&\(-173\)&\(-1\)&\(-174\)\\
\((4,60,4)\)&\(-14\)&\(-385\)&\(-371\)&\(-1\)&\(-372\)\\
\bottomrule
\end{tabular}
\caption{The stable coefficients \(c_{0,\ell}\) agree with the primary
differences \(B_{\KK}-F_{\KK}\) in \paperref{Table}{tab:stable}. Subtracting
the graviton shift leaves \(I_X=-1\) in each channel.}
\label{tab:balances}
\end{table}

\FloatBarrier

\section{Conclusion}
\label{sec:end}

At \((r,\ell)=(48,0)\) the primary index rises from \(-10\) at
large \(N\) to \(-2\) on three coincident M5-branes. On the same three
branes the graviton index is one unit higher, \(76-77=-1\). The difference
requires a net excess of one fermionic primary outside the graviton sector.

The key step in counting these gravitons was to derive \(W_{20}=0\)
at the conformal point. Under the assumptions of \paperref{Section}{sec:disc},
\(X_N\) and \(\ker\Phi\) are supported at pairwise coincidence, so
evaluation on separated branes alone cannot establish the relation.
Assuming a nonzero descendant coupling and no additional contact term
in the cubic Ward identity (\paperref{Section}{sec:cubic}), we found that
products of \(W_{20}\) lower the graviton fermion bound from 80 to 77.
The relation and tensor bounds then agree at every \(K\).
With the module Jacobi identity \eqref{eq:jacobi} of \paperref{Appendix}{sec:jac}
they also agree on four branes at \((57,3)\) and \((60,4)\).
The proposed M5 index gives \(I_X=-1\) in each channel.

Under \hyperlink{hyp.1}{H1}, the independent graviton products at large rank lift to
independent classes in the covering. They saturate the KK bound of
\hyperlink{hyp.2}{H2}, accounting for all \(28\,529\) fermions at \((48,0)\), including
descendants. Thus every monotone fermion in these channels is a
graviton. The excess fermions and the two-brane quintet of Kim,
Lee and Song \cite{KLS} are fortuitous.

The M5 poles of the level-one ABJM index reproduce \(-2,-226,-386\)
without using the Bullimore--Mouland instanton formula. At each
degree \(d\) in the M5 rotation fugacities, the coefficients of
the normalized ADHM index \(R_n=\Pi_n(x)\Mtwo_n\) are polynomials
of degree \(d\) in \(x^n\), where \(x\) weights a rotation transverse
to the M2-branes. Using this interpolation, we verified
agreement with the instanton formula at every M5 rank through degree 21.
On \(r-3\ell=48\), the first change as \(N\) decreases occurs at
\(N=11+\ell\), where one wrapped M2-brane accounts for the loss
of one scalar graviton.

Several questions remain open.
\begin{itemize}
\setlength{\itemsep}{3pt}\setlength{\parsep}{0pt}
\item[\(\bullet\)] \emph{Fortuity without \hyperlink{hyp.2}{H2}.}
With the assumptions of \paperref{Appendix}{sec:alternative}, it would suffice to
find one \(M\ge11\) with at most 605 nonscalar bosonic primaries at
\((48,0)\), or to bound the unsigned trace over the extra parent
multiplets strictly below the minimum for a cancelling pair in
\eqref{eq:positive}.

\item[\(\bullet\)] \emph{The operator \(\Omega_{48}\).}
An explicit representative would fix \(K\) and let us test whether
\(\Omega_{48}\) lies in \(\ker\Phi_3\) and is annihilated by \(p_{20}\)
and \(p_{30}\). All three conditions are necessary for the core obtained
in \paperref{Appendix}{sec:wardproof}.

\item[\(\bullet\)] \emph{A common three-brane core.}
Under a neutral \(3+1\) split, \hyperlink{conj.one}{Conjecture~1} predicts
\(\rho_{31}U=\sigma^3\Omega\) and \(\rho_{31}V=\sigma^4\Omega\)
with the same primary \(\Omega\) and relative scalar \(\sigma\).
\paperref{Appendix}{sec:coretest} gives a criterion for both identities without the stronger Ward conditions.

\item[\(\bullet\)] \emph{The index identity at arbitrary degree.}
Relating the two winding partitions across each cut on the flux
lattice to the nested Young diagrams of \cite{BM} could explain
the cancellations among wrapped sectors in the finite-\(N\) index.
\end{itemize}

Extending the search to higher charges and ranks would test whether
fortuitous states can account for the entropy of supersymmetric
\(AdS_7\) black holes.
\clearpage
\noindent\textbf{Disclosure of AI use.}
The author acknowledges the use of AI models (ChatGPT, Claude, and Gemini)
for literature searches, algebraic manipulations, manuscript preparation, and
figure generation. More substantial AI assistance was involved in computing
the graviton multiplicities in \paperref{Section}{sec:excess} and in developing
and implementing the ADHM flux recursion in \paperref{Section}{sec:interpolate}.
The latter enabled an independent computation of the three M5 indices and
a comparison with the Bullimore--Mouland formula at all ranks through degree~21.
The author performed the subsequent calculations using the computed index
coefficients, verified the analytical derivations, and takes full responsibility
for the results and their physical interpretation.
\clearpage
\appendix

\section{Tensor-branch localization and graviton multiplicities}
\label{sec:computation}

\subsection{Stress-tensor Ward identity and free-tensor realization}
\label{sec:chart}

We first check the relative normalization of the flavor and stress
moments. Let \(K_i^{\rm conf}\) be the special conformal generator
conjugate to \(P_i\) and set \(Y_k=\bar q_k p_{02}/2\).
By supersymmetry and \eqref{eq:stress},
\(\mathcal J_1(Y_k)=[\bar q_k,-J_-]=-q_k\).
Assuming special supersymmetry covariance at separated points,
\[
 [K_i^{\rm conf},\mathcal J_1(Y_k)]\ \propto\
 \mathcal J_{\xi_i}(Y_k)-\mathcal J_{\xi_k}(Y_i).
\]
Anticommute with \(\bar q_j\) and contract with \(\epsilon_{ijk}\).
For cyclic \(i,j,k\), \(\bar q_jY_k=Z_i+P_i p_{11}/2\). Only \(r\) and \(J_0\) can occur
in this rotation trace of residual generators. The flavor singlet \(Z_i\) contributes
to \(r\) alone and integration by parts fixes the \(J_0\) term,
\[
 \sum_i\mathcal J_{\xi_i}\big(Z_i+\tfrac12P_i p_{11}\big)=c r+\tfrac32J_0,
 \qquad 6c+3=0 .
\]
The second equality follows on \(p_{20}\), with \((r,\mu)=(6,2)\).
Both \(\bar q_j\) and the first moment of \(Y_k\) kill it, the latter by
the height bound. Thus \(c=-1/2\), as assumed in \eqref{eq:stress}.

We now use the extension of the Ward identities in \paperref{Section}{sec:disc}.
On scalars a positive moment would have negative height, so \eqref{eq:taylor}
makes the scalar bracket a derivation in both slots. Lift it locally
to labelled branes with distinct coordinate pairs. The diagonals have
complex codimension two, so Hartogs' theorem extends the coefficients
across them. The bracket lowers degree by two, hence is constant on
coordinates. Permutation symmetry, centering and \eqref{eq:stress} give
\begin{equation}
 \{\phi_i,\varphi_j\}=\delta_{ij}-1/N,\qquad
 \{\phi_i,\phi_j\}=\{\varphi_i,\varphi_j\}=0 .
\end{equation}
When the \(\phi_i\) are distinct, their power sums fix them up to
permutation. The Vandermonde matrix determines \(\varphi_i\) from
\(b_a\) and centering. Its invertibility also gives \(\bar q_j\phi_i=0\)
from \(\bar q_j p_{a0}=0\) for \(1\le a\le N\). Writing \(\psi_{ij}=\bar q_j\varphi_i\),
we then recover the fermion on each brane \(i\) from
\(\bar q_j b_a=\sum_i\phi_i^a\psi_{ij}\).
Flavor covariance and the residual anticommutators give
\eqref{eq:letters}. Suppressing the brane label, evaluating
\(q_1\bar q_2\psi_3\) in either order gives
\(P_1\psi_1=-P_3\psi_3-P_2\psi_2\), the divergence constraint.
Translations generate all derivatives, and conversely all graviton
words are polynomials in these letters.

To exclude further relations set \(J_\beta(s)=\mathcal J_{\xi^\beta/\beta!}(s)\)
for \(s=p_{a+1,0},p_{a1}\), \(1\le a<N\).
Commuting \(P^\alpha\) through the moment differentiates its polynomial
weight. For \(|\alpha|=k\) and unit multi-indices \(e_b\) this gives
\[
\begin{aligned}
 J_\beta(s)P^\alpha X
   &=\delta_{\beta,\alpha}\{s,X\},
   &&|\beta|=k>0,\quad X=\phi,\varphi,\\
 [J_\beta(s),q_i]P^\alpha\psi_j
   &=-\sum_{b=1}^3\epsilon_{ijb}\delta_{\beta,\alpha+e_b}\{s,\varphi\},
   &&|\beta|=k+1 .
\end{aligned}
\]
The two rows kill all letters below heights \(2k\) and \(2k+1\),
respectively. The scalar Jacobian is block triangular with centered
Vandermonde blocks, so the first row spans all derivatives in the
height-\(2k\) scalars. For fermions encode an order-\(k\) combination
by \(c(\boldsymbol\xi)\), replacing \(P^\alpha\) by \(\xi^\alpha\).
The second row detects it unless \(\boldsymbol\xi\times c=0\).
Since the \(\xi_i\) are pairwise coprime, \(c\) must be a polynomial
multiple of \(\boldsymbol\xi\). These combinations are precisely
the derivatives of the divergence. This leaves
\[
 3\binom{k+2}{2}-\binom{k+1}{2}=(k+1)(k+3)
\]
fermion letters per centered color at order \(k\).

Suppose a further relation exists. Minimize first the maximum letter height
and then the degree in letters of that height. At positive height
the modes above span the corresponding graded partial derivatives,
one of which gives a smaller nonzero relation. At height zero
the scalar ring \eqref{eq:ring} excludes any further relation. Taking permutation invariants gives
\eqref{eq:local}. In the independent monomials each coefficient is
regular after inverting either discriminant. The two expressions
agree on the overlap, so coprimality in the labelled polynomial ring
cancels the denominators and gives \(\Phi\).

\subsection{Low-lying spectrum and cubic-current relations}
\label{sec:low}\label{sec:jac}

The index can constrain a Ward action only after we account for
gravitons and exclude extra states that cancel at the relevant weights.
To subtract the graviton character we need independence of the words
at levels \(2,\ldots,N\) through \(K=N+1\). Label the \(K\) tensor
slots, each of weight one. Each graviton identifies brane labels
within one block of a partition, allowing different blocks to share
labels. Refinement thus gives a triangular basis change to exact
equality patterns. All patterns occur for \(K\le N\). Centering kills
singleton blocks and modifies other tensors only by terms with singletons.

At \(K=N+1\) only the all-distinct pattern is missing. Its
inclusion--exclusion relation has coefficient \((-1)^{K-1}(K-1)!\)
on the one-block tensor, which requires the omitted level \(N+1\).
The retained tensors are therefore independent. Each level-\(k\)
multiplet embeds in its \(k\) labelled slots by irreducibility,
since the map intertwines the residual algebra and preserves a nonzero
scalar highest weight. Tensor products and graded permutation invariants
preserve injectivity, hence independence in \(\Hh_N\) by \eqref{eq:local}.

The refined index \cite[Conj.~3.1]{BM} matches this signed character
through \(r=14,17\) for \(N=3,4\), respectively, where \(K\le N+1\).
An extra primary of least \(r\) thus requires a partner of opposite
parity at the same \((r,\ell,[p,q])\). These labels determine the
irreducible residual character. Since the index omits \(K\), the pair
cancels including descendants.
Iterating in \(r\) pairs all extra primaries in this range.
Shortening \cite{Index,CDI} gives
\begin{equation}
 h-2p-q=
 \begin{cases}
 0 &\text{isolated series},\\
 3(j_3+1) &\text{\(A\) series},\quad K\ge\ell+3 ,
 \end{cases}
 \label{eq:short}
\end{equation}
where \(j_3\) is the parent's third Lorentz Dynkin label. In a pair
whose lower height is one or two, the member with larger \(K\) is isolated.
Its partner has
\(K'<K\) differing by an odd integer, hence belongs to the \(A\) series
and forces \(\ell\le K'-3\le K-4\). At height zero \eqref{eq:ring}
already excludes extra states.

To apply this bound consider the cubic zero modes
\[
 D=D_N=\mathcal J_1(p_{30}/3),\qquad
 D_\varphi=\mathcal J_1(-p_{03}/3) .
\]
Since \([D,\bar q_j]=0\) and \(\psi_{ij}=\bar q_j\varphi_i\),
the scalar bracket gives
\begin{equation}
 D\phi_i=0,\qquad D\varphi_i=\phi_i^2-p_{20}/N,\qquad
 D\psi_{ij}=0,\qquad [D,P_j]=0 ,
 \label{eq:D}
\end{equation}
with shifts \((\delta K,\delta\mu,\delta h)=(1,3,0)\).
Exchange \(\phi,\varphi\) for \(D_\varphi\), with \(\delta\mu=-3\).
At \(K\le5\) on four branes, injectivity fixes the UV action from
tensor evaluation once the output lies in \(G_4\).
The table compares the allowed extra states, including descendants,
with the current images we need. The entries for
\paperref{Section}{sec:cubic} refer to \(\mathfrak D_\pm\) on three branes.
For four branes the last column gives the input degree and the minimum
output weight of \(D\). By \eqref{eq:kk} a level-\(k\) letter before
translations has lowest weight \(h-k\), so \(D\) gives \(\mu\ge h-k+3\).
Translations commute with \(D\).
\begin{center}\small
\begin{tabular}{@{}ccccl@{}}
\toprule
\(K\)&\(h\)&\(r\)&Possible extra flavor&Required output\\
\midrule
3&2&11&none&\(\mathbf V_3\) in \paperref{Section}{sec:cubic}\\
4&1&13&\(\ell=0\)&cubic, \(\mu\ge1\)\\
4&2&14&\(\ell\le1\)&cubic, \(\mu\ge2\), also \(\mathbf V_2\) in \paperref{Section}{sec:cubic}\\
4&3&15&\(\ell\le2\)&cubic, \(\mu=3\)\\
5&1&16&\(\ell\le1\)&quartic, \(\mu\ge0\)\\
5&2&17&\(\ell\le2\)&quartic, \(\mu\ge1\)\\
\bottomrule
\end{tabular}
\end{center}
At \(K=4\) any hidden primary at height one or two is a flavor singlet.
Its first odd descendants are doublets, so neither three-brane output can mix.
The height-three row concerns rotation singlets only. Such a primary is
\(A\)-type with \(\ell\le1\), and descendants of lower singlets reach at most
\(\ell=2\). For quartic inputs \(D\) shifts \(K,\mu\) by odd integers.
The output therefore has \(\mu\equiv K-h\bmod2\), since each odd
raising flips both height and flavor parity. At \(K=5\) this leaves
only a singlet at height one and a doublet at height two, including
descendants of that singlet.

To isolate the doublet compare \(DD_\varphi Z_+\) with
\(D_\varphi DZ_+\). At \(K=4,\mu=-2\), \(D_\varphi Z_+\) can contain
stress products, translated quartic scalars and the lowest weight
of the quartic \(\mathbf V_2\). With centered commuting \(\upsilon_i\)
and odd \(\theta_j\), set \(\psi_{ij}=\upsilon_i\theta_j\).
The fermion bilinear in \(D_\varphi Z_+\) becomes
\[
 \begin{aligned}
 \tfrac32\sum_i(\varphi_i^2-p_{02}/4)\psi_{i2}\psi_{i3}
 &=\tfrac32(A-B/4)\theta_2\theta_3,\\
 (A,B,C)&=\left(\sum_i\varphi_i^2\upsilon_i^2,\ p_{02}\sum_i\upsilon_i^2,\
   \Big(\sum_i\varphi_i\upsilon_i\Big)^2\right).
 \end{aligned}
\]
Translated scalars have no such term and stress products span \(B,C\).
Thus \(A\) detects the quartic component, since at \(\varphi=(1,-1,0,0)\)
\[
 \begin{array}{c|rrr}
 \upsilon&A&B&C\\\hline
 (0,0,1,-1)&0&4&0\\
 (1,1,-1,-1)&2&8&0\\
 (1,-1,0,0)&2&4&4
 \end{array}
 \qquad \det(A,B,C)=-32 .
\]

The scalar bracket gives \(\{p_{30}/3,-p_{03}/3\}=-p_{22}+p_{20}p_{02}/4\).
For its action on \(Z_+\) we assume the additional module Jacobi identity
\begin{equation}
 [D,D_\varphi]Z_+=\mathcal J_1(-p_{22}+p_{20}p_{02}/4)Z_+ .
 \label{eq:jacobi}
\end{equation}
Project onto \(\mathbf V_1\) modulo \(G_4\). The \(p_{22}\) term belongs to
\(\mathbf V_4\otimes\mathbf V_1=\mathbf V_5\oplus\mathbf V_3\).
By \eqref{eq:taylor} the product gives only flavor rotations and
scalar-valued first moments. Since \(DZ_+\) has weight four, it
contains no quartic \(\mathbf V_2\), so \(D_\varphi DZ_+\in G_4\)
from products and translated scalars. Only the quartic lowest weight
in \(D_\varphi Z_+\) can contribute to the projected commutator.
Its nonzero coefficient therefore forces its doublet image into
\(G_4\). The extreme weights \(+3,-2\) couple nontrivially to the
unique \(\mathbf V_1\) in \(\mathbf V_3\otimes\mathbf V_2\).
Injectivity at \(K=5\) and flavor covariance now fix the full doublet action.

For the four-brane rows of \paperref{Table}{tab:low} we close the scalar
relations under products, translations and odd raisings. In increasing
degree and height we apply \(J_-^jD\), \(0\le j\le3\), to the preceding
degree. We assign independent symbols to each unknown letter image and
its flavor lowerings (the height-one ambiguity, all \((K,h)=(5,3)\)
and height-four images), retaining only combinations in which all
symbols cancel. Evaluation on centered
tensor letters with four independent Grassmann parameters gives ranks
complementary to the rational relation ranks in each weight space.
Quotienting by compact lowerings and total descendants gives the primary counts.
Leaving the doublet undetermined gives relation ranks \(9,26,113,77\)
in the last four rows. The three-brane argument is independent of \eqref{eq:jacobi}.

\subsection{Residual primary projection and rank computations}
\label{sec:primary-projection}\label{sec:height3}

Remove the free tensor from the index of \cite[Conj.~3.1]{BM}.
As in \paperref{Section}{sec:rays}, set \(z=t^3u,\ p_i=t^2a_i\),
\(a_1a_2a_3=1\), so \(t,u\) count \(r,\mu\). A dominant monomial has
\[
 z^\mu p_1^i p_2^j p_3^k,\quad i\ge j\ge k\ge0,\quad
 \mu\ge0,\qquad r=3\mu+2(i+j+k),\quad k\le\lfloor r/6\rfloor .
\]
Since \(p_3\) counts instantons in \paperref{Appendix}{sec:dualchecks},
only sectors up to \(\lfloor r/6\rfloor\) enter this ordered expansion. For two branes we clear the
common denominator of \(t\)-degree zero and divide it out after summing
at fixed \(k\). To remove three translations and six odd raisings per
freely induced module, multiply by
\begin{equation}
 \mathcal I_{\rm inv}=
 \frac{\prod_{i=1}^3(1-t^2a_i)}
 {\prod_{i=1}^3(1-tu/a_i)(1-tu^{-1}/a_i)} .
 \label{eq:inv}
\end{equation}

This division could miscount primaries if a lower module had a null
descendant at the target weight. Such a descendant must have the same quadratic \(\mathfrak{osp}(6|2)\)
Casimir as its parent. For labels \((r,\ell,[p,q])\) we use a
three-row weight \(\lambda\) of size \(r\). Up to a common scale
and additive constant, the shifted Casimir is given by
\begin{equation}
 \begin{aligned}
 \lambda&=(\lambda_3+p+q,\lambda_3+p,\lambda_3),\qquad
 \lambda_3=(r-2p-q)/3,\\
 C_{\rm res}(\lambda,\ell)&=(\lambda_1+1)^2+\lambda_2^2+
 (\lambda_3-1)^2-(\ell+1)^2 .
 \end{aligned}
 \label{eq:casimir}
\end{equation}
The shift \((1,0,-1;1)\) is half the even minus half the odd root
sum for the positive roots in signature \((+,+,+,-)\),
\[
 \Delta_{\bar0}^+=\{\epsilon_i-\epsilon_j,-\epsilon_i-\epsilon_j:i<j\}
 \cup\{2\delta\},\qquad
 \Delta_{\bar1}^+=\{-\epsilon_i\pm\delta\}.
\]
From \((\lambda',\ell')\), an odd raising in \([0,1]\) adds one box
and changes flavor by one. A translation in \([1,0]\) adds two boxes
in distinct rows. Hence by \eqref{eq:short}
\[
 d_\lambda=\sum_i(\lambda_i-\lambda'_i)>0,\qquad
 \lambda_i\ge\lambda'_i,\quad |\ell-\ell'|\le d_\lambda,\quad
 \lambda'_3\ge\ell'.
\]
With \(\rho_i=2-i\) the difference satisfies
\begin{equation}
\begin{aligned}
 C_{\rm res}-C'_{\rm res}
 &=\sum_i(\lambda_i-\lambda'_i)(\lambda_i+\lambda'_i+2\rho_i)
  -(\ell-\ell')(\ell+\ell'+2)\\
 &\ge d_\lambda(\lambda_3+\ell'-2)-d_\lambda(\ell+\ell'+2)
 =d_\lambda(\lambda_3-\ell-4).
\end{aligned}
 \label{eq:gap}
\end{equation}
For rotation singlets on \(r-3\ell=48\), \(\lambda_3=\ell+16\) gives
a gap of at least \(12d_\lambda\), excluding even iterated subquotients
since they inherit the Casimir. Minimizing over ordered nonnegative
integral \(\lambda'\) and flavors \(\ell'\) as above gives gaps
\(29,24,28,28\) at \((48,0),(54,4),(57,3),(60,4)\), respectively.
In \paperref{Table}{tab:tests}, \(\lambda_3-\ell\ge6\) also suffices.
There we checked \eqref{eq:inv} by inverting the finite exterior
characters with shifted Weyl reflections.

Restrict \eqref{eq:kk} to \(2\le k\le N\) before taking the Fock
character. Applying \eqref{eq:inv} and Weyl projection gives
\((-1)^{r-K}w_K\). Let \(\mathsf A_K\) map products of relations and
their descendants into the \(w_K\) primary words and \(\mathsf E_K\)
evaluate the words modulo descendants of \emph{all} tensor operators.
Every UV relation vanishes on tensors, so
\[
 \im\mathsf A_K\subseteq\ker(\text{words}\to\cP G_N)\subseteq
 \ker\mathsf E_K,\qquad
 a_K\le\rank\mathsf A_K,\quad g_K^{\rm ten}\le\rank\mathsf E_K .
\]

Modulo descendants, a raising \(L\) satisfies
\((LR)u=-(-1)^{|L||R|}R(Lu)\), where \(|\cdot|\) denotes parity.
Moving all raisings onto \(u\) therefore bounds the rank from a
relation \(R\) of type \((r_i,K_i,\ell_i,[p_i,q_i])\)
by the number of partners \(u\), including descendants.
For rotation singlets count \([q_i,p_i]\) at \((r-r_i,K-K_i)\)
in the graded Fock character of levels \(2,3,4\), once for each flavor
\(|\ell-\ell_i|,|\ell-\ell_i|+2,\ldots,\ell+\ell_i\).
This gives the following bounds for \paperref{Table}{tab:four},
\[
 \begin{array}{c|ccccc|cccc}
 (r,K)&\multicolumn{5}{c|}{\text{scalar relations }(K_i,\ell_i)}&
 \multicolumn{4}{c}{\text{current relations at }r_i}\\
 &(6,2)&(7,3)&(8,4)&(7,1)&(8,0)&23&26&27&28\\ \hline
 (57,14)&1514&256&56&177&19&495&161&42&85\\
 (60,13)&171&49&0&17&0&52&0&0&0
 \end{array}
\]
Among these nine multiplets, omitting \(r_i=23\) leaves sums
\(2\,310\) and \(237\). Other fermionic blocks cannot compensate
since their upper bounds already equal their tensor ranks.

For lower bounds on both ranks we construct functionals annihilating
descendants in \eqref{eq:primary}. Assign each slot three commuting
doublets \(\mathsf s_i\) and one odd doublet \(\eta\).
Let brackets denote antisymmetric contraction with \(\epsilon_{12}=1\).
For cyclic \(i,j,k\) we realize \eqref{eq:letters} by
\begin{equation}
 \phi=1,\qquad \varphi=\eta_1\eta_2,\qquad
 \psi_i=[\mathsf s_i,\eta],\qquad P_k=-[\mathsf s_i,\mathsf s_j].
 \label{eq:oscillator}
\end{equation}
Here \(1\) represents \(\phi\) in a labelled slot.
The action of \(q_i\) multiplies by \(\psi_i\), while \(\bar q_i\)
differentiates \(\eta\) along \(\mathsf s_i\).
Schouten's identity gives the divergence constraint, and
\[
 \bar q_i\psi_j=-[\mathsf s_i,\mathsf s_j]=P_k,\qquad
 \psi_i\psi_j=-P_k\varphi .
\]
For a degree-\(k\) factor sum over its slots \(c\),
\[
 \mathsf b=\sum_c\eta_{c1}\eta_{c2},\qquad
 \mathsf k_i=\sum_c[\mathsf s_{ic},\eta_c],\qquad
 \beta_1=\sum_c[\mathsf s_{2c},\mathsf s_{3c}] .
\]
Summing over assignments sends \(p_{k0}\) to \(k!\).
Flavor lowering multiplies by \(\mathsf b\), fixing the relative normalizations in \eqref{eq:w},
\begin{equation}
 \begin{aligned}
 p_{k-j,j}&\mapsto(k-j)!\mathsf b^j,\qquad \partial\mapsto-\beta_1 ,\\
 \Psi_i^{k-j-1,j}&\mapsto(k-j-1)!\mathsf k_i\mathsf b^j\qquad(j<k).
 \end{aligned}
 \label{eq:polarizedW}
\end{equation}
In particular \(Z\) maps to \(\mathsf k_2\mathsf k_3-\beta_1\mathsf b/2\).
We use the singlet \(2W_{20}\) to separate its products from scalar descendants.

Each \(\eta\) lowers weight by one, so weight \(\ell\) requires
Grassmann degree \(b=K-\ell\ge3\) in the spinning blocks.
Choose mutually isotropic vectors \(E_a\in\mathbb F_\wp^{2K}\)
and independent odd \(\theta_a\), \(1\le a\le b\), \(\wp=8\,388\,593\).
With \(E_{ac}\) the doublet in slot \(c\), set
\[
 \sum_{c=1}^K[E_{ac},E_{a'c}]=0,\qquad
 \mathsf s_{ic}=E_{ic},\qquad \eta_c=\sum_{a=1}^b E_{ac}\theta_a .
\]
Isotropy sets the total \(P_i,q_i,J_-\) multipliers to zero.
By the chain rule total \(\bar q_i\) acts as \(\partial_{\theta_i}\),
whose image has no term of degree \(b\). Extracting the coefficient
of \(\theta_1\cdots\theta_b\) thus kills all descendants and flavor lowerings.
For \(\mathsf A_K\) keep each factorization by degree, contract
rotation indices to singlets and impose graded symmetry on identical
factors. For \(\mathsf E_K\) also sum over color assignments at fixed
occupation. Identifying spinors within a color can only weaken the bound.

On four branes the centered orthonormal coordinates \(\xi,\upsilon,\zeta\)
give \(\phi_I=(\pm\xi\pm\upsilon\pm\zeta)/2\) with an even number
of minus signs. Thus
\[
 p_{20}=\xi^2+\upsilon^2+\zeta^2,\qquad p_{30}/3=\xi\upsilon\zeta,\qquad
 (3p_{20}^2-4p_{40})/2=\xi^4+\upsilon^4+\zeta^4 .
\]
Polarize this invertible triangular basis in both scalars.
The kernel modulo products of lower relations gives the five
scalar multiplets of \paperref{Section}{sec:counts}. We add the last
four rows of \paperref{Table}{tab:low} in a rational Ward basis.

Lift a basis of the span of the \(E_a\) to \(\mathbb Q\) successively.
Isotropy with earlier vectors imposes linear constraints with a pivot
minor invertible modulo \(\wp\). Lifting the remaining linear
combinations thus introduces no denominator divisible by \(\wp\).
Each nonzero minor bounds the rational rank from below. For example,
\[
\begin{array}{c|rrrr}
 (r,K)&(48,11)&(48,11)&(48,12)&(60,15)\\\hline
 \text{map and order}&\mathsf A,\ 34+3&\mathsf E,\ 63&
 \mathsf A,\ 126+18&\mathsf E,\ 12\,880\\
 \det\bmod\wp&4\,031\,351&6\,728\,479&5\,713\,952&4\,217\,357
\end{array}
\]
In the two relation minors the sums separate columns from \eqref{eq:rhos} and \eqref{eq:w}.
At \(K=12\) the partners of \(W_{20}\) have labels
\((r,K,\ell,[p,q])=(28,6,0,[0,1])\). For the full level-\(k\)
module \(\mathcal V_k\) of \eqref{eq:kk}, including descendants,
the graded powers \(\operatorname{Sym}^3\mathcal V_2\) and
\(\operatorname{Sym}^2\mathcal V_3\) supply \(47+6=53\) partners.
Their image overlaps the scalar span in \(126+53-144=35\) dimensions
modulo \(\wp\) (\paperref{Table}{tab:three}). Only the joint rank
enters \eqref{eq:sandwich}. The order-\(12\,880\) minor saturates
the \(K=15\) tensor bound in \paperref{Table}{tab:four}.

At \(K=16\) on three branes, \(\phi=(-1,0,1)\), \(\varphi=(1,-2,1)\)
give \(\mathfrak g_4^4=12^4\), exhibiting the surviving singlet.
On four branes average over permutations \(g\) with cycles \(c\).
Removing the center by the numerator yields the scalar multiplicities
\[
 f_g(t)=\frac{1-t}{\prod_c(1-t^{|c|})},\qquad
 m_{a,b}=\frac1{24}\sum_{g\in S_4}[t^a]f_g(t)\,[t^b]f_g(t).
\]
Set \(a=(K+\ell)/2,\ b=(K-\ell)/2\). Subtracting the next weight gives
\[
 m_{a,b}-m_{a+1,b-1}
 =\begin{cases}
 150-140=10 & (K,\ell)=(19,3),\\
 184-168=16 & (K,\ell)=(20,4).
 \end{cases}
\]

For \((r,K)=(60,19)\), \(K-\ell=15\), we take the tensor quotient
directly. Write \(X_{a,\pm}\) for the scalar polarizations of the three
centered colors. Up to scalar factors the only height-three rotation
singlets modulo the divergence are
\[
 \mathsf R_{ab}^{\pm}=\sum_i(P_i X_{a,\pm})\psi_{bi},\qquad
 \mathsf U_{abc}=\sum_{ijk}\epsilon_{ijk}\psi_{ai}\psi_{bj}\psi_{ck}.
\]
The first fermion index denotes color as in \eqref{eq:D}. Fermi
statistics and antisymmetry of \(\epsilon_{ijk}\) make \(\mathsf U\)
symmetric in color. The \(S_4\) action permutes colors and flips signs
in pairs, so odd \(K\) requires three odd occupations. Multiply
\(\mathsf R,\mathsf U\) by scalar monomials of degrees \(17,16\),
respectively. Averaging at \(\mu=4\) gives \(2\,492\) monomials.
Quotient by \(J_-\) from weight six and total raisings. For scalar \(f\),
\begin{equation}
 \sum_{ijk}\epsilon_{ijk}q_i(\psi_{aj}\psi_{bk}f)
 =-2(\mathsf R_{ab}^-+\mathsf R_{ba}^-)f
   +\sum_c\mathsf U_{abc}\,\frac{\partial f}{\partial X_{c,+}} .
 \label{eq:jet3}
\end{equation}
For \(\bar q_i\) reverse the first sign and exchange polarizations.
Other sources, up to scalar factors, are differentiated scalars for
\(q_i,\bar q_i\) and single fermions for \(P_i\). Fraction-free
elimination gives rank \(2\,450\) over \(\mathbb Q\) for \(19\,355\)
columns. With \(f_j\) polarizations of the scalar generators, the products
\[
 \sum_i(P_i f_1)(q_i f_2),\qquad
 \sum_{ijk}\epsilon_{ijk}(q_i f_1)(q_j f_2)(q_k f_3)
\]
times scalar invariants span the remaining \(2\,492-2\,450=42\)
directions. Adjoining 42 such columns to a basis of the relations gives
determinant \(1\,329\,691\bmod\wp\).

\subsection{Tensor-algebra kernel at the boundary \texorpdfstring{\(r+\ell=4(N+1)\)}{r+l=4(N+1)}}
\label{sec:kernel}

To bound the loss of graviton primaries, first count the kernel
of tensor evaluation. Before centering, stable invariants have a
basis of graded orbit sums, one nonconstant monomial per occupied
color. Repeated odd monomials vanish. Inclusion--exclusion expresses
each sum in power sums. Evaluation on \(N\) colors kills precisely
the basis elements with \(p>N\) occupied colors.

Divide this kernel character by the common free center and multiply
by \eqref{eq:inv}, valid in the channels with a Casimir gap.
If \(\beta\) colors each carry a single scalar, they give
\(\mathbf V_\beta\). Every other color costs at least four units
of \(r-\mu\), the inverse center and raising factors at least zero.
To couple to \(\mathbf V_\ell\) the remaining flavor label must
be \(|\beta-\ell|,|\beta-\ell|+2,\ldots,\beta+\ell\).
Summing these multiplicities telescopes to the weight multiplicity at
\(|\beta-\ell|\) minus that at \(\beta+\ell+2\). Hence
\[
 r+\ell\ge3\beta+4(p-\beta)+|\beta-\ell|+\ell\ge4p .
\]
Equality at \(r+\ell=4(N+1)\) forces \(p=N+1,\ \beta\ge\ell\).
Only weight \(\beta-\ell\) and the constant of the inverse center survive.
Let \(v,y\) count \(p-\ell,K\). Each unit of remaining weight requires
one extra single scalar, contributing \(vy\). Thus a color of weight
\(\mu\) carries \(v^{1+\mu}\), an inverse raising factor \(v^\mu\),
and both carry \(y^\mu\) in addition to their own \(K\)-weight.
After extracting \(y^\ell\) the letters are
\[
\begin{array}{c|cccc}
 &\phi^2&P_i\phi&\psi_i&\text{inverse odd raising factor}\\\hline
 &v^3y^4&v^2y^2\,\mathbf3&-vy\,\overline{\mathbf3}&vy\,\overline{\mathbf3}
\end{array}
\]
The last column generates the geometric series from the weight-one
odd raisings in \eqref{eq:inv}. It cancels the fermion letter
before exponentiation.
No positive symmetric power of \(\mathbf3\) contains a singlet, leaving
\[
 [v^{N+1-\ell}]\frac{y^\ell}{1-v^3y^4}
 =\begin{cases}y^{\ell+4\lambda}&N+1-\ell=3\lambda,\quad\lambda\in\mathbb Z_{\ge0},\\
 0&\text{otherwise}.\end{cases}
\]
On \(r-3\ell=48\) (\paperref{Section}{sec:tensor}),
\eqref{eq:gap} in \paperref{Appendix}{sec:primary-projection}
justifies projection. Parity is fixed at each \(K\), so no primaries
cancel. Here \(\lambda=4\), leaving one scalar at \(K=16+\ell\).

Stable KK words embed in the stable tensor algebra by
\paperref{Appendix}{sec:low}. Every UV relation vanishes on tensors,
so the kernel of the map to \(G_N\) embeds in the tensor kernel.
Unitarity preserves the inclusion on primaries. All stable scalar
power sums are KK words and \eqref{eq:ring} fixes their UV evaluation.
The missing scalar therefore attains the bound in \eqref{eq:last}.

\section{Inverse limits and covering ambiguities}
\label{sec:limit}

In a fixed charge sector, assume finite-dimensional cohomology at
each rank and degreewise surjections on chains. Then
\eqref{eq:persistence} is an equality for the full inverse limit,
\[
 \widetilde{\cC}=\varprojlim_M\cC_M
 \quad\Longrightarrow\quad
 \M_N=\mathcal Y_N^\infty,\qquad
 \mathcal Y_N^\infty=\bigcap_{M>N}\im t_{M,N}.
\]
Indeed, the decreasing images stabilize. Choose \(M\) beyond
stabilization at both \(N\) and \(N+1\). Then
\(t_{M,N}=t_{N+1,N}t_{M,N+1}\) gives
\(t_{N+1,N}\mathcal Y_{N+1}^\infty=\mathcal Y_N^\infty\).
Induction gives compatible classes. To make their representatives
compatible, lift a primitive of the mismatch between the chosen
cycle \(c_N\) and the projection of the next cycle \(d_{N+1}\),
\[
 \pi_{N+1,N}d_{N+1}-c_N=Q_N\beta_N,\qquad
 \pi_{N+1,N}\widehat\beta_N=\beta_N,\qquad
 c_{N+1}=d_{N+1}-Q_{N+1}\widehat\beta_N .
\]
Chain surjectivity supplies \(\widehat\beta_N\). Now \(c_{N+1}\)
is closed and projects to \(c_N\). Iterating upwards and projecting
downwards gives the required lift.

A smaller strict covering can miss this sequence. Take an odd cycle
\(f\) and \(M\) pairs \(Qa_i=b_i\) with \(a_i\) odd, dropping the last
pair on descent. In the inverse limit retain the pairs of finite
support and the span of
\[
 \widetilde f_M=f+\sum_{i=1}^M a_i,\qquad
 (\widetilde Q\widetilde f)_M=\sum_{i=1}^M b_i .
\]
Subtracting the first \(M\) terms recovers \(f\) at any finite rank.
The kernels decrease strictly by one pair at each step and intersect
in zero. Yet no finite sum cancels the differential of \(\widetilde f\),
which must enter any lift of \([f]\) with coefficient one.
This requires an infinite-dimensional covering in this sector.
Otherwise the kernels would stabilize at zero.

Even the unsigned spectra leave \(t_{M,N}\) undetermined. Suppress
a common graviton summand. Take an odd cycle \(f_3\) at rank three,
and at rank four an odd cycle \(f\), an even cycle \(g\) and a pair
\(Q_4a=b\) with \(a\) odd. Two surjective chain maps give
\begin{equation}
 \begin{array}{c|cccc|c}
 & f&g&a&b&\rank t_{4,3}\\\hline
 \pi_{4,3}^{\rm I} & f_3&0&0&0&1\\
 \pi_{4,3}^{\rm II}&0&0&f_3&0&0
 \end{array}.
 \label{eq:ambiguity}
\end{equation}
The signed dimensions are \(-1,0\) in either tower. In I, \(f\)
lifts \(f_3\). In II, \(a\) projects to \(f_3\) but every primitive
of \(b\) projects to \(f_3\) as well. Thus \(b\) represents a nonzero
obstruction in the kernel cohomology \eqref{eq:connect}.
Adding one contractible pair per higher rank and projecting it out
on descent extends both examples to strict coverings.

In general, split finite complexes over \(\C\) into cohomology
representatives and contractible pairs. A graded map on cohomology
lifts by killing the source pairs. To make it surjective on chains,
add a pair \(Qa=b\) mapping to \(v,Qv\) for each homogeneous basis
vector \(v\) of a complement to the image. This changes the microscopic
complex while preserving the induced map.

\section{ADHM flux recursion and M5 instanton checks}
\label{sec:expansion}

\subsection{Finite-rank interpolation, inversion and the half-line recursion}
\label{sec:flux}

For a fixed monomial of degree \(d\) in \(\boldsymbol p\), we must
show that \(\Pi_j(x)[w^j]C_x(w)\) is polynomial in \(x\) and vanishes
for \(j>d\). We first remove unexcited sites from the flux sum.

Expand the ADHM integral \eqref{eq:grandflux} in traces. At flux \(s\)
let the partitions \(\lambda_s,\lambda'_s\) record the windings of
traces of \(g_s,g_s^{-1}\). The central \(U(1)\) integral requires
both partitions to have the same size \(\omega_s\).
In the Schur expansion of traces of cycle type \(\lambda\), the
coefficient of \(s_\nu\) is the symmetric group character
\(\chi^\nu_\lambda\). At occupation \(m\) only diagrams with at most
\(m\) rows survive. Haar orthogonality gives
\begin{equation}
 \mathsf U_m(\lambda_s,\lambda'_s)
 =\sum_{\substack{\nu\vdash\omega_s\\\operatorname{len}(\nu)\le m}}
    \chi^\nu_{\lambda_s}\chi^\nu_{\lambda'_s}.
 \label{eq:haar}
\end{equation}
For \(s\ge0\) the factor \(1-wx^s\) replaces the integral by
\(\mathsf U_m-\mathsf U_{m-1}\), with \(\mathsf U_{-1}=0\).
Only diagrams with exactly \(m\) rows survive, so the occupation
\(k_s=m\) satisfies \(k_s\le\omega_s\) and vanishes at unexcited
sites. For \(s<0\) the bare flux already costs positive degree,
so we keep the original occupation \(n_s\).

Half the total trace winding is \(\sum_s\omega_s\).
Per unit of winding, a self edge or a link contributes one to
this sum and costs at least one or \(3/2\) degrees, respectively.
A frame leg contributes \(1/2\) and costs at least one degree
(\paperref{Table}{tab:flux}). Including bare fluxes we can now bound the power \(j\) of \(w\),
\begin{equation}
 j=\sum_{s\ge0}k_s+\sum_{s<0}n_s
 \le\sum_s\omega_s+\sum_{s<0}|s|n_s\le d .
 \label{eq:cost}
\end{equation}
At fixed \(d\) only uncrossed positive gaps can be arbitrarily large.
Translating all sites to the right of such a gap by one step gives
the ratio \(x^{j_{\rm R}}\), where \(j_{\rm R}\) sums their \(k_s\).
It decreases strictly across occupied sites, so the geometric
denominators are distinct factors of \(\Pi_j(x)\).
The remaining sum is finite. Winding balance across each gap pairs
the half-powers of \(q_{\rm M}\), and frame neutrality pairs the
square roots of \(p_1p_2\). Symmetric and exterior powers give
integral multiplicities under Haar projection. Differences and
multiplication by \(\Pi_j(x)\) preserve integrality, proving the
first line of \eqref{eq:top}.

At \(j=d\) equality in the first bound of \eqref{eq:cost}
excludes oscillators at negative sites and bare fluxes below
\(-1\). Equality in the second excludes links and frame legs.
Only the bare site at \(-1\) and the self-edge letters
\(p_1,p_2,p_3x\) at \(s\ge0\) remain. Self edges give
\(\lambda_s=\lambda'_s\), and the unique diagram of size and length
\(\omega_s\) is \((1^{\omega_s})\). Its sign character squares to
one, so the three letters generate symmetric powers. Including
the bare site gives
\begin{equation}
 \frac{1}{1-wp_3}\prod_{s\ge0}
 \frac{1}{(1-wp_1x^s)(1-wp_2x^s)(1-wp_3x^{s+1})}
 =\prod_{i=1}^3(wp_i;x)_\infty^{-1}.
\end{equation}
For \(a+b+c=d\) the coefficient of \(w^dp_1^ap_2^bp_3^c\)
is \(1/(\Pi_a(x)\Pi_b(x)\Pi_c(x))\). Multiplying by \(\Pi_d(x)\)
proves the second line of \eqref{eq:top}. The gap denominators were
known at fixed rank \cite[App.~B.2, Eq.~(B.4)]{O}. The Haar
differences give a uniform degree bound in \(w\).

The first Euler series below gives \eqref{eq:inverse} by extracting
\([w^j](w;x)_\infty\Xi_x(w)\). The second continues the degree-zero
factor coefficientwise to \(x=1/z\),
\[
 (w;x)_\infty=\sum_{h\ge0}\frac{(-w)^h x^{\binom h2}}{\Pi_h(x)},
 \qquad
 \sum_{n\ge0}\frac{w^n}{\Pi_n(1/z)}
 =\sum_{n\ge0}\frac{(-w)^n z^{n(n+1)/2}}{\Pi_n(z)}
 =(wz;z)_\infty .
\]
At \(w=z^N\) the last product becomes \((z;z)_\infty/\Pi_N(z)\).
Multiplication by \(C_x(z^N)\), polynomial in \(z^N\) at each
degree, gives the wrapped sum in \eqref{eq:giant}.

For the reverse transform set
\(\alpha_j=[w^j]C_x(w)\) and sum the poles \eqref{eq:residue}
with fugacity \(\widetilde w\),
\begin{align}
 C_z(\widetilde w)&=(\widetilde w;z)_\infty
 \sum_{N\ge0}\frac{\widetilde w^N\widehat{R}_N^{(5)}}{\Pi_N(z)}
 =\frac{\sum_j \alpha_j(\widetilde w;z)_j}{C_x(1)},\notag\\
 C_z(1)&=1/C_x(1),\qquad
 \frac{C_z(x^n)}{C_z(1)}=\sum_j\alpha_j(x^n;z)_j=R_n .
\end{align}
At each \(j\) the sum over \(N\) gives \(1/(\widetilde w z^j;z)_\infty\).
At \(\widetilde w=1\) only \(\alpha_0=1\) survives. At
\(\widetilde w=x^n\) we recover \eqref{eq:newton}, since
\((x^n;z)_j=\Pi_j(x)\qb{n}{j}\) for \(j\le n\) and vanishes for \(j>n\).
For example, at order \(\mathfrak p=p_1p_2p_3\) we obtain
\[
\begin{array}{c|ll}
 h&[\mathfrak p]R_h&[\mathfrak p]\widehat R_h^{(5)}\\\hline
 1&x^2-3x&z^3+3z^2-2z-2+z^{-1}\\
 2&3-2x-5x^2&z^6+3z^5+6z^4+5z^3-2z^2-5z-1+z^{-1}
\end{array}
\]
The poles include the free tensor. The \(A_1\) index is the
ratio of the unnormalized rank-two and rank-one indices in
\eqref{eq:purepole}. The corresponding M2 differences are
\[
 [\mathfrak p](D_1,D_2,D_3)
 =(x^2-3x,\ 3+x-3x^2-x^3,\ 1+2x+2x^2+x^3).
\]

To evaluate \(D_j\), cut the flux lattice at the frame and integrate
one site at a time. Only the windings across each cut are needed.
Set \(q=q_{\rm M}\), \(L=\mathcal A-1\) in \eqref{eq:flux}.
For winding \(r\), \(F_r\) denotes the letter \(F\) with fugacities
raised to the \(r\)-th power. For a partition \(\lambda\) with
\(m_r\) parts of size \(r\), write
\[
 F_\lambda=\prod_{r\in\lambda}F_r,\qquad
 \mathfrak z_\lambda=\prod_r r^{m_r}m_r!,\qquad
 \binom{\lambda}{\sigma}=\prod_r\binom{m_r(\lambda)}{m_r(\sigma)}.
\]
At occupation \(h\) a partition \(\tau\) of self edges adds the
same parts to the incoming and outgoing windings \(P,Q\), with
weight \(\mathcal A_\tau/\mathfrak z_\tau\) from \eqref{eq:grandflux}.
By \eqref{eq:haar} the Haar difference at nonnegative flux and the
integral at negative flux vanish unless \(|P|=|Q|\), in which case
\begin{equation}
 U_h^+(P,Q)=\sum_{\tau}\frac{\mathcal A_\tau}{\mathfrak z_\tau}
 \sum_{\substack{\nu\vdash |P|+|\tau|\\\operatorname{len}(\nu)=h}}
 \chi^\nu_{P\cup\tau}\chi^\nu_{Q\cup\tau},
 \qquad U_h^-(P,Q)=\sum_{b=0}^h U_b^+(P,Q).
 \label{eq:siteU}
\end{equation}
A link of winding \(r\) from zero to flux \(\pm s\) carries \(q^{rs/2}\).
Summing over its possible endpoints gives the insertions
\[
 P_r^\pm=\sum_{s\ge1}q^{rs/2}\tr(g_{\pm s}^{\,r}),\qquad
 \bar P_r^\pm=\sum_{s\ge1}q^{rs/2}\tr(g_{\pm s}^{-r}).
\]
Define \(H^\pm_{j;\lambda,\mu}\) as the \(w^j\) coefficient of
the sum on \(s>0\) or \(s<0\) with insertion
\(P^\pm_\lambda\bar P^\pm_\mu\), taking products over the parts.
Include bare weights, internal links and \(U_h^\pm\), leaving the
frame for last. Internal links are neutral in total, so
\(|\lambda|=|\mu|=m\). At \(j=0\) only the empty pair contributes,
with value one.

For \(j>0\) remove the site at \(\pm1\), even if empty, and
translate the remaining sites one step towards zero. Primes denote translated sums and
\(t_\pm\) the bare weight per step,
\[
 P_r^\pm=q^{r/2}\big(\tr g_{\pm1}^{\,r}+P_r^{\pm\prime}\big),\qquad
 (t_+,t_-)=(x,p_3).
\]
The insertions supply \(q^m\) and the bare weights \(t_\pm^j\).
An empty first site thus reproduces the original moment times
\(t_\pm^j q^m\). Moving this term to the left gives
\begin{equation}
\begin{aligned}
 (1-t_\pm^j q^m) H^\pm_{j;\lambda,\mu}
 &=t_\pm^j q^m \sum_{h=1}^j
 \sum_{\substack{\sigma\subseteq\lambda,\ \rho\subseteq\mu\\\eta,\theta}}
 \binom{\lambda}{\sigma}\binom{\mu}{\rho}
 \frac{L_\eta L_\theta}{\mathfrak z_\eta\mathfrak z_\theta}\\
 &\quad{}\times U_h^\pm\big((\lambda-\sigma)\cup\theta,
                  (\mu-\rho)\cup\eta\big)
 H^\pm_{j-h;\sigma\cup\eta,\,\rho\cup\theta}.
\end{aligned}
\label{eq:transfer}
\end{equation}
The binomials count choices of cycles \(\sigma,\rho\) passed to
the remaining sites. Differences of partitions remove these cycles
with multiplicity. New links in opposite directions have partitions
\(\eta,\theta\). Neutrality of the remaining half-line,
\(|\sigma|+|\eta|=|\rho|+|\theta|\), also enforces neutrality at
the removed site.

At \(m=0\) the positive half-line gives the denominator \(1-x^j\).
Normalizing \(H^+_{j;\lambda,\mu}\) by \(\Pi_j(x)\) cancels it
since \(\Pi_j(x)/\Pi_{j-h}(x)\) contains that factor for \(h>0\).
All other denominators expand geometrically in positive degree.

At the origin use \(U_h^+\) with the local frame factor and traces
\[
 \PE[\mathcal B(T_0+\bar T_0)],\qquad
 Z_r=L_r\tr g_0^r+\mathcal B_r,\qquad
 \bar Z_r=L_r\tr g_0^{-r}+\mathcal B_r .
\]
The remaining links and legs contract the half-line moments against
\[
 \exp\!\sum_{r\ge1}\frac{1}{r}
 \left[L_r(P_r^+\bar P_r^-+\bar P_r^+P_r^-)
 +\sum_{\epsilon=\pm}
 (P_r^\epsilon\bar Z_r+\bar P_r^\epsilon Z_r)\right].
\]
Distances add across zero, so the first two terms join opposite
half-lines. The others couple each side to the origin or frame.
Replace products of \(P_r^\pm,\bar P_r^\pm\) by their moments,
integrate the traces at zero and sum over occupations \(h\) there
and half-line powers \(j_\pm\) with \(h+j_++j_-=j\).
Multiplication by \(\Pi_j(x)\) gives \(D_j\). The factor \(q^m\)
in \eqref{eq:transfer} bounds the winding at each cut by
\(\lfloor d/3\rfloor\) with no flux cutoff. Through degree 21 all
triples obey \eqref{eq:top} and permutation symmetry.

\subsection{Projection chamber, wrapped sectors \texorpdfstring{\(n\le3\)}{n <= 3} and support bounds}
\label{sec:chamber}\label{sec:first}

The charge expansion in \eqref{eq:inv} treats \(z/p_i\) as small,
whereas the ADHM expansion at fixed \(z\) treats \(p_i/z\) as small.
To compare the projections keep \(\deg p_i=2\)
and lower \(\nu=\deg z\) from three to one. By
\paperref{Section}{sec:setup}, \(r\ge3|\mu|\), so the degree of
each harmonic state satisfies
\[
 r+(\nu-3)\mu\ge \nu r/3,\qquad 1\le\nu\le3 .
\]
The full centered index remains locally finite.
Only \(1/(1-z/p_i)\) changes expansion in passing to
\eqref{eq:desc}. The difference is the formal delta function
\(\sum_{m\in\mathbb Z}(z/p_i)^m\), supported at \(z=p_i\).

We use only the chiral-algebra specialization of the full centered
index at \(z=p_i\), which depends on \(p_i\) alone. For \(i=1,2\) this is
\cite[Table~2 and Props.~3.7--3.8]{BM} with \((x,Q)=(z,p_3)\).
Permutation symmetry gives \(i=3\). For the other two indices
\(j<k\), the flavor numerator cancels \(1-p_jp_k/z\), while
\(1-p_j,1-p_k\) cancel the remaining denominators of this type.
Removing the pole leaves
\[
 \left.(1-p_i/z)\mathcal D_{\rm pr}\prod_{a<b}(1-p_b/p_a)\right|_{z=p_i}
 =-(1-p_i)\frac{p_jp_k}{p_i^2}(1-p_k/p_j)\prod_{a<i}(-p_i/p_a).
\]
The Weyl numerator cancels the poles at \(p_i=p_j,p_k\), allowing
successive changes of expansion. Neither \(p_j\) nor \(p_k\) occurs
above power two, so the delta term misses \((8,8)\). This argument
requires the full index. Individual wrapped sectors must first
be expanded in \(\boldsymbol p\).

Removing \(\mathfrak p\) from the projector leaves weight \((7,7,7)\).
The Weyl shifts are bounded below by \((-2,-1,0)\), so the M2
exponents lie in the box \(\alpha\le(9,8,7)\), \(|\alpha|\le21\).

The bound \(j\le21\) in \eqref{eq:top} is sharp on the full line,
although a single flavor weight may require fewer ranks. To reach
\(\Lambda^{21}\) the numerator must supply all 21 degrees, leaving
\(-\mathfrak p/z^3\) from the projector and the constant term of the
rank-one denominator. The leading coefficients in \eqref{eq:top} sum to
Euler products. The dual Cauchy identity pairs the rectangle
\((7,7,7)\) selected by \(\mathcal S\) with its transpose \((3^7)\),
\[
\begin{aligned}
 [\Lambda^{21}]\,\mathcal S\!\left[
   \mathcal D_{\rm pr}\frac{\widehat R_N^{(5)}}{\widehat R_1^{(5)}}\right]
 &=[\Lambda^{21}]\,\mathcal S\!\left[
 -\frac{\mathfrak p}{z^3}\prod_{i=1}^3(\Lambda p_i z;z)_\infty\right]\\
 &=z^{-3}s_{(3^7)}(z,z^2,\ldots)
 =\frac{z^{81}}{\prod_{i=1}^7\prod_{j=1}^3(1-z^{11-i-j})}.
\end{aligned}
\]
The last step specializes the Schur function \(s_{(3^7)}\) with
hook lengths \(11-i-j\). The bound concerns \(C_x\). The wrapped
sum in \eqref{eq:giant} remains infinite.

For \(n=1,2\) we also sum the fluxes directly. With \(q=q_{\rm M}\)
the \(q\)-binomial theorem gives the frame factor at holonomy \(v\),
\[
 \PE[\mathcal B v]=\sum_{i\ge0}\mathsf B_i v^i,\qquad
 \mathsf B_i=(p_1p_2)^{i/2}\frac{(a;q)_i}{\Pi_i(q)},\qquad a=xp_3 .
\]
At \(n=1\) the Cartan integral pairs \(v^i\) with \(v^{-i}\).
At flux \(s\) the two legs give \(q^{i|s|}\). The geometric sums have
ratios \(xq^i,p_3q^i\), counting zero once. For \(|x|,|p_i|<1\) we apply
Rogers' very-well-poised \({}_6\phi_5\) summation with parameters
\((a;x,p_3,a)\) and argument \(q/a\),
\[
 \frac{\Mtwo_1}{\PE[\mathcal A]}
 =\sum_{i\ge0}\mathsf B_i^2\,
     \frac{1-aq^{2i}}{(1-xq^i)(1-p_3q^i)}
 =\frac{(a;q)_\infty(q/x;q)_\infty(q/p_3;q)_\infty}
 {(x;q)_\infty(p_3;q)_\infty(p_1p_2;q)_\infty}.
\]
Equivalently, the result is the free index
\begin{equation}
 \Mtwo_1=\PE\!\left[\frac{p_1+p_2+p_3+x-p_1p_2p_3-p_1p_2x-p_1p_3x-p_2p_3x}{1-p_1p_2p_3x}\right].
\end{equation}
We remove the letter \(x\) before setting \(x=1/z\), continuing its
factor separately as \(1/(1-x)=-z/(1-z)\).

At \(n=2\) expand the link in the relative holonomy,
\[
 (1-v)\PE[\mathcal A v]=\sum_{l\ge0}\mathsf L_l v^l .
\]
Sum over ordered pairs \((s,s')\) with Weyl factor \(1/2\).
At equal flux the factors \(1-v^{\pm1}\) supply the Vandermonde.
A net link charge \((k,-k)\) requires frame charges \((-k,k)\),
so the three Fourier differences agree in absolute value.
Writing \(k\) for this value and \(l,i,j\) for the smaller powers
on the link and legs, we sum both signs for \(k>0\),
\begin{equation}
 \Mtwo_2=\frac{\PE[2\mathcal A ]}2
 \sum_{k,l,i,j\ge0}(2-\delta_{k0}) \mathsf L_{l+k}\mathsf L_l \mathsf B_{i+k}\mathsf B_i \mathsf B_{j+k}\mathsf B_j
 \mathsf W_{i j k l}.
 \label{eq:m2}
\end{equation}
The sum over fluxes is
\[
 \mathsf W_{i j k l}=\sum_{s,s'\in\mathbb Z}
 x^{s_++s'_+}p_3^{(-s)_++(-s')_+}
 q^{|s-s'|(l+k/2)+|s|(i+k/2)+|s'|(j+k/2)} .
\]
For like signs set \(\zeta=x\) on the nonnegative side and
\(\zeta=p_3\) on the negative side. Increasing the larger absolute
flux by one gives ratio \(\alpha_\zeta\) or \(\beta_\zeta\), and
increasing both gives \(\gamma_\zeta\), where
\[
 \alpha_\zeta=\zeta q^{l+i+k},\quad \beta_\zeta=\zeta q^{l+j+k},\quad
 \gamma_\zeta=\zeta^2q^{i+j+k},\qquad
 \mathsf G_\zeta=\frac1{1-\alpha_\zeta}+\frac{\beta_\zeta}{1-\beta_\zeta}.
\]
Summing the six orderings of \(s,s',0\), grouped by sign, gives
\begin{equation}
 \mathsf W_{i j k l}
 =\frac{\mathsf G_x}{1-\gamma_x}
 +\frac{\gamma_{p_3}\mathsf G_{p_3}}{1-\gamma_{p_3}}
 +\frac{\beta_{p_3}}{(1-\alpha_x)(1-\beta_{p_3})}
 +\frac{\alpha_{p_3}}{(1-\beta_x)(1-\alpha_{p_3})}.
\end{equation}
The four terms cover two nonnegative fluxes, two negative ones
and the two mixed cases. The factor \((p_1p_2)^{i+j+k}\) bounds
\(k\le8\) in the box, and \(\mathsf L_l\) starts at degree
at least \((l-1)_+\). The box contains \(1\,836\) terms of \(R_1\)
and \(5\,692\) of \(R_2\). Dividing by \(\Pi_n(x)\) and applying
\eqref{eq:line} gives the leading terms in \paperref{Section}{sec:rays}.

At \(N=10+\ell\) the gap bound already excludes \(n\ge4\).
For \(n=3\) a negative gap valuation requires
\(\nu_{\rm R}=3,\omega=1\). All eigenvalues lie to the right,
so both crossings end on the frame. The legs cost at least
two degrees and add at least two to the valuation. Thus
\[
 \sum g\omega\le\lfloor(21-2)/3\rfloor=6,\qquad e+24\ge2-6=-4 .
\]
This excludes \(e=-30-2\ell\) without computing the full
three-brane sector, giving
\begin{equation}
 \Delta\mathcal I_{10+\ell,\ell}=c_{1,-10}+c_{2,-20-\ell}
 =\begin{cases}
 -3 & \ell=0,1,\\
 -4 & \ell\ge2 .
 \end{cases}
 \label{eq:next}
\end{equation}

At lower ranks we use \(D_1,D_2\) from the two flux sums
via \eqref{eq:inverse} and \(D_3\) from \eqref{eq:transfer}.
\equationref{eq:newton} gives
\[
 R_3=1+(1+x+x^2)(D_1+D_2)+D_3
\]
with \(22\,999\) monomials through degree 21, including
\(8\,593\) in the box. Inserting \(R_3/\Pi_3(x)\) and the stable index
\eqref{eq:purepole} into \eqref{eq:line} yields
\begin{equation}
 \mathcal Z_3=-z^{-26}-2z^{-25}-4z^{-24}-8z^{-23}+O(z^{-22}),
 \qquad c_{3,-9}=-704,\qquad c_{3,-8}=-9\,369 .
 \label{eq:thirdwrap}
\end{equation}
Thus the largest rank at which this sector contributes is
\begin{equation}
 N_3=\left\lfloor\frac{26+\ell}{3}\right\rfloor,\qquad
 s=26+\ell-3N_3,\qquad c_{3,\ell-3N_3}=-2^s .
 \label{eq:last3}
\end{equation}

To control all higher sectors at small \(N\), we need a stronger
bound than the one from flux gaps alone. Set \(p_i=zv_i\), \(x=1/z\).
The maximal excess of \(x\)-degree over total \(\boldsymbol p\)-degree
bounds the pole order of \(D_j\). Over the 710 triples in the box,
omitting zero coefficients, we find
\[
 \setlength{\arraycolsep}{3.2pt}
 \beta_j=\max_\alpha\big(\deg_x[\boldsymbol p^\alpha]D_j-|\alpha|\big),
 \quad
 \begin{array}{c|rrrrrrrrrrr}
 j&0&1&2&3&4&5&6&7&8&9&10\\\hline
 \beta_j&0&-1&0&8&16&23&33&42&49&61&71\\
 \beta_{j+11}&81&90&98&105&111&116&120&123&125&126&126
 \end{array}
\]
For each triple of degree \(d=|\alpha|\) write
\(D_{j,\alpha}=[\boldsymbol p^\alpha]D_j\). We check exactly that
\[
 \Pi_d(z)[\boldsymbol v^\alpha]C_x(z)
 =\sum_{j=0}^d(-1)^j z^{d+j+\binom{j+1}{2}}
 \frac{\Pi_d(z)}{\Pi_j(z)}D_{j,\alpha}(1/z)\ \in\ \mathbb Z[z].
\]
Individual summands can have negative powers. As \(\Pi_d(0)=1\),
the sum gives nonnegative valuation after division. Since
\(C_x(z)\) has constant term one in the \(v_i\) and the box contains
every submonomial, recursive inversion preserves this bound for
\(1/C_x(z)\), hence for \(I_\infty^{\rm cen}\) in \eqref{eq:purepole}.
For \(\mathcal D_{\rm pr}\) it follows from \eqref{eq:desc}.

The \(D_j\) term of \eqref{eq:newton} lowers the valuation by
at most \(\beta_j+j(n-j)\) before division by \(\Pi_n(x)\), since
\[
 \deg_x\qb{n}{j}=j(n-j),\qquad
 \frac{1}{\Pi_n(1/z)}=\frac{(-1)^nz^{n(n+1)/2}}{\Pi_n(z)} .
\]
Accounting for the shift by 24 from \(\mathfrak p^8\) bounds each
nonzero \(c_{n,e}\) by
\begin{equation}
 e+2n\ \ge\ b(n):=\frac{n(n+1)}{2}+2n-24-
 \max_{0\le j\le\min(n,21)}\{\beta_j+j(n-j)\}.
 \label{eq:tail}
\end{equation}
Each of the 22 branches increases by \(n+3-j\) per rank, so
\(b(n)\) grows quadratically and the wrapped sum is locally finite.
Evaluating each branch at \(n=\max(17,j)\) and \(\max(4,j)\),
respectively, gives
\[
 b(n)\ge13\quad(n\ge17),\qquad b(n)+6n\ge2\quad(n\ge4).
\]
For \(N\ge2\) and \(\ell\le12\), the selected power satisfies
\(e+2n=\ell-(N-2)n\le12\), so only \(n\le16\) can contribute.
At \(N_3\), \eqref{eq:last3} gives \(3N_3\ge24+\ell\), hence
\(e=\ell-N_3 n\le-8n\) for \(n\ge4\), contradicting the second bound.

For the full traces in \paperref{Table}{tab:m2totals} the flavor
numerator alone enlarges the box to \((10,9,8)\). We use the
finite pole formula \eqref{eq:purepole} with 46 additional triples
at degrees 22--24, outside the all-rank comparison.

\subsection{Instanton conventions and comparison through \texorpdfstring{\(d=21\)}{d=21}}
\label{sec:dualchecks}\label{sec:small}

We now compute the same coefficients from the proposed M5 index.
In \cite[Conj.~3.1, Eqs.~(3.2)--(3.4)]{BM}, \(x,Q\) denote our
\(z,p_3\). We retain \(x=z^{-1}\). To compare at formal
\(\Lambda=z^N\), observe that at instanton number \(k>0\)
at most \(k\) nested Young diagrams are nonempty. Use chains
\[
 Y_1\subseteq\cdots\subseteq Y_k,\qquad \sum_{I=1}^k|Y_I|=k ,
\]
allowing leading empty diagrams. For a box \(s=(i,j)\) of \(Y_I\)
define its arm and its leg relative to \(Y_J\) by
\[
 a_s=(Y_I)_i-j,\qquad l_s=(Y_J^{\rm t})_j-i,\qquad \delta=I-J.
\]
Here \({\rm t}\) denotes transpose, and indices start at one.
A missing column has length zero, so legs may be negative.
For each box multiply the first factor for every \(J=1,\ldots,k\)
and the second just once,
\[
 \begin{gathered}
 \frac{(1-z^{\delta-1}p_1^{-l_s}p_2^{a_s+1})(1-z^{\delta+1}p_1^{-l_s-1}p_2^{a_s})}
 {(1-z^\delta p_1^{-l_s}p_2^{a_s+1})(1-z^\delta p_1^{-l_s-1}p_2^{a_s})},\\
 \frac{(1-z^{I-1}p_1^i p_2^j)(1-\Lambda z^{I-k}p_1^{i-1}p_2^{j-1})}
 {(1-z^I p_1^{i-1}p_2^{j-1})(1-\Lambda z^{I-k-1}p_1^i p_2^j)}.
 \end{gathered}
\]
For \(N>k\) the second factor restores the \(N-k\) leading
empty diagrams with \(l_s=-i\), \(\delta=I,\ldots,I+N-k-1\).
The two ratios in the first factor telescope in opposite directions, and the
arm lengths in a row run through \(j-1\) in reverse order.
At \(N=k\) the second factor is one. For \(N<k\) the box \((1,1)\)
of \(Y_{k-N}\) kills chains with more than \(N\) nonempty diagrams.
The same telescoping removes the extra slots otherwise.
For \(1\le k\le8\), \(1\le N\le16\), comparison with the original
\(N\)-diagram sum gives \(4\,902\) matching products and 554 zeros.

Summing the products over chains gives \(Z_{{\rm inst},k}\).
With \(Z_{{\rm inst},0}=1\), the proposed uncentered index is
\[
 \PE\!\left[\frac{(1-\Lambda)(z-p_1p_2)}{(1-z)(1-p_1)(1-p_2)}\right]
 Z_{\rm inst}(\Lambda),\qquad
 Z_{\rm inst}(\Lambda)=\sum_{k\ge0}p_3^k Z_{{\rm inst},k}(\Lambda).
\]
At \(\boldsymbol p=0\) the letter reduces to \(z+\cdots+z^N\),
giving \(1/\Pi_N(z)\). Remove this factor and divide the normalized
index by its value at \(\Lambda=0\). This leaves \(C_x(\Lambda)\)
on the M2 side of \eqref{eq:residue} since \(C_x(0)=1\). On the
instanton side it subtracts the \(\Lambda\)-independent part
of the single letter.
Cross multiplication gives the proposed identity
\begin{equation}
 C_x(\Lambda) Z_{\rm inst}(0)=
 \PE\!\left[\frac{\Lambda}{1-x}
 \left(\frac{1-p_1p_2x}{(1-p_1)(1-p_2)}-1\right)\right] Z_{\rm inst}(\Lambda).
 \label{eq:cross}
\end{equation}
At \(\Lambda=1\) the box \((1,1)\) in \(Y_k\) kills every nonempty
chain, so \(Z_{\rm inst}(1)=1\). Dividing \eqref{eq:cross} by its
value at \(\Lambda=1\) therefore restores the full normalized pole
\(C_x(\Lambda)/C_x(1)\).

Expand in total \(p_1,p_2\)-degree. Negative degrees in the
first box denominator have matching numerator monomials.
Factoring both out leaves nonnegative degree. In the second
factor only boxes \((1,1)\) supply \(\Lambda\) at degree zero,
at most \(k\) times. Each further power costs at least one degree,
also in the plethystic factor. Including \(p_3^k\), the right side
of \eqref{eq:cross} thus has \(\Lambda\)-degree at most \(d\) at
total degree \(d\).

Individual chains can have poles in \(y=p_2/p_1\).
At \(p_1,p_2\)-degree \(m\) the sum must be \(p_1^m\) times a
polynomial in \(y\) of degree at most \(m\). For \(k\le12\) we clear
degree-zero denominators and divide exactly after summation.
For \(13\le k\le21\) we expand through \(y^{21-k}\), finding only
powers \(0,\ldots,m\) at each \(m\le21-k\). To exclude higher powers
of \(y\) we subtract this polynomial from the original rational sum
and clear denominators. The numerator vanishes at every retained
degree, including the sum over \(118\,794\) chains at \(k=21\).

The letter in \eqref{eq:cross} divided by \(\Lambda\) has
coefficients \(1/(1-x)\) on the positive \(p_1,p_2\) axes,
one in the interior and zero at the origin. Multiplying each
coefficient of \(p_3^k\Lambda^j\) by \(\Pi_k(x)\Pi_j(x)\) gives integer Laurent
polynomials. On the left we obtain
\[
 \Pi_k(x)\left([p_3^k]D_j+
 \sum_{t=1}^k Z_{{\rm inst},t}(0)\,[p_3^{k-t}]D_j\right).
\]
Since \(Z_{{\rm inst},0}=1\), subtracting the known lower orders
and dividing by \(\Pi_k(x)\) recovers \(D_j\) from instantons alone.
Supports and coefficients agree with ADHM through degree 21
(\paperref{Table}{tab:compare}).

\begin{table}[!htbp]\centering\small
\begin{tabular}{@{}r rrr@{}}
\toprule
\(n\) & \(A_2\), \((48,0)\) & \(A_3\), \((57,3)\) & \(A_3\), \((60,4)\)\\
\midrule
0 & \(-10\) & \(-52\) & \(-14\)\\
1 & \(324\) & \(253\) & \(0\)\\
2 & \(-1251\) & \(-144\) & \(2147\)\\
\midrule
3 & \(-704\) & \(-704\) & \(-9369\)\\
4 & \(17786\) & \(2431\) & \(17786\)\\
5 & \(-56158\) & \(-6741\) & \(-24032\)\\
6 & \(89526\) & \(9427\) & \(22970\)\\
7 & \(-82667\) & \(-6820\) & \(-13923\)\\
8 & \(44416\) & \(2508\) & \(4795\)\\
9 & \(-12699\) & \(-400\) & \(-784\)\\
10 & \(1397\) & \(16\) & \(38\)\\
11 & \(45\) & \(0\) & \(0\)\\
12 & \(-7\) & \(0\) & \(0\)\\
\midrule
Signed primary index & \(-2\) & \(-226\) & \(-386\)\\
\bottomrule
\end{tabular}
\caption{Wrapped M2 contributions \(c_{n,\ell-Nn}\) from the ADHM
integral. Each entry agrees with
\([z^{\ell-Nn}]\mathcal Z_n^{\rm inst}\). The repeated entries at
\(n=3,4\) correspond to the intersections in \panelref{fig:rays}{a}.}
\label{tab:sectors}
\end{table}

To compare wrapped sectors restore the scalar factor and
divide the instanton index by the full rank-one tensor index
\[
 \PE\!\left[\frac{z+\mathfrak p/z-p_1p_2-p_1p_3-p_2p_3+\mathfrak p}
 {\prod_i(1-p_i)}\right].
\]
This divisor is independent of \(\Lambda\), so \([\Lambda^n]\)
selects the \(z^{Nn}\) term in \eqref{eq:giant}. Projection by
\eqref{eq:line} gives \(\mathcal Z_n^{\rm inst}\).
All 498 positions with \(e+2n\le12\) allowed by \eqref{eq:tail}
agree with \eqref{eq:purepole}. Of 461 nonzero entries, 72 have
\(n\le2\), 33 have \(n=3\) and 356 have \(n\ge4\).
Pole extraction and both sector sums agree for all 312 pairs
with \(2\le N\le25\), \(0\le\ell\le12\). In \paperref{Table}{tab:sectors}
terms as large as \(89\,526\) sum to \(-2\) in the first channel of
\paperref{Table}{tab:m2totals}. For the seven singlets on this line in
\paperref{Table}{tab:tests}, both methods agree before and after
primary projection.

\FloatBarrier

\section{Spectral bounds without the bulk injection}
\label{sec:alternative}

\subsection{A single-rank multiplicity bound at \texorpdfstring{\(M\ge11\)}{M >= 11}}
\label{sec:one-rank}

At \((48,0)\) we can dispense with \hyperlink{hyp.2}{H2} if, at one higher
rank, every fermion maps to a graviton modulo descendants. In the rotation singlet
sector assume that \(t_{M,N}\) preserves descendants and maps
\(G_M\) into \(G_N\), in addition to the symmetries of
\paperref{Section}{sec:obstruction}. By unitarity and \eqref{eq:primary}
the primary quotient is \(\cP X_N\simeq\cP\Hh_N/\cP G_N\).
Write \(\bar t_{M,N}\) for the induced map on these quotients.
The image \(\overline{\M}_N\) of \(\M_N\) in this quotient lies
in every \(\im\bar t_{M,N}\) by \eqref{eq:persistence}. Thus
\begin{equation}
 \dim\overline{\M}_N^F\ \le\,
 \rank\!\left[\bar t_{M,N}:(\cP X_M)^F\longrightarrow (\cP X_N)^F\right]
 \ \le\ \dim (\cP X_M)^F .
 \label{eq:single}
\end{equation}
Take \(N=3\) and \(M\ge11\), assuming the scalar ring
\eqref{eq:ring} and primary index \eqref{eq:last}. The tensor kernel
on primaries bounds all UV graviton relations by unitarity
(\paperref{Appendix}{sec:kernel}). It vanishes for \(M>11\) and
at \(M=11\) consists of the known scalar relation. Hence the
nonscalar graviton counts are stable,
\begin{center}\small
\begin{tabular}{@{}lrrrrrrrrrrrrr@{}}
\toprule
\(K\)&3&4&5&6&7&8&9&10&11&12&13&14&15\\
\midrule
Residual parity&F&B&F&B&F&B&F&B&F&B&F&B&F\\
Gravitons&0&0&0&0&0&3&6&25&116&288&348&289&214\\
\bottomrule
\end{tabular}
\end{center}
Even \(K\) gives \(3+25+288+289=605\) bosons and odd \(K\)
gives 684 fermions. Adding the \(K=16\) scalars (68 at \(M=11\),
69 above) yields indices \(-11,-10\), respectively, equal to
\eqref{eq:last}. Any extra fermions thus cancel against nonscalar
bosons with even \(4\le K\le14\) by \eqref{eq:short}. If \(b_M\)
counts all nonscalar bosonic primaries including gravitons, then
\begin{equation}
 \dim (\cP X_M)^F=\dim (\cP X_M)^B=b_M-605 .
 \label{eq:unsigned}
\end{equation}
An independent bound \(b_M\le605\) at one \(M\ge11\) would force
\(\overline{\M}_3^F=0\) by \eqref{eq:single}. Already \(b_M=606\)
allows one extra pair.

For any \(M>N\), represent \(\bar t_{M,N}\) in orthonormal bases
\(\eta_\beta,\omega_\alpha\) of the fermionic primary quotients
at \(M,N\), using harmonic primaries orthogonal to gravitons,
\[
 \mathsf S_{\alpha\beta}=\langle\omega_\alpha,t_{M,N}\eta_\beta\rangle.
\]
A vector in \(\ker\mathsf S^\dagger\) is orthogonal to the images of
the \(\eta_\beta\) and, by assumption, to those of all gravitons and
descendants. It is therefore fortuitous. This criterion also applies
at \(M=4,N=3\), where the count of 605 does not apply. The vacuum
projection of \paperref{Appendix}{sec:geometry} could be used only
after identifying it with \(t_{4,3}\).

\subsection{Minimum ordinary character of a cancelling pair}
\label{sec:pairs}

For \(M\ge11\), \eqref{eq:unsigned} pairs each extra fermionic
primary with a boson. To bound the ordinary trace over their parent
multiplets, note that a rotation and flavor singlet has
\(h=48-3K\). The isolated series in \eqref{eq:short} would be
scalar. For nonscalars \(48-3K=3(j_3+1)\), so \(K+j_3=15\),
where \(j_3\) is the third Lorentz label \cite{Index,CDI}.
Setting \(i=K-3\) gives
\begin{equation}
 \mathfrak A_i=A[0,0,12-i]^{(i,0)}_{24+i/2},
 \qquad 0\le i\le12,\qquad
 (-1)^{\mathsf F_{\rm res}}=(-1)^{i+1}.
 \label{eq:spin}
\end{equation}
The brackets and superscript give Lorentz and \(USp(4)\) Dynkin
labels, with \((1,0)=\mathbf4\). The subscript gives the primary
dimension and \((-1)^{48-K}\) the residual parity. Shortening is
\(A_1\) for \(i\le11\) and \(A_4\) at \(i=12\).
Write \(Z_i(q)=\tr_{\mathfrak A_i}q^{2\Delta}\), counting both
statistics positively and including descendants. Adjacent
multiplets recombine at threshold \cite[Eq.~(2.67)]{CDI}, giving
\begin{align}
 Z_k+Z_{k+1}&=\mathcal L_k^{\rm long}(q)
 =d_k q^{48+k}\frac{(1+q)^{16}}{(1-q^2)^6},
 \qquad 0\le k\le11,\notag\\
 d_k&=\binom{15-k}{3}\binom{k+3}{3}.
 \label{eq:longsum}
\end{align}
The two binomials count Lorentz and R-symmetry polarizations.
The remaining factors count sixteen supercharges and six translations.
Index cancellation also allows nonadjacent pairs. For opposite
parities \(a<b\), \(b-a\) is odd, so all intermediate characters cancel,
\[
 Z_a+Z_b=\sum_{k=a}^{b-1}(-1)^{k-a}\mathcal L_k^{\rm long}.
\]
This gives all \(7\times6=42\) pairs. At \(2\Delta=59\) the pair \((11,12)\) contributes
\(d_{11}=1\,456\) states. Every other pair contributes at least
\(45\,760\), obtained by replacing \(\mathcal L_k^{\rm long}\)
in the sum by
\[
 d_k\sum_{\substack{0\le u\le11-k\\11-k-u\ \mathrm{even}}}
 \binom{16}{u}\binom{5+(11-k-u)/2}{5}.
\]

To compare the full traces, let \(Z_{\rm excess}\) sum
the characters of the additional parents in this channel. For real
\(0<q\le1/2\) we claim that \((\cP X_M)^F\ne0\) implies
\begin{equation}
 Z_{\rm excess}(q)\ \ge\ 1\,456\,q^{59}
              \frac{(1+q)^{16}}{(1-q^2)^6}.
 \label{eq:positive}
\end{equation}
Subtract the \((11,12)\) trace from \(Z_a+Z_b\), divide by
\(q^{48+a}(1+q)^{16}/(1-q^2)^6>0\) and put \(x=2q,\ m=11-a\).
The result is
\[
 \sum_{k=a}^{b-1}(-1)^{k-a}d_k(x/2)^{k-a}-d_{11}(x/2)^m
 =\sum_{s=0}^m u_s x^s .
\]
Expanding \(x^s[x+(1-x)]^{m-s}\) for each monomial gives the Bernstein form
\[
 \sum_{s=0}^m u_s x^s=\sum_{v=0}^m B_v\binom{m}{v}x^v(1-x)^{m-v},
 \qquad B_v=\sum_{s=0}^v u_s\frac{\binom{v}{s}}{\binom{m}{s}}.
\]
Direct substitution gives zero coefficients for \((11,12)\)
and positive ones for all 41 other pairs. The basis functions
are nonnegative on \(0\le x\le1\).
This proves \eqref{eq:positive}. An independent upper bound strictly
below it at just one such \(q\) would exclude every cancelling pair.
Adding the lower bound to a bulk trace would require orthogonality
to the states already counted.

\section{Dressed three-brane states in the \texorpdfstring{\(A_3\)}{A3} theory}
\label{sec:geometry}

\subsection{The neutral \texorpdfstring{\(3+1\)}{3+1} split and the three-brane core}
\label{sec:split}\label{sec:match}

The two \(A_3\) channels in \paperref{Table}{tab:bounds} differ from
\((48,0)\) by \((9,3)\) and \((12,4)\) in \((r,\ell)\). These shifts
match the third and fourth powers of a relative scalar \(\sigma\)
of highest flavor weight. To isolate its
powers, separate one brane along the fifth real direction, neutral
under both R-symmetry Cartans. This leaves an \(A_2\) stack with
centered scalars \((\phi_i,\varphi_i)\) and power sums \(\bar p_{ab}\),
and a free relative tensor \cite{CDY} with cohomology \(\Hh_{\rm f}\),
scalar doublet \((\sigma,\tau)\) and vacuum projection \(\varepsilon\).
Let \(\rho_{31}\) extract the harmonic term in the infrared (IR)
expansion, giving zero if no such term occurs. We assume scalar matching in the form
\begin{equation}
 \begin{gathered}
 \rho_{31}:\Hh_4\longrightarrow\Hh_3\otimes\Hh_{\rm f},\qquad
 \varpi_{4,3}=(1\otimes\varepsilon)\rho_{31},\\
 (\phi,\varphi)\mapsto
 \big((\phi_i+\sigma,\varphi_i+\tau)_{i=1}^3,(-3\sigma,-3\tau)\big).
 \end{gathered}
 \label{eq:split}
\end{equation}
The vacuum projection sets \(\sigma=\tau=0\) on scalars and preserves
charges. Its identification with \(t_{4,3}\) of \paperref{Section}{sec:cover}
remains open. Even the cubic mode \eqref{eq:D} fails to commute with it,
\[
 D_N p_{21}=p_{40}-p_{20}^2/N,\qquad
 \varpi_{4,3}D_4p_{21}-D_3\varpi_{4,3}p_{21}=\bar p_{20}^2/12 .
\]
Assume a Wilson expansion for local insertions and separated products
with discrete IR dimensions and leading supercharge \(Q_{\rm IR}\).
The separation is neutral, so at fixed \(K,J\) only terms with
\(\Delta=2K+J\) can be harmonic by \eqref{eq:charges}. For an exact
insertion the primitive has lower bound \(2K+J-1/2\).
We assume corrections to \(Q_{\rm IR}\) have strictly higher scaling
order. Only \(Q_{\rm IR}\) on a primitive saturating its bound could
then contribute, and it annihilates that component. Thus
\(\rho_{31}\) descends to cohomology.

Assume also that the UV and IR OPE limits exist. For harmonic \(O,O'\)
take the normalized sphere average \(A_R\) of \(O(Ru)O'(0)\),
\(u\in S^5\). Invariance under \(u\mapsto e^{i\theta}u\) equates the
holomorphic and antiholomorphic contributions to the radial derivative.
Descent then gives
\[
 R\partial_R A_R=2Q\int_{S^5}d\mu(u)\sum_i\overline{Ru_i}
 (G_i^{\rm anti}O)(Ru)O'(0),\qquad \{Q,G_i^{\rm anti}\}=\partial_{\bar i}.
\]
The harmonic term at \(\Delta_O+\Delta_{O'}\) is therefore independent of
\(R\). Its two limits give \(\rho_{31}(OO')=(\rho_{31}O)(\rho_{31}O')\).
Only the vacuum has free dimension zero, so \(\varpi_{4,3}\) also
preserves products. If \(\rho_{31}\) intertwines residual raisings,
\eqref{eq:split} implies \(\rho_{31}G_4\subseteq G_3\otimes\Hh_{\rm f}\).

\paperanchor{conj.one}\emph{Conjecture 1.} There exist fermionic primary rotation singlets
\(U,V\) of highest flavor weight at \((57,3),(60,4)\) in \(A_3\)
and a non-graviton fermionic primary rotation singlet \(\Omega\)
at \((48,0)\) in \(A_2\) such that
\begin{equation}
 \rho_{31}U=\sigma^3\Omega,\qquad
 \rho_{31}V=\sigma^4\Omega,\qquad
 K(U)-3=K(V)-4=K(\Omega).
 \label{eq:conjecture}
\end{equation}
These are equalities of full images, with
\(\sigma^s\Omega=\Omega\otimes\sigma^s\). They imply zero vacuum
projection for both operators. If the split respects residual raisings,
the non-graviton coefficient \(\Omega\) also puts \(U,V\) outside \(G_4\) (\paperref{Figure}{fig:split}).

\begin{figure}[!htbp]
\centering
\begin{tikzpicture}[x=1cm,y=1cm,>=Stealth,font=\small,
 map/.style={->,line width=.6pt},
 tag/.style={font=\footnotesize,inner sep=1pt}]
\fill[black!6] (-1.12,-.31) rectangle (12.52,.40);
\node at (0,1.32) {Four branes};
\node at (5.7,1.32) {Three-brane stack \(\otimes\) free tensor};
\node at (11.4,1.32) {Three branes};
\draw[thin] (-1.12,1.08)--(12.52,1.08);
\node (u) at (0,.66) {\(U\)};
\node (c) at (0,0) {\(\Psi_{48}\)};
\node (v) at (0,-.67) {\(V\)};
\node (z3) at (5.7,.66) {\(\Omega\otimes\sigma^3\)};
\node (one) at (5.7,0) {\(\varpi_{4,3}(\Psi_{48})\otimes 1+\cdots\)};
\node (z4) at (5.7,-.67) {\(\Omega\otimes\sigma^4\)};
\node (o) at (11.4,.66) {\(\Omega\)};
\node (t) at (11.4,0) {\(\varpi_{4,3}(\Psi_{48})\)};
\node (op) at (11.4,-.67) {\(\Omega\)};
\draw[map] (c)--node[above,tag]{\(\rho_{31}\)}(one);
\draw[map] (one)--node[above,tag]{\(1\otimes\varepsilon\)}(t);
\draw[map,dashed] (u)--node[above,tag]{\(\rho_{31}\)}(z3);
\draw[map,dashed] (v)--node[above,tag]{\(\rho_{31}\)}(z4);
\draw[map] (z3)--node[above,tag]{\([\sigma^3]\)}(o);
\draw[map] (z4)--node[above,tag]{\([\sigma^4]\)}(op);
\end{tikzpicture}
\caption{The \(3+1\) split. The middle row selects the free vacuum at \(r=48\).
For the conjectured images (dashed arrows), both scalar coefficients recover \(\Omega\).}
\label{fig:split}
\end{figure}
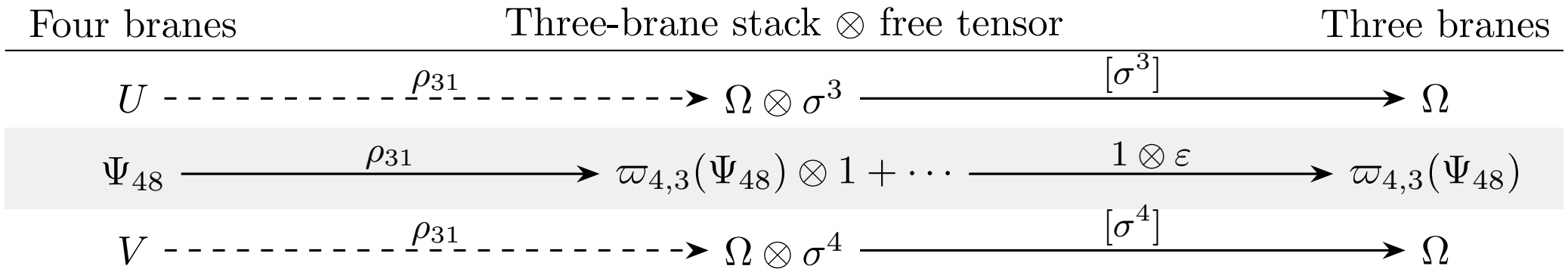

\begin{table}[!htbp]
\centering\small
\begin{tabular}{@{}cccrrl@{}}
\toprule
 \(N\)& \(r\)& \(\ell\)& full \(I\)&primary \(I\)& operator or channel\\
\midrule
3&20&0&2&1& \(W_{20}\), rotation \([1,0]\)\\
3&48&0&783&\(-2\)& \(\Omega_{48}\)\\
3&54&2&2\,062&25& \(p_{20}\Omega_{48}\)\\
3&57&3&\(-3\,856\)&113& \(p_{30}\Omega_{48}\)\\
4&54&2&3\,074&41& quadratic predecessor\\
4&57&3&\(-2\,834\)&\(-226\)& \(U\)\\
4&60&4&15\,597&\(-386\)& \(V\)\\
4&60&6&9\,048&\(-236\)& \(DU\)\\
4&63&3&\(-32\,381\)&86& second Ward identity\\
4&63&1&\(-35\,269\)&163& third Ward identity\\
4&63&5&\(-13\,790\)&\(-393\)& proposed \(p_{20}U\)\\
\bottomrule
\end{tabular}
\figcap{Signed traces before graviton subtraction. All rows except the first are rotation singlets. These traces leave the split amplitudes undetermined.\label{tab:tests}}
\end{table}

\subsection{Operator identities, collision strata and primary extraction}
\label{sec:wardproof}\label{sec:coreproof}

We first derive support bounds in \(\Hh_4\), then give sufficient
conditions for \eqref{eq:conjecture} when the split image is nonzero.
For a primary \(U\) with the charges in \hyperlink{conj.one}{Conjecture~1},
define two flavor partners and a candidate \(V_D\) at
\((60,4)\) before primary projection,
\[
 3U_1=J_-U,\qquad 2U_2=J_-U_1,\qquad
 6V_D=-D J_-U,\qquad D=\mathcal J_1(p_{30}/3).
\]
The mode \(D=D_4\) shifts \((r,K,\mu)\) by \((3,1,3)\).
Assume three identities in full cohomology at
\((r,\mu)=(60,6),(63,3),(63,1)\) in \paperref{Table}{tab:tests},
\begin{equation}
 DU=0,\qquad p_{20}U_1=p_{11}U,\qquad
 p_{02}U-2p_{11}U_1+p_{20}U_2=0 .
 \label{eq:tests}
\end{equation}
Since \([J_+,D]=0\), we have \(J_+V_D=-DU/2=0\).
To determine support in one scalar polarization, set
\[
\begin{aligned}
 (a,b,c)&=(p_{20},p_{30},p_{40}),&
 g&=a(c-a^2/4)-b^2,& 12g&=af-4h',\\
 \eta&=[D,J_-],& f&=12c-7a^2,& h'&=3b^2-a^3.
\end{aligned}
\]
Lowering the second identity in \eqref{eq:tests} with \(J_-\) and
using the third gives the first line below. Acting with \(D^2\)
on \(\mathfrak g_4 U\) and \(D\) on the second identity gives the
next, since \(D^2p_{02}=2(c-a^2/4)\), \(Dp_{11}=b\) and \(DU_1=-2V_D\),
\[
\begin{aligned}
 p_{02}U&=p_{11}U_1=aU_2,&\mathfrak g_4 U&=(ap_{02}-p_{11}^2)U=0,\\
 gU&=0,& bU&=-2aV_D .
\end{aligned}
\]
Newton's identity \(p_{50}=5ab/6\) and \(\eta\phi_i=\phi_i^2-a/4\)
give \(\eta c=7ab/3\). Apply \(\eta\) to \(gU=0\), using
\(\eta U=-6V_D\). Multiplying by \(a\) and eliminating \(2aV_D=-bU\)
gives \(abfU=0\). Applying \(\eta\) again yields
\[
\begin{aligned}
 \eta(a,b,g,f)&=(2b,3(c-a^2/4),-bf/3,0),&
 18gV_D&=-bfU\ \Rightarrow\ abfU=0,\\
 \eta(abfU)&=(8b^2+3g)fU=0,& b^2fU&=0,\\
 b(a^2U+6bV_D)&=2h'V_D=bfU/12 .
\end{aligned}
\]
Hence before separation
\begin{equation}
 bU+2aV_D=0,\qquad b^2(a^2U+6bV_D)=0 .
 \label{eq:tworelations}
\end{equation}

Cancelling \(b^2\) would require excluding torsion at \(b=0\).
The support of \(U\) consists of points where the localized module
\(\Rev_4 U\) is nonzero. For any scalar \(t\) and derivation \(Y\), \(tU=0\) implies
\(tYU=-(Yt)U\), hence \(t^2YU=0\). Applying this to \(J_\pm\)
in both directions shows that the support of a highest weight vector
is shared by all its flavor partners. This applies to \(U\) and \(V_D\)
separately. Taking \(Y=\eta\) places the support of \(V_D\) inside
that of \(U\).

Choose a polarization separating distinct scalar pairs.
On the support of \(U\), \(g=b^2f=0\). The roots of the centered
quartic \(z^4-az^2/2-bz/3+a^2/8-c/4\) then obey
\[
\begin{array}{ccl}
 b\ne0 & f=h'=0 & (s,s,s,-3s),\quad 2as=-b,\\
 b=0,\ a\ne0 & g=0,\ f\ne0 & (s,s,-s,-s),\quad 4s^2=a .
\end{array}
\]
In the second row \(a\) and \(f=-4a^2\) are locally invertible.
Thus \(abfU=0\) implies \(bU=0\) in the local module and
\eqref{eq:tworelations} gives \(V_D=0\). At \(a=b=0\), \(c\ne0\)
the roots are distinct, so \eqref{eq:local} makes \(\mathfrak g_4\)
a non-zero-divisor and \(\mathfrak g_4 U=0\) excludes this case.
Only fourfold coincidence remains at \(a=b=c=0\). Writing
\(\Sigma_\lambda\) for the stratum with stack sizes \(\lambda\)
(\paperref{Figure}{fig:strata}), we find
\begin{equation}
 \supp(\Rev_4 U)\subseteq\overline\Sigma_{31}\cup\overline\Sigma_{22},
 \qquad \supp(\Rev_4 V_D)\subseteq\overline\Sigma_{31}.
 \label{eq:strata}
\end{equation}
Both closures include fourfold coincidence, so neither bound
guarantees a nonzero \(3+1\) image.

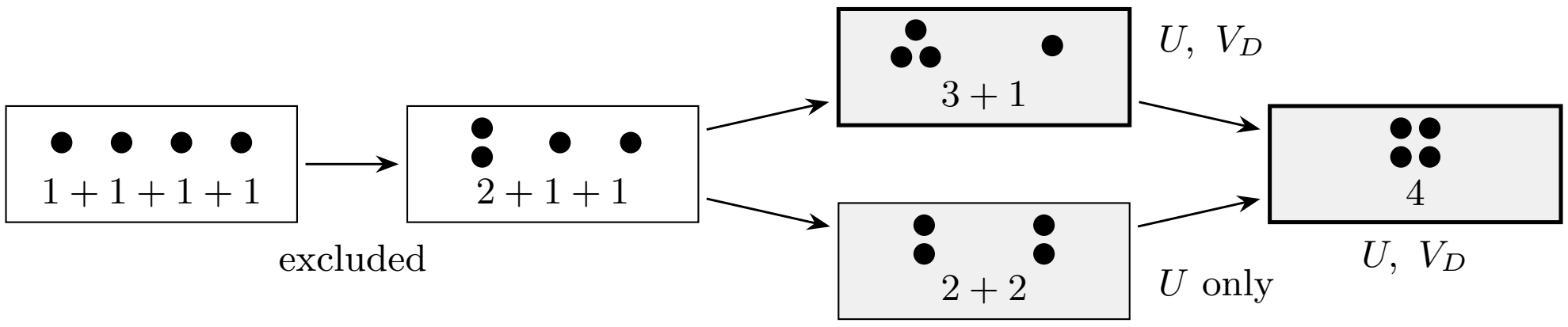
\begin{figure}[!htbp]
\centering
\begin{tikzpicture}[x=1cm,y=1cm,font=\footnotesize,>=Stealth,
  edge/.style={->,line width=.55pt,shorten >=1.8pt,shorten <=1.8pt},
  slot/.style={rectangle,minimum width=2.43cm,minimum height=.97cm,draw,fill=white,thin},
  common/.style={slot,line width=.95pt,fill=black!6}]
\node[slot] (a) at (0,0) {};
\node[slot] (b) at (3.35,0) {};
\node[common] (c) at (6.95,.81) {};
\node[slot,fill=black!6] (d) at (6.95,-.81) {};
\node[common] (e) at (10.55,0) {};
\draw[edge] (a)--(b);
\draw[edge] (b)--(c);
\draw[edge] (b)--(d);
\draw[edge] (c)--(e);
\draw[edge] (d)--(e);
\foreach \x in {-.75,-.25,.25,.75}\fill (\x,.18) circle(2.55pt);
\foreach \x/\y in {-.59/.30,-.59/.06,.06/.18,.65/.18}
  \fill (3.35+\x,\y) circle(2.55pt);
\foreach \x/\y in {-.57/.31,-.69/.085,-.45/.085,.57/.18}
  \fill (6.95+\x,.81+\y) circle(2.55pt);
\foreach \x in {-.5,.5}\foreach \y in {.30,.06}
  \fill (6.95+\x,-.81+\y) circle(2.55pt);
\foreach \x in {-.12,.12}\foreach \y in {.30,.06}
  \fill (10.55+\x,\y) circle(2.55pt);
\node at (0,-.24) {\(1+1+1+1\)};
\node at (3.35,-.24) {\(2+1+1\)};
\node at (6.95,.57) {\(3+1\)};
\node at (6.95,-1.05) {\(2+2\)};
\node at (10.55,-.24) {\(4\)};
\node at (1.68,-.78) {excluded};
\node[anchor=west] at (8.27,1.02) {\(U,\ V_D\)};
\node[anchor=west] at (8.27,-1.02) {\(U\) only};
\node at (10.55,-.78) {\(U,\ V_D\)};
\end{tikzpicture}
\caption{Allowed coincidences under \eqref{eq:tests}. Arrows merge two
stacks. Shading and thick borders mark the possible support of \(U\)
and \(V_D\), respectively.}
\label{fig:strata}
\end{figure}

Now assume \(u=\rho_{31}U\ne0\) and that \(\rho_{31}\) intertwines
the sphere operations below and preserves primaries and descendants.
By \eqref{eq:split},
\[
 (\rho_{31}p_{20},\rho_{31}p_{11},\rho_{31}p_{02})
   =(\bar p_{20},\bar p_{11},\bar p_{02})+
     12(\sigma^2,\sigma\tau,\tau^2).
\]
Let \(J_\pm^0\) act on the stack (\({\rm st}\)) and on free
fermions and differentiated free letters (\({\rm jet}\)), leaving
\(\sigma,\tau\) inert. Since \(\sigma\) acts injectively, highest
weight fixes all powers of \(\tau\) from \(u(\sigma,0)\).
At \(\tau=0\), \(J_-=J_-^0+\tau\partial_\sigma\) reduces to
\(J_-^0\), so the middle identity in \eqref{eq:tests} gives
\[
 (\bar p_{20}+12\sigma^2)J_-^0 u=3\bar p_{11}u .
\]
Comparing coefficients of \(\sigma^{i+2}\) gives, with \(v_i=0\)
above the leading power \(s\),
\begin{equation}
\begin{gathered}
 J_\pm^0=J_\pm^{\rm st}+J_\pm^{\rm jet},\qquad
 (J_+^0+\sigma\partial_\tau)u=0,\qquad
 u(\sigma,0)=\sum_{i=0}^s\sigma^i v_i,\quad v_s\ne0,\\
 12J_-^0 v_i=3\bar p_{11}v_{i+2}-\bar p_{20}J_-^0v_{i+2}.
\end{gathered}
 \label{eq:recur}
\end{equation}
On the target let \(D\) denote the mode of \(\rho_{31}(p_{30}/3)\).
The relative direction \((1,1,1,-3)\) has squared norm 12,
so \(\{\sigma,\tau\}=1/12\). Using \eqref{eq:taylor},
\[
\begin{aligned}
 \rho_{31}(p_{30}/3)&=\bar p_{30}/3+\sigma\bar p_{20}-8\sigma^3,&
 D\tau&=\bar p_{20}/12-2\sigma^2,\\
 D|_{\rm st}&=D_3+\sum_\alpha
 \frac{P^\alpha\sigma}{\alpha!}\mathcal J_{\xi^\alpha}(\bar p_{20}),&
 D\sigma&=0 .
\end{aligned}
\]
Since \(D\) commutes with translations and kills free fermions,
only three terms in \(Du|_{\tau=0}\) raise the power of \(\sigma\).
The constant stack moment gives \(2J_+^{\rm st}\), derivatives of
\(-2\sigma^2\) in \(D\tau\) give \(-4J_+^{\rm jet}\), and
\(-2\sigma^2\partial_\tau\) gives \(2J_+^0\) by highest weight.
Thus \(Du=\rho_{31}D_4U=0\) and \eqref{eq:recur} imply
\[
 [\sigma^{s+1}](Du)|_{\tau=0}
 =(2J_+^{\rm st}-4J_+^{\rm jet}+2J_+^0)v_s=0,\qquad J_-^0v_s=0 .
\]
The commutator of \(4J_+^{\rm st}-2J_+^{\rm jet}\) with \(J_-^0\)
gives \(4J_0^{\rm st}-2J_0^{\rm jet}\). Commuting back gives
\(32J_+^{\rm st}+8J_+^{\rm jet}\) and \(-8J_-^{\rm st}+4J_-^{\rm jet}\).
These independent combinations annihilate \(v_s\), forcing a singlet
in each factor. Since \(v_s\) has weight \(3-s\), we obtain \(s=3\). For \(i<3\), \(J_-^0\) is injective at
weight \(3-i>0\). Using \(J_-^0\bar p_{20}=2\bar p_{11}\) fixes the
remaining \(v_i\), all killed by \(J_+^0\), so \(u\) is independent of \(\tau\),
\[
 v_3=\Omega,\qquad v_2=v_0=0,\qquad v_1=\bar p_{20}\Omega/8,\qquad
 u=\sigma(\sigma^2+\bar p_{20}/8)\Omega .
\]
Inserting \(u,J_-u/3,J_-^2u/6\) into the last identity of \eqref{eq:tests} gives
\[
 \left[\tfrac32\sigma(\sigma^2\bar p_{02}-2\sigma\tau\bar p_{11}
       +\tau^2\bar p_{20})
       +\tfrac{\sigma}{6}(\bar p_{20}\bar p_{02}-\bar p_{11}^2)\right]
       \Omega=0 .
\]
Thus the coefficient of \(\sigma\tau^2\) gives
\(\tfrac32\bar p_{20}\Omega=0\), leaving \(u=\sigma^3\Omega\).

It remains to exclude free fermions and differentiated free letters
from \(\Omega\). The adjoints of the residual raisings act separately
on each factor and by derivations on free letters. They kill \(u\)
and \(\sigma\), hence also \(\Omega\) since \(\sigma\) acts injectively.
Suppose a free letter occurs and let \(h>0\) be the least such height. Apply special supercharges for
\(h=1\), or \(P_i^\dagger\) for \(h\ge2\), and project onto terms
containing a free letter at height zero or \(h-2\), respectively.
Only letters of height \(h\) can produce these terms. Their joint lowering map is
injective since the adjoint raisings span them modulo the free
equations, by \eqref{eq:letters} for fermions at height one and
translations thereafter. The coefficient of each lowered letter is a linear combination of the
graded derivatives of \(\Omega\) with respect to the height-\(h\) letters.
Injectivity forces all these derivatives to vanish, a contradiction.

Thus \(\Omega\) is a stack primary at \((48,0)\). Since \(Du=D\sigma=0\),
\(D\Omega=0\), whose vacuum component gives \(D_3\Omega=0\).
Lowering \(\bar p_{20}\Omega=0\) gives \(\bar p_{11}\Omega=0\)
by flavor invariance, then acting with \(D_3\) gives
\(\bar p_{30}\Omega=0\). Using \(J_-u=3\sigma^2\tau\Omega\) yields
\begin{equation}
 \bar p_{20}\Omega=\bar p_{30}\Omega=0,\qquad
 \rho_{31}V_D=-\tfrac12\sigma^2(\bar p_{20}/12-2\sigma^2)\Omega
 =\sigma^4\Omega .
 \label{eq:nohair}
\end{equation}
Write \(V_D=V+V_{\rm desc}\) with \(V\) primary. Since the image is
primary, preservation of both subspaces gives
\(\rho_{31}V_{\rm desc}=0\) and \(\rho_{31}V=\sigma^4\Omega\).
The support bound \eqref{eq:strata} concerns \(V_D\).
Multiplication by \(\bar p_{20}\) is injective on free tensors, so
\(\Phi_3\Omega=0\). Since \paperref{Table}{tab:three} detects all
77 fermionic graviton primaries modulo tensor descendants,
\(\Omega\notin G_3\). This proves \eqref{eq:conjecture} under the stated conditions.

\subsection{Rank criterion and minimal dressing degree}
\label{sec:coretest}\label{sec:degree}

Given the full split maps, a rank condition decides
\hyperlink{conj.one}{Conjecture~1} without assuming \eqref{eq:tests}. Restrict to fermionic primary rotation singlets
of highest flavor weight. Let \(S_s\) denote \(\rho_{31}\) at
\((48+3s,s)\), \(\iota_s\omega=\sigma^s\omega\) for a three-brane
primary at \((48,0)\), and \(q_X\) the quotient to \(X_3\).
The criterion on triples \((U,V,\omega)\) at some \(K(\omega)\)
with shifts as in \eqref{eq:conjecture} is
\[
 \begin{gathered}
 \mathcal B=\begin{pmatrix}S_3&0&-\iota_3\\0&S_4&-\iota_4\end{pmatrix},
 \qquad \mathcal B_X=(0\ \ 0\ \ q_X),\\
 \rank\binom{\mathcal B}{\mathcal B_X}-\rank\mathcal B
 =\rank(\mathcal B_X|_{\ker\mathcal B})>0 .
 \end{gathered}
\]
The kernel enforces both full images with the same \(\omega\)
before quotienting. The rank difference counts independent
\(q_X\omega\) among these solutions. Matching only the two scalar
coefficients would allow additional free excitations.

Let \(\mathcal K_s\) consist of cores in \(\ker\Phi_3\) that admit
a degree-\(s\) dressing. Since \paperref{Table}{tab:three} detects
all fermionic graviton primaries here, \(q_X\) is injective on
\(\ker\Phi_3\) in this sector. Hence
\(\dim(\mathcal K_3+\mathcal K_4)\le F_X=B_X^{(3)}(48,0)+1\),
where \(B_X^{(3)}\) counts non-graviton bosonic primaries.
Summing over \(K\),
\begin{equation}
 \begin{gathered}
 \mathcal K_s=\iota_s^{-1}(\im S_s)\cap\ker\Phi_3,\\
 \dim(\mathcal K_3\cap\mathcal K_4)\ge
 \dim\mathcal K_3+\dim\mathcal K_4-1-B_X^{(3)}(48,0).
 \end{gathered}
 \label{eq:corebudget}
\end{equation}
Two independent such cores require an extra boson. In its absence
two nonzero core spaces must coincide in a single line.

Under \eqref{eq:conjecture} alone, \eqref{eq:split} gives
\[
 \rho_{31}(bU+2aV)=\sigma^3\bar p_{30}\Omega+5\sigma^4\bar p_{20}\Omega .
\]
Since \(\sigma\) is free, vanishing is equivalent to both scalar
annihilations in \eqref{eq:nohair}. Then \(a,b\) act by
\(12\sigma^2,-24\sigma^3\), so
\[
 (\rho_{31}U,\rho_{31}V)\begin{pmatrix}b&a^2\\2a&6b\end{pmatrix}=0,
 \qquad
 \rho_{31}\big(a^j(U,V)\big)=12^j\sigma^{2j}(\sigma^3,\sigma^4)\Omega .
\]
The two columns generate all \(\C[a,b]\)-relations after splitting.
They eliminate \(bU,bV\), leaving \(\C[a]\)-multiples of opposite
\(\sigma\)-parity. Before separation \eqref{eq:tworelations}
involves \(V_D\) and retains \(b^2\). At \(j=1\), the non-graviton
coefficient \(\Omega\) forces \(aU,aV\) outside \(G_4\) at
\((63,5),(66,6)\) before primary projection.

The discriminant vanishes on both two-stack configurations.
In one polarization the centered ring \(\C[a,b,c]\) distinguishes them,
\begin{equation}
\begin{array}{c|rrr|r}
\text{four positions}&p_{20}&p_{30}&p_{40}&4p_{40}-p_{20}^2\\ \hline
(\sigma,\sigma,-\sigma,-\sigma)&4\sigma^2&0&4\sigma^4&0\\
(\sigma,\sigma,\sigma,-3\sigma)&12\sigma^2&-24\sigma^3&84\sigma^4&192\sigma^4
\end{array}
\label{eq:two-lines}
\end{equation}
By \eqref{eq:two-lines}, the ideal \((b,4c-a^2)\) of \(2+2\)
restricts to \(\sigma^3\C[\sigma]\) on \(3+1\), since multiplying
its generators by powers of \(a\) supplies all odd and even degrees
from three onwards. This motivates the powers in
\hyperlink{conj.one}{Conjecture~1} independently of operator matching.

For \(N\ge3\), let a centered symmetric polynomial of degree \(d>0\)
be homogeneous and vanish on all two-stack configurations without
a singleton. On \(\phi_i-\phi_N\in\{0,1\}\), \(i<N\), suppose its
value at all ones is \(A\ne0\). The only other contributions are
\((-1)^dA\) at the \(N-1\) unit vectors by symmetry and homogeneity.
Reducing all positive exponents to one preserves the values without
raising the degree. Inclusion-exclusion gives the coefficient of the
product of all \(N-1\) variables, and \(F\) realizes every allowed degree,
\begin{gather*}
 A[1+(N-1)(-1)^{d+N-2}]\ne0\quad\Longrightarrow\quad d\ge N-1,\\
 F_{N-1+k}=\sum_i\phi_i^k\prod_{j\ne i}(\phi_i-\phi_j),\quad k\ge0 .
\end{gather*}
At \((\sigma,\ldots,\sigma,-(N-1)\sigma)\) only the isolated brane
contributes, giving \([-(N-1)\sigma]^k(-N\sigma)^{N-1}\).
If both stacks have at least two branes, every product vanishes.

The scalar bound alone leaves open whether an operator at \((54,2)\)
can give a quadratic dressing. For a
formal odd singlet \(\Theta\), take \((\sigma,\tau)^s\C[\sigma,\tau]\Theta\),
\(s=2,3\), on \(3+1\) with zero internal coordinates. With
\(J_-=\tau\partial_\sigma\), \(D=-2\sigma^2\partial_\tau\),
both obey \eqref{eq:tests} for \(U=\sigma^3\Theta\) and give
\(V_D=\sigma^4\Theta\). Only \(s=2\) contains \(\sigma^2\Theta\).

To check for this predecessor at \((54,2)\) and grade \(K(V)-2\),
let \(T\) multiply \(\im S_2\) by \(\rho_{31}a\).
Its leading term \(12\sigma^2\) ensures injectivity. Under
\eqref{eq:conjecture} and \eqref{eq:nohair},
\[
 (\bar p_{20}+12\sigma^2)\sigma^2\Omega=12\rho_{31}V,\qquad
 \sigma^2\Omega\in\im S_2
 \quad\Longleftrightarrow\quad \rank[T\mid12\rho_{31}V]=\rank T .
\]
A factorization in the image can still differ from one in \(\Hh_4\) by an element
of \(\ker\rho_{31}\).

\clearpage
\normalsize
\phantomsection
\end{document}